\documentclass[11pt]{article} 
\usepackage[top=99pt, bottom=75pt, left=72pt, right=70pt]{geometry}
\usepackage[nottoc]{tocbibind} 
\usepackage[utf8]{inputenc}

\usepackage[style=numeric, backend=biber]{biblatex}

\usepackage{amssymb,amsmath,amscd,amsxtra}
\usepackage[all]{xy}
\usepackage{mathtools}
\usepackage{tensor}
\usepackage{faktor}
\usepackage{dsfont}
\usepackage{graphicx}
\usepackage[rgb]{xcolor}
\usepackage{tikz, tikz-cd}
\usetikzlibrary{arrows, matrix, intersections, math, calc, decorations.pathmorphing, decorations.markings, positioning, arrows.meta, angles, quotes}
\usepackage{enumitem}
\usepackage{hyperref}
\definecolor{R}{RGB}{255, 0, 34}
\definecolor{B}{RGB}{0, 85, 238}
\hypersetup{colorlinks = true,
            linkcolor = R,
            urlcolor  = B,
            citecolor = B,
            anchorcolor = B}
\newtheorem{theorem}{Theorem}[section]
\newtheorem{lemma}[theorem]{Lemma}

\newtheorem{proposition}[theorem]{Proposition}  
\newtheorem{corollary}[theorem]{Corollary} 

\newtheorem{remark}[theorem]{Remark}

\newtheorem{definition}[theorem]{Definition} 

\newenvironment{restated}[1]{\par\medskip\noindent{\bfseries #1}\ \itshape\ignorespaces}{\par\medskip}

\newcommand{\beq}{\begin{equation}}
\newcommand{\eeq}{\end{equation}}
\newcommand{\beqa}{\begin{eqnarray}}
\newcommand{\eeqa}{\end{eqnarray}}
\newcommand{\beaa}{\begin{eqnarray*}}
\newcommand{\ben}{\begin{eqnarray*}}
\newcommand{\eaa}{\end{eqnarray*}}
\newcommand{\een}{\end{eqnarray*}}

\newcommand{\ZZ}{\mathbb{Z}}
\newcommand{\CC}{\mathbb{C}}
\newcommand{\PP}{\mathbb{P}}
\newcommand{\RR}{\mathbb{R}}
\newcommand{\ii}{\mathbf{i}}

\newcommand{\bx}{\mathbf{x}}
\newcommand{\by}{\mathbf{y}}
\newcommand{\pd}[2]{\frac{\partial #1}{\partial #2}}

\newcommand{\Gh}{\widehat{\Gamma}}
\DeclareMathOperator{\ev}{ev}

\newcommand*{\qed}{\hfill\ensuremath{\square}}

\def\proof{{\em Proof.\ }}

\def\deg{\mathop{\rm deg} \nolimits}

\def\dim{\mathop{\rm dim} \nolimits}

\DeclareFontFamily{U}{mathc}{}
\DeclareFontShape{U}{mathc}{m}{it}%
{<->s*[1.03] mathc10}{}
\DeclareMathAlphabet{\mathcal}{U}{mathc}{m}{it}

\begin{document} 

\title{The lens map for a point mass and quantum cohomology}
\author{Todor Milanov}

\maketitle

\begin{abstract}
In wave optics, the amplification of a source lensed by a point mass is given by a Fresnel--Kirchhoff integral. We prove that this integral is a central charge in the $T$-equivariant quantum cohomology of $\operatorname{Tot}\mathcal{O}_{\PP^1}(-1)$; in particular, it gives a flat section of the Dubrovin connection, and the complexified time delay function is its mirror potential in the sense of Givental (also known as Landau--Ginzburg potential). As a by-product, we recover the well-known fact that the Fresnel--Kirchhoff integral satisfies the Whittaker equation. We also give a self-contained introduction to gravitational lensing by a point mass: the classification of scattering null geodesics, error estimates for the thin lens approximation, and a symplectic interpretation of the lens map as a Lagrangian map.
\end{abstract}

\setcounter{tocdepth}{2}
\tableofcontents

\section{Introduction}
%\addcontentsline{toc}{section}{Introduction}

One of the possible formulations of mirror symmetry, due to Givental \cite{Givental1995ICM}, says roughly that the quantum differential equations of a smooth projective variety $X$ can be solved in terms of oscillatory integrals
\[
J_\Gamma(\tau,z)=(2\pi z)^{-D/2}\int_\Gamma e^{-W/z}\,\omega ,
\]
where $(Y,W,\omega)$ is a triple consisting of a family of $D$-dimensional complex manifolds $Y\to B$, a holomorphic function $W:Y\to\CC$, and a holomorphic relative volume form $\omega\in\Omega^{D}_{Y/B}$. If $X$ is a Calabi--Yau manifold, then its mirror $Y$ is a family of compact Calabi--Yau manifolds, so $W$ must be constant along the fibers and the oscillatory integrals reduce to period integrals. Givental's proposal was that mirror symmetry extends beyond the class of Calabi--Yau manifolds, provided that period integrals are replaced by oscillatory integrals. On the other hand, the differential equations satisfied by oscillatory integrals were studied much earlier by Kyoji Saito \cite{Saito1983}. He discovered that in order for the oscillatory integrals to satisfy a system of differential equations of a special form, which turned out to be the form of the quantum differential equations, the form $\omega$ must be very special, namely, it must be a \emph{primitive form}. In particular, the residue pairing with respect to a primitive form defines a flat structure on the base $B$ of the family, and Givental's proposal is that this flat structure can be identified with the linear structure of $H^*(X)$.

In fact, using the theory of Lagrangian maps, it is not hard to predict what the mirror family should be, at least when the quantum cohomology is semisimple. Let $B\subset H^*(X)$ be the domain of convergence of the quantum cohomology. Then the sheaf $\mathcal{T}_B$ of holomorphic vector fields on $B$, equipped with the quantum cup product, is a sheaf of $\mathcal{O}_B$-algebras, and its analytic spectrum $\operatorname{Specan}(\mathcal{T}_B)$ is a Lagrangian subvariety of $T^*B$ (see \cite{Hertling2002}); in other words, the natural projection $\operatorname{Specan}(\mathcal{T}_B)\to B$ is a Lagrangian map. Following Arnold, we can associate with this Lagrangian map a generating family of functions $W$, at least locally, and this is what the mirror family is supposed to be. 
On the other hand, generating families of functions arise naturally in geometric optics, where they go back to Hamilton's characteristic function (see \cite[Section 19.1]{AGZV1982} for a quick overview).
The main motivation for this paper is to understand whether mirror symmetry provides a bridge between Gromov--Witten theory and geometric optics, that is, whether there are real-life optical systems that are mirror to quantum cohomology. We found such an example: the gravitational lens of a point mass, also known as the \emph{Schwarzschild lens}. Since gravitational lensing might be an exotic topic for readers interested in quantum cohomology, we give a rather self-contained introduction to it. It is somewhat surprising that an object coming from quantum field theory, such as the quantum cohomology of a projective variety, has anything to do with problems in Einstein gravity. It would be interesting to investigate whether quantum cohomology can be used in a more systematic way to construct other models in gravitational lensing, or more generally in geometric optics.

A point mass $M$ bends the light passing near it, and an observer sees a source behind it at displaced positions, with modified brightness. In geometric optics the light rays are the null geodesics of the Schwarzschild metric, and in the thin lens approximation the observed position $\theta$ of the image and the true position $\beta$ of the source, both measured in the sky of the observer, are related by the {\em lens map}
\[
\beta=\theta-\theta_E^2\,\frac{\theta}{|\theta|^2},
\]
where $\theta_E$ is the Einstein radius. In units of $\theta_E$ the lens map is generated by the {\em time delay function} $\tau(\bx;\by)=\tfrac12|\bx-\by|^2-\log|\bx|$: the images of the source $\by$ are the critical points of $\tau(\,\cdot\,;\by)$. In wave optics the ratio of the lensed and unlensed amplitudes of a wave is the Fresnel--Kirchhoff integral
\[
F(\by)=\frac{w}{2\pi\ii}\int_{\RR^2}e^{\ii w\,\tau(\bx;\by)}\,d^2x,
\]
where $w=2r_s\omega(1+z_L)/c$ is a dimensionless frequency, $r_s=2GM/c^2$ is the Schwarzschild radius, and $z_L$ is the redshift of the lens; the flux ratio $|F(\by)|^2$ was computed in closed form by Deguchi and Watson \cite{DeguchiWatson1986} (see also \cite{NakamuraDeguchi1999}), using the exact solution of the wave equation in the field of a point mass found by Peters \cite{Peters1974}. The goal of this paper is to explain that $F$ is a central charge in the $T$-equivariant quantum cohomology of $X=\operatorname{Tot}\mathcal{O}_{\PP^1}(-1)$, and that the complexified time delay function is the mirror potential of $X$ in the sense of Givental \cite{Givental1998}.

\subsection{Scattering light rays} Let $M^+_{\rm Kr}\cong(0,\infty)\times(\RR^3\setminus\{0\})$ be the region of the Kruskal spacetime with coordinates $(v,y)$ of Section \ref{sec:scattering}, in which $r=|y|$ is the radial coordinate. A null geodesic $s\mapsto(v(s),y(s))$ defined for all $s\in\RR$ is called {\em scattering} if $|y(s)|\to\infty$ as $s\to\pm\infty$; let $\mathcal{S}$ be the set of future-directed scattering null geodesics modulo affine reparametrizations and time translations. We identify the tangent bundle $TS^2=\{(q,f)\in S^2\times\RR^3\,|\,q\cdot f=0\}$ with the space of oriented lines $f+\RR q$ in $\RR^3$, and put $b_c=\tfrac{3\sqrt3}{2}r_s$.

\begin{restated}{Theorem \ref{th:scattering}.}
Let $\gamma$ be a future-directed scattering null geodesic. Then the limits
\[
q_+=\lim_{s\to+\infty}\dot y(s)\neq0,\qquad \xi_+=\lim_{s\to+\infty}\big(y(s)-sq_+\big)
\]
exist, and the map which assigns to $\gamma$ its outgoing asymptote, 
\[
\gamma\mapsto(q,f),\qquad q=\frac{q_+}{|q_+|},\quad f=\xi_+-(\xi_+\cdot q)\,q,
\]
induces a bijection $\mathcal{S}\to\{(q,f)\in TS^2\,|\,|f|>b_c\}$. Moreover, $|f|$ is the impact parameter $b$ of $\gamma$, and the minimal value of $r$ along $\gamma$ is the largest root $r_0>\tfrac32r_s$ of $b^2(r-r_s)=r^3$.
\end{restated}

Thus the scattering light rays are parametrized by the oriented lines that do not meet the closed ball of radius $b_c$ around the lens (see Figure \ref{fig:scattering}). Using the incoming asymptote instead, we get a second such parametrization, and the two together define the scattering map, which rotates an oriented line by the deflection angle. In Section \ref{sec:lens-map} we use this description to derive the lens map, to estimate the error of the thin lens approximation, and to identify the time delay function with the generating function of a composition of symplectic maps.

\subsection{\texorpdfstring{Mirror symmetry for $\operatorname{Tot}\mathcal{O}_{\PP^1}(-1)$}{Mirror symmetry for Tot O(-1)}} Let $X=\operatorname{Tot}\mathcal{O}_{\PP^1}(-1)=\operatorname{Bl}_0\CC^2$, let $T=\CC^\times$ act on $X$ by scaling the fibers, and let $\lambda$ be the equivariant parameter. Then $H^*_T(X;\CC)=\CC[P,\lambda]/(P^2)$, where $P$ is the pullback of the hyperplane class of $\PP^1$. For a $T$-equivariant coherent sheaf $E$ on $X$, the central charge $Z(E)(\tau,z)$ is defined in Section \ref{sec:toric} by pairing the $T$-equivariant $J$-function of $X$ with the Gamma-modified Chern character of $E$; here $q$ is the Novikov variable of the curve class of the exceptional curve. Let $L\subset X$ be a fiber of $X\to\PP^1$. The mirror of $X$ is the family of tori
\[
Y_q=\{x\in(\CC^\times)^3\ |\ x_1x_2=q\,x_3\},\qquad W_q=x_1+x_2+x_3-\lambda\log x_3,\qquad \omega_q=d\log x_1\wedge d\log x_2 .
\]
For $q>0$ consider the cycles $\Gamma_{\mathcal{O}}=Y_q\cap\RR^3_{>0}$ and $\Gamma_L=\{(x_1,\overline x_1,|x_1|^2/q)\,|\,x_1\in\CC^*\}$ in $Y_q$, with the orientations and branches of $x_3^{\lambda/z}$ specified in Section \ref{sec:mirror-X}.

\begin{restated}{Theorem \ref{th:main}.}
Let $q>0$, ${\rm Re}(1/z)>0$, and ${\rm Re}(\lambda/z)>0$. Then
\[
Z(\mathcal{O}_L)(0,z)=\frac{1}{2\pi z}\int_{\Gamma_L}e^{-W_q/z}\,\omega_q,\qquad 
Z(\mathcal{O}_X)(0,z)=\frac{1}{2\pi z}\int_{\Gamma_{\mathcal{O}}}e^{-W_q/z}\,\omega_q ,
\]
and more generally, for every $E\in K_T(X)$ there is a cycle $\Gamma_E\subset Y_q$ such that $Z(E)(0,z)=\frac{1}{2\pi z}\int_{\Gamma_E}e^{-W_q/z}\,\omega_q$.
\end{restated}

Both sides are computed explicitly: the central charge of $\mathcal{O}_L$ is a multiple of Kummer's function ${}_1F_1(\tfrac\lambda z;1;\tfrac qz)$, and that of $\mathcal{O}_X$ is a multiple of Tricomi's function $U(\tfrac\lambda z,1,\tfrac qz)$. 

\subsection{The lensing integral as a central charge} After the substitution $u=\bx_1+\ii\bx_2$, $v=\bx_1-\ii\bx_2$, $t_1=\by_1+\ii\by_2$, $t_2=\by_1-\ii\by_2$, and the change of coordinates $(x_1,x_2,x_3)=(-t_2u,-t_1v,uv)$, the function $2\tau$ becomes $W_q+q$ with $q=t_1t_2=|\by|^2$ and $\lambda=1$, and the plane of the lens becomes the cycle $\Gamma_L$. In order to make sense of the oscillatory integral, we replace $\ii w/2$ by $1/h$ with ${\rm Re}(1/h)<0$ and the mass by a parameter $m>0$, and put
\[
F_h(\by)=-\frac{1}{\pi h}\int_{\RR^2}e^{(|\bx-\by|^2-2m\log|\bx|)/h}\,d^2x ,
\]
so that $F(\by)$ is the limit of $F_h(\by)$ as $1/h\to\ii w/2$, for $m=1$.

\begin{restated}{Corollary \ref{co:FK}.}
Let ${\rm Re}(1/h)<0$, $m>0$, $z=-h$, and $\lambda=m-h$. Then 
\[
F_h(\by)=-\ii\,Z(\mathcal{O}_L)(q\cdot1,\,z)\Big|_{q=|\by|^2}.
\]
In particular, the amplification factor of a point lens is $F(\by)=-\ii\,Z(\mathcal{O}_L)(q\cdot1,z)$ with $q=|\by|^2$, $z=2\ii/w$, and $\lambda=1+z$.
\end{restated}

The differential equation satisfied by $F_h$ as a function of $q$ is Kummer's equation, equivalently the Whittaker equation. In Section \ref{sec:frobenius} we construct the miniversal unfolding of the complexified time delay function and the Frobenius structure on its base, which is the $T$-equivariant quantum cohomology of $X$ (Proposition \ref{pr:QH}), and we show that this equation is the restriction of the equation for the flat sections of the Dubrovin connection to the curve in the base that carries the lens family.

\paragraph{Relation to other work.} For compact toric manifolds, mirror symmetry for central charges was proved by Iritani \cite{Iritani2009}. Recently, Aleshkin, Fang, and Wang \cite{AFW2025} gave a proof for line bundles on compact Fano toric orbifolds, by a Fourier transform of the equivariant mirror symmetry of affine space. Their theorem is stated for compact Fano toric orbifolds, but we expect that their method can be adapted to our setting: one would Fourier transform only along the parameter of the torus that defines $X$ as a quotient, while keeping the equivariant parameter $\lambda$. We have not checked the details. Such an adaptation would give another proof of Theorem \ref{th:main}, but presumably with integration cycles that are a priori only homologous to ours; for instance, one expects the cycle for $\mathcal{O}_L$ to be obtained from the positive real locus $\Gamma_{\mathcal{O}}$ and its monodromy around $q=0$, whereas our cycle $\Gamma_L$ is the plane of the lens. Our proof is direct: we compute both sides explicitly.

\paragraph{Plan of the paper.} In Section \ref{sec:light-rays} we recall the geodesics of the (complexified) Kruskal spacetime and classify the scattering null geodesics. In Section \ref{sec:lens-map} we derive the lens map and the time delay function, estimate the errors of the thin lens approximation, and relate the lens map to the scattering map. In Section \ref{sec:mirror} we discuss the Fresnel--Kirchhoff integral, its complexification, the miniversal unfolding and the Frobenius structure, and we recall the necessary background on toric manifolds and their mirrors. In Section \ref{sec:central-charge} we prove Theorem \ref{th:main} and Corollary \ref{co:FK}. The explicit parametrization of the complex null geodesics is given in Appendix \ref{app:null}, and the symplectic structure of the space of light rays is discussed in Appendix \ref{app:symplectic}.

\paragraph{Acknowledgements.} I am thankful to Marcus Werner and Naoki Yoshida, who organized a seminar on gravitational lensing at IPMU more than ten years ago and introduced the subject to me. This work is supported by the World Premier International Research Center Initiative (WPI Initiative), MEXT, Japan, and by JSPS KAKENHI Grant Number JP22K03265.

\paragraph{Statement on the use of AI.} This project started several years ago, while I was trying to understand the structure of the geodesics in Schwarzschild gravity. I was especially interested in the complexified geodesics, because I was expecting that the complexified version of gravitational lensing has applications to Gromov--Witten theory. The AI model Claude Opus 5.5 (Anthropic) was used in an essential way at the final stage of the project: to work out the error estimates and the central charge version of toric mirror symmetry for $\operatorname{Tot}\mathcal{O}_{\PP^1}(-1)$. The text is based on my notes and the AI was used to improve the exposition in several key places. All computations made by the AI were carefully checked, and the author takes full responsibility for all statements in the paper.

\section{Scattering light rays}
\label{sec:light-rays}
A scattering light ray in general relativity is a null geodesic that comes from infinity and
goes to infinity. In this section we would like to classify the
scattering light rays in Schwarzschild gravity. Although the geodesic
equations form an integrable system that can be solved explicitly in
terms of elliptic functions, it is more convenient to reduce the
geodesic equation to the differential equation of the motion in a
central force field. 

\subsection{Schwarzschild spacetime}
The Schwarzschild metric is most naturally defined in spherical coordinates 
\begin{align}\label{eq:spherical}
    y_1 = r \sin\theta \cos\phi,\qquad
    y_2 = r \sin\theta \sin\phi,\qquad
    y_3 = r \cos\theta
\end{align}
by the following formula:
\begin{align}
\label{Sch}
g_{\rm Sch}= \Big(1-\frac{r_s}{r}\Big) dt^2 - 
\frac{dr^2}{1-\tfrac{r_s}{r}} - r^2(d\theta^2+\sin^2\theta d\phi^2),
\end{align}
where the constant $r_s>0$ is the so-called Schwarzschild radius and $t$ is the time coordinate such that increasing $t$ by $1$ corresponds to the time that the light needs to travel $1$ meter. It is well known that $g_{\rm Sch}$ is the unique spherically symmetric solution to the Einstein equations in vacuum. The Schwarzschild metric is used to model the gravitational field of a point mass $M$ by setting 
\begin{align*}
   r_s=\frac{2GM}{c^2}, 
\end{align*}
where $G\approx 6.674\times 10^{-11} \text{ m}^3 \cdot \text{kg}^{-1} \cdot \text{s}^{-2}$  is the gravitational constant and $c\approx 2.99792 \times 10^8 \text{ m/s}$ is the speed of light. In order to have some intuition, let us point out that Schwarzschild radius $1\text{ m}$ corresponds to the mass $M\approx 6.73\times 10^{26} \text{ kg}$ and that the Schwarzschild radius of the Earth is about $1\text{ cm}$. 

We will view \eqref{Sch} as a metric on $\RR\times (\RR^3\setminus \mathbb{B}(r_s))$ where 
\begin{align*}
    \mathbb{B}(r_s)=\{y\in \RR^3\ |\ y_1^2+y_2^2+y_3^2\leq r_s^2\}
\end{align*}
is the ball of radius $r_s$. 
Since the metric on sphere $\mathbb{S}^2(r_s):=\partial \mathbb{B}(r_s)$ induced by the standard Euclidean metric in $\RR^3$ is 
\begin{align*}
d\Omega^2=
dy_1^2+dy_2^2+dy_3^2 = r_s^2(d\theta^2+\sin^2\theta d\phi^2),
\end{align*}
we can rewrite \eqref{Sch} in the following form: 
\begin{align}\label{Sch2}
    g_{\rm Sch} = 
    \Big(1-\frac{r_s}{r}\Big) dt^2 - 
\frac{dr^2}{1-\tfrac{r_s}{r}} - \frac{r^2}{r_s^2} d\Omega^2.
\end{align}
The above formula defines a metric with signature $(+,-,-,-)$ on the following space: 
\begin{align*}
    M_{\rm Sch}:= \mathbb{R}\times (r_s,\infty) \times \mathbb{S}^2(r_s).
\end{align*}
In other words, $M_{\rm Sch}$ is a spacetime. We will refer to it as the {\em Schwarzschild spacetime}.

\subsection{Kruskal spacetime}
Note that the metric \eqref{Sch} is defined also for  
$r<r_s$ but in that region the role of time is taken by $r$, that is, $r$ becomes timelike coordinate, whereas $t$ becomes spacelike. The Schwarzschild metric can be extended inside the region $0<r\leq r_s$ by introducing a new coordinate 
\begin{align*}
    v:=(r-r_s) e^{(t+r)/r_s}.
\end{align*}
This new coordinate is a version of one of the so-called Kruskal coordinates. Changing to coordinates $(v,y_1,y_2,y_3)$ we get the following metric:
\begin{align}
\label{Kruskal}
g_{\rm Kr}=\frac{r_s^2 (r-r_s)}{r} \frac{dv^2}{v^2} -2r_s \frac{dv}{v}\, dr - 
\frac{r^2}{r_s^2}\, d\Omega^2.
\end{align}
Note that this metric has no singularity at $r=r_s$. This is not quite
the Kruskal metric (see \cite{Wald:1984}), but we will still refer to
it as the Kruskal metric. The metric $g_{\rm Kr}$ has signature
$(+,-,-,-)$ on the following
two spaces:
\begin{align}
\label{space_Kr+}
M^+_{\rm Kr}:=\mathbb{R}_{>0}\times (\mathbb{R}^3\setminus{\{0\}})=
\mathbb{R}_{>0} \times \mathbb{R}_{>0} \times \mathbb{S}^2(r_s)
\end{align}
and 
\begin{align}
\label{space_Kr-}
M^-_{\rm Kr}:=\mathbb{R}_{<0}\times (\mathbb{R}^3\setminus{\{0\}})=
\mathbb{R}_{<0}\times \mathbb{R}_{>0} \times \mathbb{S}^2(r_s),
\end{align}
where a point on $M_{\rm Kr}^\pm$ is represented by either
$(v,y)\in \mathbb{R}_{\gtrless 0}\times (\mathbb{R}^3\setminus{\{0\}}) $ or by
$(v,r,x)\in \mathbb{R}_{\gtrless 0}\times \mathbb{R}_{>0}\times \mathbb{S}^2(r_s)$. The
former are called the Cartesian Kruskal coordinates and
the latter -- the spherical Kruskal coordinates. The relation
between them is
\begin{equation}\label{eq:ca-coord}
y=r x/r_s,\qquad
y\in \mathbb{R}^3\setminus{\{0\}},\qquad
(r,x)\in \mathbb R_{>0}\times \mathbb S^2(r_s). 
\end{equation}
Clearly, we have an embedding 
\[
M_{\rm Sch}\to M^+_{\rm Kr},\quad (t,r,\theta,\phi)\mapsto (v,y),
\]
where $y$ is given by \eqref{eq:spherical} and the Kruskal spacetime $M^+_{\rm Kr}$ is an extension of the Schwar\-zschild spacetime. The Schwarz\-schild time 
\begin{align*}
t=-r+ r_s \ln \Big(\frac{v}{r-r_s}\Big)
\end{align*}
is defined only for $r>r_s$, that is, it is not a global function.
The Kruskal spacetime has a natural complexification
\begin{align*}
M_{\rm Kr}:= \CC^*\times \CC^*\times T\mathbb{S}^2(r_s),
\end{align*}
where the tangent bundle $T\mathbb{S}^2(r_s)$ is naturally identified with the quadratic hypersurface $\{x_1^2+x_2^2+x_3^2=r_s^2\}\subset \CC^3$. 
The Kruskal metric \eqref{Kruskal} becomes a non-degenerate complex bilinear form on the complex manifold $M_{\rm Kr}$. 

\subsection{Integrals of motion for the geodesic equations}
\label{sec:geodesics}
Let us write down the differential equations for the geodesics in
$M_{\rm Kr}^+$. We use the Lagrangian corresponding to $g_{\rm Kr}$ in
spherical coordinates $(v,r,x)$
\begin{align*}
\mathcal L= 
\frac{r_s^2 (r-r_s)}{r} \frac{\dot{v}^2}{v^2} -
2r_s \frac{\dot{v}}{v}\, \dot{r} - 
\frac{r^2}{r_s^2}\, \dot{x}^2 + 
(x^2-r_s^2)\lambda ,
\end{align*}
where $\lambda$ is a Lagrange multiplier, the dot denotes the derivative with respect to a complex parameter $s\in \CC$, and $x^2$ (resp. $\dot{x}^2$) is the standard dot product $x\cdot x$ (resp. $\dot{x}\cdot\dot{x}$). The Euler-Lagrange equations, after expressing second order derivatives in terms of lower-order derivatives, take the following form: 
\begin{align*}
\ddot{r} & =
\frac{r-r_s}{r_s^2}\,\dot{x}^2 - 
\frac{r_s^3(r-r_s)}{2r^3}\, \frac{\dot{v}^2}{v^2}+ 
\frac{r_s^2}{r^2}\, 
\frac{\dot{v}\dot{r}}{v}, \\
\ddot{v} & =
\Big(1-\frac{r_s^2}{2r^2}\Big) \frac{\dot{v}^2}{v} +
\frac{rv}{r_s}\, \frac{\dot{x}^2}{r_s^2}, \\
\ddot{x} & = -\frac{\dot{x}^2}{r_s^2}\, x -
\frac{2}{r}\, \dot{r}\dot{x},
\end{align*}  
satisfying the constraint $x^2=r_s^2$. The solutions to the above
system of ordinary differential equations are precisely the
Schwarzschild geodesics in $M_{\rm Kr}^+$. The parameter $s$ has no
physical meaning. It is just an auxiliary variable.

Let us recall Noether's theorem: if $\mathcal{L}$ is
invariant under a one-parameter group of transformations $q\mapsto
\varphi_\epsilon(q)=q+\epsilon\,\delta q( q,\dot q) +O(\epsilon^2)$ of 
curves $q=q(s)$, or more generally if
\begin{equation}\label{eq:Noether_sym}
\frac{d}{d\epsilon } \;
\varphi_\epsilon^*\mathcal L |_{\epsilon=0} =\frac{d F}{ds}
\end{equation}
for every curve $q(s)$, where $F=F(q,\dot q)$ and $\varphi_\epsilon^*\mathcal L:=\mathcal L\big(\varphi_\epsilon(q),\tfrac{d}{ds}\varphi_\epsilon(q)\big)$,
then $\sum_q\frac{\partial\mathcal{L}}{\partial\dot
  q}\,\delta q -F $ is an integral of motion.

\begin{lemma}\label{le:integrals}\label{le:momentum}
The system of Euler--Lagrange equations corresponding to the Kruskal metric $g_{\rm Kr}$ has the following integrals of motion:
\begin{align*}
H & = \Big( 1-\frac{r_s}{r}\Big) \frac{\dot{v}^2}{v^2} -
2\frac{\dot{v}}{v}\, \frac{\dot{r}}{r_s} - 
\frac{r^2}{r_s^2}\, \frac{\dot{x}^2}{r_s^2},\\
P & = \Big(1-\frac{r_s}{r}\Big)\frac{\dot{v}}{v}-\frac{\dot{r}}{r_s},\\
L & = \frac{r^2}{r_s^2}\; x\times \dot x\; .
\end{align*}
\end{lemma}
\begin{proof}
We treat $v,r,x_1,x_2,x_3$ and the Lagrange multiplier $\lambda$ as
independent coordinates. Since $\mathcal{L}$ does not depend on
$\dot\lambda$, the Euler--Lagrange equation for $\lambda$ is the
constraint $x^2=r_s^2$. Differentiating the constraint we get
$x\cdot\dot x=0$. 

{\em 1) The integral $H$.}
Let us apply Noether's theorem to the translation $s\mapsto
s+\epsilon$, that is $\varphi_\epsilon(q)(s)=q(s+\epsilon) =
q(s)+\epsilon \dot q(s) +O(\epsilon^2)$ and hence $\delta q = \dot
q$. Since the Lagrangian does not 
depend explicitly on the parameter $s$, condition
\eqref{eq:Noether_sym} is satisfied with $F=\mathcal L$. The corresponding integral of motion is the energy function
\[
\sum_q \dot q\,\frac{\partial\mathcal{L}}{\partial\dot q}-\mathcal{L} = 
\sum_q \dot q\,\frac{\partial K}{\partial\dot q}-
(K+(x^2-r_s^2)\lambda) = K-(x^2-r_s^2)\lambda,
\]
where the sum is over all coordinates $q\in\{v,r,x_1,x_2,x_3,\lambda\}$, we 
wrote $\mathcal{L}=K+(x^2-r_s^2)\lambda$, where $K$ is the part of $\mathcal{L}$ which is quadratic in the velocities. Furthermore, for the last equality, we used Euler's formula for homogeneous functions: $\sum_q\dot q\,\partial K/\partial\dot q=2K$. Finally, since $K-(x^2-r_s^2)\lambda=K$ along the solutions, we get that $H=K/r_s^2$ is an integral of motion.

{\em 2) The integral $P$.} The Lagrangian depends on $v$ only through
$\dot v/v$, so it is invariant under the time translations $v\mapsto
e^\epsilon v=v+\epsilon v +O(\epsilon^2)$. The infinitesimal transformation is $\delta v=v$, so the corresponding integral of motion is
\[
v\,\frac{\partial\mathcal{L}}{\partial\dot v}
=2r_s^2\Big(1-\frac{r_s}{r}\Big)\frac{\dot v}{v}-2r_s\,\dot r=2r_s^2\,P .
\]

{\em 3) The integral $L$.} The Lagrangian depends on $x$ only through
the dot products $x\cdot x$ and $\dot x\cdot\dot x$, so it is
invariant under the rotations $x\mapsto e^{\epsilon \omega \times }x$,
$\omega\in\CC^3$, which do not change $v$, $r$, and $\lambda$. The infinitesimal rotation is $\delta x=\omega\times x$ and the corresponding integral of motion becomes
\[
\frac{\partial\mathcal{L}}{\partial\dot x}\cdot(\omega\times x)=-2\,\frac{r^2}{r_s^2}\,\dot x\cdot(\omega\times x)=-2\,\omega\cdot\Big(\frac{r^2}{r_s^2}\,x\times\dot x\Big)=-2\,\omega\cdot L .
\]
Since $\omega$ is arbitrary, $L$ is an integral of motion.\qed
\end{proof}
\begin{corollary}\label{cor:I}
We have
\begin{align*}
I:= r_s^{-4}\, L\cdot L = \frac{r^4}{r_s^4}\,\frac{\dot{x}^2}{r_s^2}.
\end{align*}
\end{corollary}
\begin{proof}
The second equality follows from Lagrange's identity $(a\times
b)\cdot(a\times b)=(a\cdot a)(b\cdot b)-(a\cdot b)^2$, together with
$x\cdot x=r_s^2$ and $x\cdot\dot x=0$.\qed
\end{proof}

The key property of the Schwarzschild geodesics is that they are
solutions to the equations of motion in a central field. Indeed, using the
Cartesian coordinates \eqref{eq:ca-coord} we get
\begin{align*}
\ddot{y} = -\frac{x}{r_s^2} \dot{x}^2 - \frac{x r_s^2 (r - r_s)}{2 r^3} \frac{\dot{v}^2}{v^2} + \frac{x r_s}{r^2} \frac{\dot{v} \dot{r}}{v}.
\end{align*}
Comparing with the formulas for $H$ and $I$ in Lemma \ref{le:integrals} and Corollary \ref{cor:I}, we get 
\begin{align}\label{geo_de}
\ddot{y} = -\Big(
\frac{A}{r^3} +\frac{3B}{r^5} \Big) y,
\end{align}
where $A=\tfrac{1}{2} H r_s^3$ and $B=\tfrac{1}{2} I r_s^5$. The differential equation \eqref{geo_de} is the differential equation of the motion in a central force field, that is,  
\begin{align*}
\ddot{y} = -\nabla U,\quad 
U(r):= -\frac{A}{r} - \frac{B}{r^3} ,
\end{align*}
where $r=\sqrt{y_1^2+y_2^2+y_3^2}$ and $\nabla U := (
\tfrac{\partial U}{\partial y_1},
\tfrac{\partial U}{\partial y_2},
\tfrac{\partial U}{\partial y_3}) $ is the gradient of $U$.

\begin{lemma}\label{le:energy}
Along every curve satisfying the constraint $x^2=r_s^2$ we have
\begin{align}\label{energy}
\frac{\dot{y}^2}{2} + U(r) + H\frac{r_s^2}{2} = P^2 \frac{r_s^2}{2}.
\end{align}
and 
\begin{align}\label{eq:dot_r}
\dot r^2 = 
\frac{Ir_s^5}{r^3} - 
\frac{Ir_s^4}{r^2} + 
\frac{Hr_s^3}{r} + (P^2-H) r_s^2.
\end{align}
\end{lemma}
\proof
Since $x$ and $\dot{x}$ are perpendicular, we get
\begin{align}
\label{yspeed}
\dot{y}^2 = r_s^{-2} (\dot{r} x + r \dot{x})^2= \dot{r}^2 + r^2 \frac{\dot{x}^2}{r_s^2}.
\end{align}
Put $V=\dot v/v$. By definition $A=\tfrac12Hr_s^3$ and $B=\tfrac12Ir_s^5=\tfrac{r^2}{2r_s}\,r^2\dot x^2$, hence
\[
\dot y^2+2U(r)+Hr_s^2=\dot r^2+\Big(\frac{r^2}{r_s^2}-\frac{r}{r_s}\Big)\dot x^2+\Big(1-\frac{r_s}{r}\Big)Hr_s^2 .
\]
Since $\big(1-\tfrac{r_s}{r}\big)\tfrac{r^2}{r_s^2}=\tfrac{r^2}{r_s^2}-\tfrac{r}{r_s}$, substituting the formula for $H$ cancels the terms with $\dot x^2$, and we get
\[
\dot y^2+2U(r)+Hr_s^2=\dot r^2-2r_s\Big(1-\frac{r_s}{r}\Big)V\dot r+r_s^2\Big(1-\frac{r_s}{r}\Big)^2V^2
=\Big(r_s\Big(1-\frac{r_s}{r}\Big)V-\dot r\Big)^2=r_s^2P^2 .
\]
This completes the proof of \eqref{energy}. To prove \eqref{eq:dot_r}, let us recall the integral $I$ from Corollary \ref{cor:I} and formula \eqref{yspeed}; we get 
$\dot{y}^2= \dot{r}^2 + I r_s^4/r^2$. Substituting this in \eqref{energy}, we get
\eqref{eq:dot_r}.
\qed

\subsection{Scattering null geodesics}
\label{sec:scattering}
In this section we classify the real null geodesics of the Kruskal spacetime that come from and return to infinity. We work with real geodesics of $M^+_{\rm Kr}$ parametrized by a real affine parameter $s$, and we use the coordinates
\[
M^+_{\rm Kr}\cong (0,\infty)\times(\RR^3\setminus\{0\}),\qquad (v,r,x)\mapsto (v,y),\qquad y=\frac{r}{r_s}\,x,
\]
so that $r=|y|$. Since the metric $g_{\rm Kr}$ depends on $v$ only through $dv/v$, the {\em time translations} $v\mapsto Cv$ ($C>0$) are isometries; in the Schwarzschild region they are $t\mapsto t+r_s\log C$. Put
\[
b_c:=\frac{3\sqrt3}{2}\,r_s,\qquad \varphi(r):=\frac{r-r_s}{r^3}.
\]
Note that $\varphi$ is increasing on $(0,\tfrac32r_s]$, decreasing on $[\tfrac32 r_s,\infty)$, and $\max\varphi=\varphi(\tfrac32r_s)=\tfrac{4}{27r_s^2}=b_c^{-2}$.

\begin{definition}
A null geodesic $\gamma:\RR\to M^+_{\rm Kr}$, $s\mapsto(v(s),y(s))$, defined for all $s\in\RR$, is called {\em scattering} if $|y(s)|\to\infty$ as $s\to\pm\infty$. It is called {\em future-directed} if $P>0$, where $P$ is the integral of motion of Lemma \ref{le:momentum}. Two scattering geodesics are {\em equivalent} if they differ by an affine reparametrization $s\mapsto as+c$ ($a>0$) and a time translation. We denote by $\mathcal{S}$ the set of equivalence classes of future-directed scattering null geodesics.
\end{definition}

We will see that scattering geodesics stay in the region $r>\tfrac32 r_s$, so they are contained in the Schwarzschild spacetime $M_{\rm Sch}$. There $v=(r-r_s)e^{(t+r)/r_s}$, so $\tfrac{\dot v}{v}=\tfrac{\dot r}{r-r_s}+\tfrac{\dot t+\dot r}{r_s}$ and therefore 
\[
P=\Big(1-\frac{r_s}{r}\Big)\frac{\dot t}{r_s}.
\]
Hence $P>0$ means $\dot t>0$, i.e., $\gamma$ is future-directed in the usual sense, and $P$ is the conserved energy.

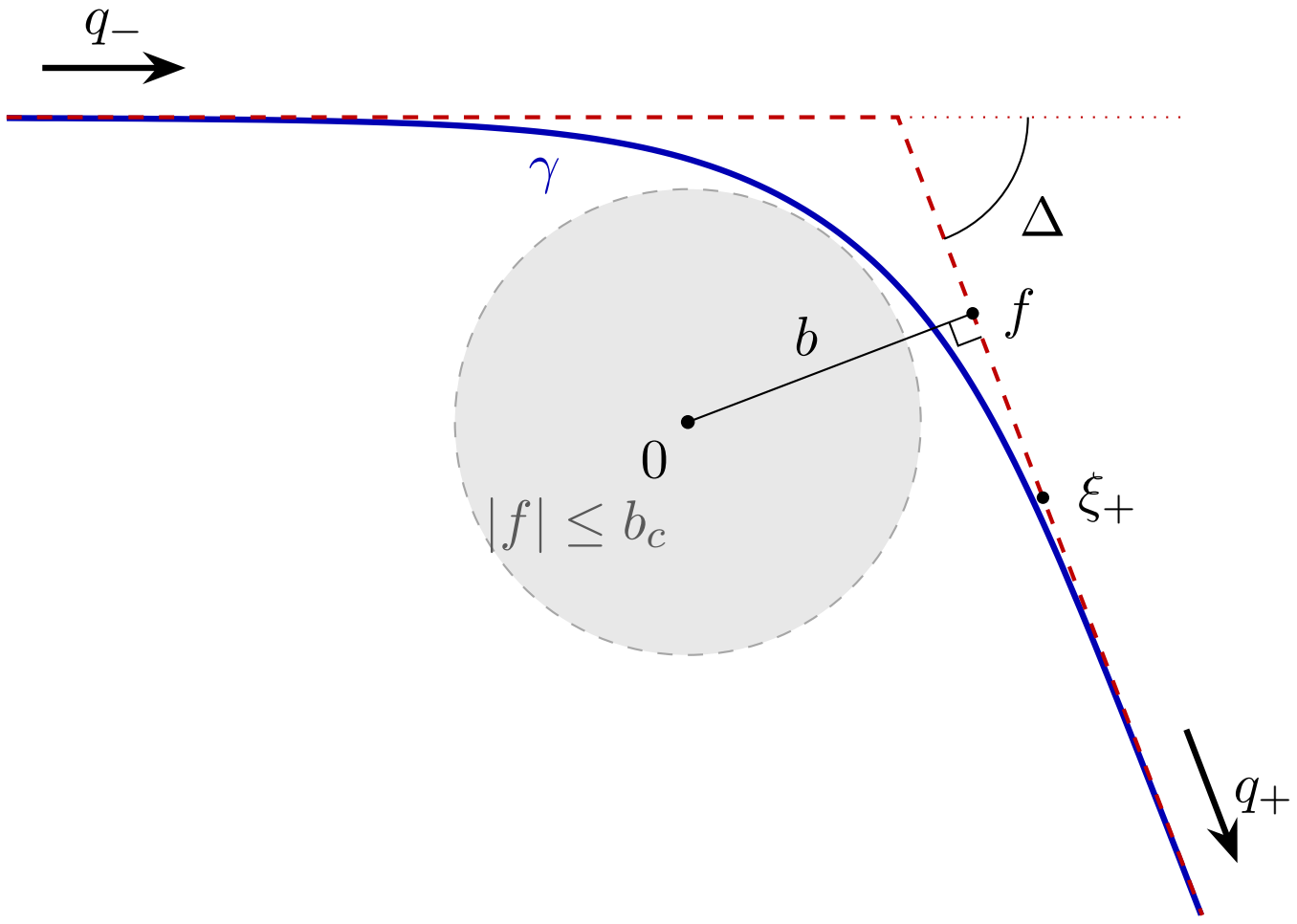
\begin{figure}[ht]
\centering
\begin{tikzpicture}[scale=0.62,>=Stealth]
% forbidden region |f| <= b_c
\fill[gray!18] (0,0) circle (2.598);
\draw[gray!70,dashed] (0,0) circle (2.598);
\node[gray!70!black] at (-1.25,-1.15) {$|f|\le b_c$};
\fill (0,0) circle (2.2pt) node[below left] {$0$};
% the geodesic
\draw[blue!70!black,very thick] plot[smooth] coordinates {(-7.597,3.391) (-7.411,3.390) (-7.221,3.389) (-7.031,3.389) (-6.840,3.388) (-6.654,3.387) (-6.463,3.386) (-6.272,3.385) (-6.081,3.384) (-5.890,3.382) (-5.702,3.381) (-5.510,3.379) (-5.318,3.377) (-5.126,3.375) (-4.933,3.373) (-4.744,3.371) (-4.550,3.368) (-4.356,3.365) (-4.162,3.361) (-3.966,3.357) (-3.775,3.352) (-3.578,3.347) (-3.381,3.341) (-3.183,3.334) (-2.983,3.327) (-2.787,3.318) (-2.586,3.308) (-2.384,3.296) (-2.180,3.282) (-1.975,3.266) (-1.773,3.249) (-1.564,3.228) (-1.354,3.203) (-1.143,3.175) (-0.930,3.142) (-0.720,3.105) (-0.504,3.062) (-0.287,3.012) (-0.070,2.955) (0.148,2.889) (0.361,2.817) (0.577,2.734) (0.791,2.641) (1.002,2.538) (1.209,2.424) (1.407,2.303) (1.603,2.170) (1.792,2.027) (1.973,1.876) (2.147,1.718) (2.308,1.556) (2.465,1.385) (2.614,1.209) (2.754,1.030) (2.887,0.847) (3.010,0.667) (3.129,0.481) (3.242,0.294) (3.350,0.107) (3.453,-0.081) (3.549,-0.264) (3.644,-0.451) (3.735,-0.638) (3.824,-0.824) (3.910,-1.010) (3.992,-1.191) (4.074,-1.376) (4.154,-1.559) (4.232,-1.743) (4.309,-1.926) (4.384,-2.104) (4.459,-2.286) (4.534,-2.468) (4.607,-2.649) (4.680,-2.829) (4.751,-3.006) (4.823,-3.186) (4.894,-3.365) (4.965,-3.545) (5.036,-3.724) (5.104,-3.899) (5.174,-4.078) (5.244,-4.256) (5.314,-4.434) (5.383,-4.613) (5.451,-4.787) (5.520,-4.965) (5.588,-5.142) (5.657,-5.320) (5.726,-5.497)};
\node[blue!70!black] at (-1.6,2.75) {$\gamma$};
% thin lens approximation: the two asymptotic rays
\draw[red!75!black,thick,dashed] (-7.6,3.4) -- (2.3417,3.4) -- (5.738,-5.5);
\draw[red!75!black,dotted] (2.3417,3.4) -- (5.6,3.4);
% velocities
\draw[->,very thick] (-7.2,3.95) -- (-5.6,3.95) node[midway,above] {$q_-$};
\draw[->,very thick] (5.56,-3.43) -- (6.13,-4.92) node[midway,right] {$q_+$};
% deflection angle
\coordinate (X) at (2.3417,3.4);
\coordinate (E) at (4.6,3.4);
\coordinate (O) at (3.0548,1.5314);
\pic[draw,angle radius=0.9cm,"$\Delta$",angle eccentricity=1.35] {angle=O--X--E};
% foot of the perpendicular and xi_+
\coordinate (F) at (3.1766,1.2122);
\draw[thin] (0,0) -- (F) node[midway,above left=-2pt] {$b$};
\draw[thin] ($(F)!0.28cm!(0,0)$) -- ++(0.357*0.28,-0.934*0.28) -- ($(F)+(0.357*0.28,-0.934*0.28)$);
\fill (F) circle (2pt) node[right=2pt] {$f$};
\fill (3.961,-0.843) circle (2pt) node[right=3pt] {$\xi_+$};
\end{tikzpicture}
\caption{A scattering null geodesic $\gamma$ (here $r_s=1$, $b=3.4$, computed numerically) in its plane, together with its incoming and outgoing asymptotic rays (dashed), oriented by $q_-$ and $q_+$; the broken line is the thin lens approximation of $\gamma$, and $\Delta$ is the deflection angle. The point $\xi_+$ lies on the outgoing asymptote, $f$ is the foot of the perpendicular from the lens, and $|f|=b$ is the impact parameter. The shaded disk $|f|\le b_c$ is the region which the asymptotes of scattering geodesics avoid.}
\label{fig:scattering}
\end{figure}

Let 
\[
TS^2=\{(q,f)\in S^2\times\RR^3\ |\ q\cdot f=0\}
\]
be the tangent bundle of the unit sphere $S^2\subset\RR^3$. Note that $TS^2$ is naturally identified with the space of oriented lines in $\RR^3$: the pair $(q,f)$ corresponds to the line $f+\RR q$ with direction $q$, and $f$ is the foot of the perpendicular from $0$ to the line (see Figure \ref{fig:scattering}).

\begin{theorem}
\label{th:scattering}
Let $\gamma$ be a future-directed scattering null geodesic. Then the limits
\[
q_+:=\lim_{s\to+\infty}\dot y(s)\neq 0,\qquad \xi_+:=\lim_{s\to+\infty}\big(y(s)-s\,q_+\big)
\]
exist, and the map 
\[
\gamma\mapsto (q,f),\qquad q=\frac{q_+}{|q_+|},\qquad f=\xi_+-(\xi_+\cdot q)\,q,
\]
which assigns to $\gamma$ the outgoing asymptote $\xi_++\RR q_+$ of the curve $y(s)$, induces a bijection
\[
\mathcal{S}\ \longrightarrow\ \{(q,f)\in TS^2\ |\ |f|>b_c\} .
\]
Moreover, $|f|$ is the impact parameter $b$ of $\gamma$ and the minimal value of $r$ along $\gamma$ is the largest root $r_0>\tfrac32r_s$ of the equation $b^2\varphi(r)=1$.
\end{theorem}
In other words, the scattering light rays are in one-to-one correspondence with the oriented lines in $\RR^3$ that do not intersect the closed ball of radius $b_c$ centered at the lens. The proof occupies the rest of this section.

\begin{lemma}
\label{le:central}
Let $\gamma$ be a null geodesic and let $L=y\times\dot y$ be the integral of motion of Lemma \ref{le:integrals}. Then:
\begin{enumerate}
\item[(a)] $\ddot y=-3B\,y/|y|^5$, where $B=\tfrac{r_s}{2}\,L\cdot L$;
\item[(b)] $E:=\dot y^2-2B/|y|^3=P^2r_s^2$; in particular, $E$ is an integral of motion;
\item[(c)] $\dot r^2=E-(L\cdot L)\,\varphi(r)$.
\end{enumerate}
Moreover, a tangent vector to $M^+_{\rm Kr}$ at a point with $r\neq r_s$ is null if and only if $\dot y^2-2B/r^3=P^2r_s^2$, where $B=\tfrac{r_s}{2}\,L\cdot L$, and $L$ and $P$ are computed from the tangent vector.
\end{lemma}
\proof
The function $H$ is $r_s^{-2}$ times the square of the tangent vector with respect to $g_{\rm Kr}$, so for a null geodesic $H=0$ and $A=\tfrac12Hr_s^3=0$, while $B=\tfrac12Ir_s^5=\tfrac{r_s}{2}\,L\cdot L$ by Corollary \ref{cor:I}. Hence (a) is \eqref{geo_de} and (c) is \eqref{eq:dot_r}. Since $2U(r)=-2A/r-2B/r^3$, the identity \eqref{energy} can be written as
\[
P^2r_s^2-\Big(\dot y^2-\frac{2B}{r^3}\Big)=\Big(1-\frac{r_s}{r}\Big)Hr_s^2 .
\]
This is an identity for every tangent vector, so it gives both (b) and the last statement.
\qed

\begin{lemma}
\label{le:radial}
Let $y:J\to\RR^3\setminus\{0\}$, $J\subset \RR$ an interval, be a solution of $\ddot y=-3By/|y|^5$ with $L=y\times \dot y\neq 0$ and $B=\tfrac{r_s}2|L|^2$. Then 
\[
E:=|\dot y|^2-\frac{2B}{|y|^3}
\]
is constant and $\dot r^2=E-|L|^2\varphi(r)$.
\begin{enumerate}
\item[(a)] If $J=\RR$ and $r(s)\to\infty$ as $s\to\pm\infty$, then $E>0$, $b:=|L|/\sqrt E>b_c$, and $r(s)\geq r_0$ for all $s$, where $r_0>\tfrac32 r_s$ is the largest root of $b^2\varphi(r)=1$. The minimum $r_0$ is attained at exactly one $s$.
\item[(b)] Conversely, if $E>0$, $b=|L|/\sqrt{E}>b_c$, $J\supset[S,\infty)$ and $r(s)\to\infty$ as $s\to+\infty$, then $y$ extends to a solution defined on $\RR$ with $r(s)\geq r_0$ for all $s\in \RR$ and $r(s)\to\infty$ as $s\to-\infty$.
\end{enumerate}
\end{lemma}
\proof
Note that we do not assume here that $y$ is the $y$-component of a null geodesic. 
Since the force is central, $L$ is constant, and the conservation of $E$ is the conservation of energy for the potential $-B/|y|^3$. Note that if $y$ is the $y$-component of a null geodesic, these are Lemma \ref{le:integrals} and Lemma \ref{le:central}(b). Since $\dot y =\dot r x/r_s + r\dot x/r_s$, using  $x\cdot \dot x=0$, $x\cdot x=r_s^2$, and Corollary \ref{cor:I}, we get $|\dot y|^2=\dot r^2+|L|^2/r^2$ and $\dot r^2=E-|L|^2/r^2+2B/r^3=E-|L|^2\varphi(r)$. This completes the proof of the preliminary statements.
 
Before going into the proof of a) and b), let us compute $\ddot r$. 
Differentiating $y^2=r^2$ we get $\dot r=y\cdot\dot y/r$. Differentiating one more time, we get
\begin{equation}\label{eq:ddot_r}
\ddot r=\frac{|\dot y|^2+y\cdot\ddot y-\dot r^2}{r}=\frac{|L|^2}{r^3}-\frac{3B}{r^4}=\frac{|L|^2(2r-3r_s)}{2r^4}.
\end{equation}

(a) If $E\le 0$, then $\dot r^2=E-|L|^2\varphi(r)<0$ for $r>r_s$, which is impossible since $\dot r^2\geq 0$. Since $r\to\infty$ at both ends, $r$ attains its minimum $r_*$ at some $s_*$, where $\dot r(s_*)=0$ and $\ddot r(s_*)\geq 0$. Hence $r_*\geq\tfrac32 r_s$. If $r_*=\tfrac32 r_s$, then $(r,\dot r)=(\tfrac32 r_s,0)$ is an equilibrium of the autonomous equation $\ddot r=|L|^2(2r-3r_s)/(2r^4)$, and by uniqueness $r\equiv\tfrac32 r_s$, a contradiction. Thus $r_*>\tfrac32 r_s$ and $b^2\varphi(r_*)=1$. Since $\varphi$ is decreasing on $(\tfrac32r_s,\infty)$ with $\varphi<b_c^{-2}$ there, we get $b>b_c$ and $r_*=r_0$. Finally $\ddot r>0$ on $\RR$, so $r$ is strictly convex and its minimum is attained only once.

(b) Since $b>b_c$, by looking at the graph of $\varphi$ we see that the equation $b^2\varphi(r)=1$ has two positive zeroes $r_0$ and $r_1$ satisfying $r_s<r_1<\tfrac32 r_s<r_0$. Therefore, 
we have $\{r>0\ |\ b^2\varphi(r)\leq 1\}=(0,r_1]\cup[r_0,\infty)$. Since $\dot r^2=E(1-b^2\varphi(r))\geq0$ and $r\to\infty$, by continuity $r(s)\geq r_0$ on the whole domain of the maximal solution $y$. Consequently, by the conservation of $E$,
\[
|\dot y|^2=E+\frac{2B}{r^3}\leq E+\frac{2B}{r_0^3}=:C^2
\]
on the whole domain of $y$. 
Let us show that $y$ extends to all $s\leq S$. The equation $\ddot y=-3By/|y|^5$ is equivalent to the autonomous first order system
\[
\dot y=v,\qquad \dot v=-\frac{3B\,y}{|y|^5}
\]
on the phase space $(\RR^3\setminus\{0\})\times\RR^3$. Fix $T>0$, put $R:=|y(S)|+CT$, and consider the compact subset
\[
K=\Big\{(y,v)\ \Big|\ \tfrac12 r_0\leq|y|\leq 2R,\ |v|\leq 2C\Big\}
\]
of the phase space. It contains the point $(y(S),\dot y(S))$. By the extension theorem for autonomous systems (see \cite{Arnold1973}, Chapter 2, \textsection 7.7), the solution can be extended backward either indefinitely or until its phase curve reaches the boundary of $K$. As long as $s\in[S-T,S]$ and the solution is defined, we have $|y(s)|\geq r_0$, $|\dot y(s)|\leq C$, and 
\[
|y(s)|\leq|y(S)|+\Big|\int_s^S\dot y(\sigma)\,d\sigma\Big|\leq |y(S)|+CT=R ,
\]
so the phase curve stays in the interior of $K$. Hence it can reach the boundary of $K$ only at some $s<S-T$, i.e., the solution is defined on $[S-T,\infty)$. Since $T$ is arbitrary, $y$ is defined on $\RR$. 

Suppose that $r(s)\leq R$ for some $R$ on a half-line $s\in (-\infty,s_1]$. 
Recalling formula \eqref{eq:ddot_r}, since 
$r(s)\geq r_0$, we get $\ddot r(s)\geq c_R$ for all $s\in (-\infty,s_1]$ where $c_R=|L|^2(2r_0-3r_s)/(2R^4)>0$. Using the Taylor's formula with the Lagrange form of the remainder, to second order, we get $r(s)= r(s_1)+\dot r(s_1)(s-s_1)+\tfrac12\ddot r(\xi)(s-s_1)^2$ for some $\xi\in [s,s_1]$. Since $\ddot r(\xi)\geq c_R>0$, we get $r(s)\to \infty$ as $s\to-\infty$, contradicting the assumption that $r(s)\leq R$ for all $s\in (-\infty,s_1]$. Hence $r$ is unbounded on every half-line $(-\infty,s_1]$. Since $\ddot r>0$, the derivative $\dot r$ is strictly increasing. If $\dot r\geq0$ on $\RR$, then $r$ is non-decreasing and $r(s)\leq r(s_1)$ for all $s\leq s_1$, which is not true because $r(s)$ is not bounded on any half-line. Therefore $\dot r(s_1)<0$ for some $s_1$, and then $\dot r(s)\leq\dot r(s_1)<0$ for all $s\leq s_1$, so
\[
r(s)=r(s_1)-\int_s^{s_1}\dot r(\sigma)\,d\sigma\geq r(s_1)+|\dot r(s_1)|\,(s_1-s)\longrightarrow\infty,\qquad s\to-\infty .
\]
\qed

\begin{lemma}
\label{le:asymptote}
\begin{enumerate}
\item[(a)] Let $y$ be as in Lemma \ref{le:radial} with $E>0$ and $r(s)\to\infty$ as $s\to+\infty$. Then the limits $q_+=\lim_{s\to+\infty}\dot y(s)$ and $\xi_+=\lim_{s\to+\infty}(y(s)-sq_+)$ exist, $|q_+|=\sqrt E$, $\xi_+\times q_+=L$, and
\[
y(s)=\xi_++s\,q_++O(s^{-2}),\qquad \dot y(s)=q_++O(s^{-3}),\qquad s\to+\infty .
\]
\item[(b)] Let $(q,f)\in TS^2$ with $f\neq0$ and put $B=\tfrac{r_s}{2}|f|^2$. There is a unique solution $y:[S,\infty)\to\RR^3\setminus\{0\}$ of $\ddot y=-3By/|y|^5$, for some $S>0$, such that $y(s)-f-sq\to0$ as $s\to+\infty$. Moreover, $S$ can be chosen locally uniformly in $(q,f)$, and $y(s)$ and $\dot y(s)$ depend smoothly on $(q,f)$.
\end{enumerate}
\end{lemma}
\proof
(a) Since $\dot r^2=E-|L|^2\varphi(r)\to E$, we have $r(s)\geq \tfrac12\sqrt E\,s$ for large $s$, so $|\ddot y|=3B/r^4=O(s^{-4})$. Hence $\dot y(s)=\dot y(0) +\int_0^s \ddot y(\sigma)d\sigma$ has a limit $q_+$ as $s\to \infty$ and $\dot y-q_+=O(s^{-3})$. Then $y-sq_+$ has an integrable derivative, so it has a limit $\xi_+$, and $y-sq_+-\xi_+=O(s^{-2})$. Finally $|q_+|^2=\lim(E+2B/r^3)=E$ and $L=y\times\dot y\to\xi_+\times q_+$.

(b) By integrating twice the differential equation we get that a function $y$ with $y(s)-f-sq\to 0$ solves the differential equation on $[S,\infty)$ if and only if it solves the integral equation
\begin{equation}\label{eq:int_eq}
y(s)=f+s\,q+\int_s^\infty(\sigma-s)\,F\big(y(\sigma)\big)\,d\sigma,\qquad F(y)=-\frac{3B\,y}{|y|^5}.
\end{equation}
Let us define the following complete metric space
\[
X_S:=\Big\{y\in C([S,\infty),\RR^3)\ \Big|\ \sup_{s\geq S}|y(s)-f-sq|\leq 1\Big\},
\qquad d(y,z)=\sup_{s\geq S}|y(s)-z(s)| ,
\]
where $C([S,\infty),\RR^3)$ denotes the space of continuous functions
$y: [S,\infty)\to \RR^3$. Since $f\perp q$, we have $|f+sq|=\sqrt{|f|^2+s^2}\geq s$, so 
\begin{equation}\label{eq:y_low}
|y(s)|\geq |f+sq|-|y(s)-f-sq|\geq s-1\ge s/2 \qquad 
\forall y\in X_S,\qquad S\geq 2.
\end{equation}
We claim that the RHS of the integral equation maps $X_S$ to itself provided $S$ is sufficiently big. Indeed, we have 
\[
|F(y(\sigma))|\leq 3B|y(\sigma)|^{-4}\leq 48 B \sigma^{-4},
\]
where for the last inequality we used \eqref{eq:y_low}. 
Using 
\[
\int_s^\infty(\sigma-s)\sigma^{-k}d\sigma=\frac{s^{2-k}}{(k-1)(k-2)},
\] 
we get that the RHS of the integral equation differs from $f+sq$ by at
most $48B \int_s^\infty (\sigma-s) \sigma^{-4}d\sigma=8B\,s^{-2}\leq
8B \, S^{-2}$. Therefore, if we choose $S\geq \sqrt{8B}$, then the RHS
of the integral equation maps $X_S$ into itself.

Similarly, we claim that if $S$ is sufficiently big, then the RHS is Lipschitz with constant $<1$. For $y,z\in X_S$ we have
\[
F(y(\sigma))-F(z(\sigma))=\int_0^1 DF\big(z(\sigma)+t(y(\sigma)-z(\sigma))\big)\,dt\cdot\big(y(\sigma)-z(\sigma)\big),
\]
where $DF$ is the Jacobi matrix of $F$. Since
$DF(y)=-\tfrac{3B}{|y|^5}\big(I-5\,\hat y\hat y^{T}\big)$ with $\hat
y=y/|y|$, the operator norm of $DF(y)$ is $12B|y|^{-5}$. The segment
between $y(\sigma)$ and $z(\sigma)$ lies in the ball of radius $1$
around $f+\sigma q$, hence
$|z(\sigma)+t(y(\sigma)-z(\sigma))|\geq\sigma/2$ by \eqref{eq:y_low}. Therefore $|F(y(\sigma))-F(z(\sigma))|\leq 2^5\cdot12B\,\sigma^{-5}\,d(y,z)$, and
\[
\int_s^\infty (\sigma-s)\, |F(y(\sigma))-F(z(\sigma))|\, d\sigma\leq 
2^5\cdot 12\,B\, d(y,z)\int_s^\infty (\sigma-s)\, \sigma^{-5}\, d\sigma=32B\,s^{-3}\,d(y,z).
\]
So the RHS of the integral equation is Lipschitz on $X_S$ with
constant at most $32B\,S^{-3}$. In other words, we proved that the RHS of the integral equation maps $X_S$ to itself and it is a contraction for $S$ large enough. This gives existence and uniqueness.

Finally, let us prove the smooth dependence on $(q,f)$. Fix $(q_0,f_0)\in TS^2$ with $f_0\neq0$, and choose $S\geq2$ and a neighborhood $V\subset TS^2$ of $(q_0,f_0)$ such that $8BS^{-2}<1$ and $32BS^{-3}<1$ for all $(q,f)\in V$. Writing $y=f+sq+e$, the integral equation \eqref{eq:int_eq} becomes $e=T(q,f,e)$, where
\[
T(q,f,e)(s)=\int_s^\infty(\sigma-s)\,F\big(f+\sigma q+e(\sigma)\big)\,d\sigma
\]
and $e$ runs over the open unit ball $X$ of the Banach space $C_b([S,\infty),\RR^3)$ of bounded continuous functions with the sup norm. Since $F$ is homogeneous of degree $-4$, we have $|D^kF(y)|\leq C_kB|y|^{-4-k}$, and a derivative with respect to $q$ produces a factor $\sigma$. Hence the same estimates as above show that $T:V\times X\to C_b([S,\infty),\RR^3)$ is $C^\infty$, with $\|T(q,f,e)\|\leq 8BS^{-2}<1$ and $\|D_eT\|\leq32BS^{-3}<1$. In particular, ${\rm id}-D_eT$ is invertible, and by the implicit function theorem in Banach spaces, applied to $e-T(q,f,e)=0$, the fixed point $e$ depends smoothly on $(q,f)$. Therefore $y(s)=f+sq+e(s)$ and $\dot y(s)=q-\int_s^\infty F(y(\sigma))\,d\sigma$ depend smoothly on $(q,f)$.
\qed

\paragraph{Proof of Theorem \ref{th:scattering}.}
{\em The map is well defined.} Let $\gamma$ be a future-directed scattering null geodesic. If $L=0$, then by Lemma \ref{le:central}(c) $\dot r^2=P^2r_s^2$ is constant, so $r$ is an affine function of $s$ and cannot tend to $\infty$ at both ends. Hence $L\neq 0$, and Lemma \ref{le:radial}(a) applies with $E=P^2r_s^2$ (see Lemma \ref{le:central}(b)). Thus $b=|L|/(Pr_s)>b_c$ and $r\geq r_0>\tfrac32r_s$ along $\gamma$. By Lemma \ref{le:asymptote}(a) the limits $q_+$ and $\xi_+$ exist, $|q_+|=Pr_s>0$, and 
\[
|f|=|\xi_+\times q|=\frac{|L|}{|q_+|}=b>b_c .
\]
Under the reparametrization $s\mapsto as+c$, the asymptote $\xi_++sq_+$ becomes $(\xi_++cq_+)+s\,(aq_+)$, which does not change $(q,f)$, and time translations do not change $y$. So we get a map $\Phi:\mathcal{S}\to\{(q,f)\in TS^2\ |\ |f|>b_c\}$.

{\em Injectivity.} Let $\gamma_1,\gamma_2$ be future-directed scattering null geodesics with $\Phi(\gamma_1)=\Phi(\gamma_2)=(q,f)$. After affine reparametrizations we may assume that $q_+=q$ and $\xi_+=f$ for both of them. Then $|L|=|f|$ for both, so both curves $y_1$ and $y_2$ solve $\ddot y=-3By/|y|^5$ with $B=\tfrac{r_s}2|f|^2$, and $y_i(s)-f-sq\to0$. By Lemma \ref{le:asymptote}(b), $y_1=y_2$ for large $s$, hence for all $s$. In particular $P_1r_s=P_2r_s=|q|=1$ and the functions $r$ agree. By the definition of $P$,
\[
\frac{\dot v}{v}=\frac{P+\dot r/r_s}{1-r_s/r}
\]
for both geodesics, and the RHS is the same function of $s$. Hence $v_2=Cv_1$ for some $C>0$, that is, $\gamma_2$ is a time translation of $\gamma_1$.

{\em Surjectivity.} Let $(q,f)\in TS^2$ with $|f|>b_c$. Let $y$ be the solution of Lemma \ref{le:asymptote}(b) with $B=\tfrac{r_s}{2}|f|^2$. By the proof of Lemma \ref{le:asymptote}(a), $L=y\times\dot y=\lim(f+sq)\times q=f\times q$, so $|L|=|f|$ and $B=\tfrac{r_s}2|L|^2$; moreover $E=\lim|\dot y|^2=1$, so $b=|L|/\sqrt E=|f|>b_c$. By Lemma \ref{le:radial}(b), $y$ extends to $\RR$, $r\geq r_0>\tfrac32 r_s$, and $r\to\infty$ as $s\to\pm\infty$. 

Let us lift $y$ to a null geodesic. Put $P:=1/r_s$, fix $s_1\in\RR$, and put
\[
v(s):=\exp\int_{s_1}^s\frac{P+\dot r(\sigma)/r_s}{1-r_s/r(\sigma)}\,d\sigma,\qquad x(s):=r_s\,\frac{y(s)}{|y(s)|},\qquad s\in\RR .
\]
Since $r\geq r_0>r_s$, the integrand is continuous on $\RR$, so $v>0$ is defined on all of $\RR$, and $\gamma=(v,y)$ is a curve in $M^+_{\rm Kr}$ defined for all $s\in\RR$. Let us check that $\gamma$ is a geodesic. By construction the function $P$ of Lemma \ref{le:integrals} is constant along $\gamma$. Since $\mathcal{L}$ depends on $v$ only through $\dot v/v$, we have $\partial\mathcal{L}/\partial v=-(\dot v/v)\,\partial\mathcal{L}/\partial\dot v$, so the Euler--Lagrange equation for $v$ is equivalent to $\tfrac{d}{ds}\big(v\,\partial\mathcal{L}/\partial\dot v\big)=\tfrac{d}{ds}(2r_s^2P)=0$, which holds. Since $L=y\times\dot y=\tfrac{r^2}{r_s^2}\,x\times\dot x$ is constant, we get $x\times\tfrac{d}{ds}(r^2\dot x)=0$, so the Euler--Lagrange equation for $x$ holds with $\lambda=-\tfrac{d}{ds}(r^2\dot x)\cdot x/r_s^4$, and the constraint $x^2=r_s^2$ holds by definition. Finally, $|\dot y|^2-2B/r^3=E=1=P^2r_s^2$, so by Lemma \ref{le:central} the curve $\gamma$ is null, i.e., the energy function $\sum_q\dot q\,\partial\mathcal{L}/\partial\dot q-\mathcal{L}=r_s^2H$ vanishes identically. As in the proof of Lemma \ref{le:integrals}, its derivative along any curve is $\sum_q\dot q\,\big(\tfrac{d}{ds}\tfrac{\partial\mathcal{L}}{\partial\dot q}-\tfrac{\partial\mathcal{L}}{\partial q}\big)$, and all terms except the one with $q=r$ vanish. Hence $\dot r$ times the Euler--Lagrange expression for $r$ vanishes identically. Since $\dot r$ vanishes only at the point of closest approach (see Lemma \ref{le:radial}(a)), the Euler--Lagrange equation for $r$ holds everywhere by continuity. Thus $\gamma$ is a null geodesic defined on $\RR$ with $P>0$, it is scattering because $r\to\infty$ as $s\to\pm\infty$, and by construction $q_+=q$ and $\xi_+=f$, i.e., $\Phi(\gamma)=(q,f)$.

{\em The last statement.} The equality $|f|=b$ was proved above using Lemma \ref{le:asymptote}(a), and the statement about the minimal value of $r$ is Lemma \ref{le:radial}(a).
\qed
%%%%%%%%%%%%%%%%%%%%%%%%%%%%%%%%%%%%%%%%%%%%%%%%%%%%%%%%%%%%%%%%%%%%%%%%%%
%%%%%%%%%%%%%%%%%%%%%%%%%%%%%%%%%%%%%%%%%%%%%%%%%%%%%%%%%%%%%%%%%%%%%%%%%%

\section{The lens map}
\label{sec:lens-map}
%%%%%%%%%%%%%%%%%%%%%%%%%%%%%%%%%%%%%%%%%%%%%%%%%%%%%%%%%%%%%%%%%%%%%%%%%%

A \emph{lens configuration} consists of a gravitational mass center,
called the \emph{lens}, an observer $O$, and a source plane (see
Figure \ref{fig:asymptotic}). We place the lens at the origin and call the line through $O$ and the lens the {\em optical axis}. 
The plane through the lens orthogonal to the optical axis is called the {\em lens plane}. We will assume that the {\em source plane} is parallel to the lens plane and that the observer $O$ and the source plane are in different half-spaces with respect to the lens plane. 
In other words, the lens is between the observer and the source.
Let $D_L$, $D_S$, and $D_{LS}=D_S-D_L$ be respectively the distance from the observer to the lens plane, from the observer to the source plane, and between the lens plane and the source plane.  We put $d_L=D_L/D_S$ and $d_{LS}=D_{LS}/D_S$.
\begin{definition}
\label{de:telescope}
Suppose that we have a lens configuration with an observer $O$. 
\begin{itemize}
\item[(a)] The plane parallel to the lens plane at distance $1$ from the observer is called the {\em telescope plane}.
\item[(b)] For a point $S\neq O$, the intersection of the line $OS$ with the telescope plane is called the {\em telescope image } of $S$.
\item[(c)] For a direction at $O$ pointing in the half-space containing the lens, the intersection of the corresponding ray from $O$ with the telescope plane is called {\em telescope image} of the direction.
\end{itemize}
\end{definition}
The telescope plane will be identified with $\RR^2$ by taking its intersection with the optical axis as the origin. Then the telescope image of a point $S$ on the source plane is a vector $\beta\in\RR^2$. By similar triangles, the point of the source plane with telescope image $\beta$ is $D_S\beta$, where the points of the lens plane and of the source plane are identified with vectors in $\RR^2$ via their intersections with the optical axis. Similarly, the telescope image of a direction is a vector $\theta\in \RR^2$. Note that the direction makes the angle $\arctan|\theta|$ with the optical axis.

\subsection{The deflection angle}
\label{sec:deflection}
Throughout this section $\gamma$ is a real scattering null geodesic, parametrized so that $E=P^2r_s^2=1$ (see Lemma \ref{le:central}). Then $|q_\pm|=1$ by Lemma \ref{le:asymptote}, the impact parameter is $b=|L|$, and $B=\tfrac{r_s}{2}b^2$. We put
\[
\delta:=\frac{r_s}{b}.
\]
The motion takes place in the plane orthogonal to $L$. Let $\vartheta$ be the polar angle in this plane, oriented so that $|L|=r^2\dot\vartheta$, i.e., $\dot\vartheta=b/r^2>0$. As $s$ runs from $-\infty$ to $+\infty$, the polar angle increases by $\pi+\Delta$, where $\Delta$ is the {\em deflection angle}: the direction $q_+$ is obtained from $q_-$ by the rotation by $\Delta$ in the plane of the orbit. By Lemma \ref{le:radial}, $r(s)$ decreases from $\infty$ to $r_0$ and then increases from $r_0$ to $\infty$, and on each of these two branches $|\dot r|=\sqrt{1-b^2\varphi(r)}$. Hence $d\vartheta/dr=\pm b/(r^2\sqrt{1-b^2\varphi(r)})$ and
\begin{align}
\label{deflection}
\Delta = 2\int_{r_0}^\infty\frac{b\,dr}{r^2\sqrt{1-b^2\varphi(r)}}-\pi
=2\int_0^{w_0}\frac{dw}{\sqrt{\delta^2-w^2+w^3}}-\pi
= 2\delta + \frac{15\pi}{16}\,\delta^2 + \frac{16}{3}\,\delta^3+O(\delta^4),
\end{align}
where we substituted $w=r_s/r$, and $w_0=r_s/r_0$ is the smallest positive zero of $w^3-w^2+\delta^2$. The expansion is well known (see \cite{KeetonPetters2005}, with $r_s=2M$).

\begin{lemma}
\label{le:deflection}
Regarded as a function of the impact parameter $b\in(b_c,\infty)$, the deflection angle $\Delta$ is a strictly decreasing bijection onto $(0,\infty)$. In particular, there are unique $b_1$ and $b_2$ with $\Delta(b_1)=\pi$ and $\Delta(b_2)=\pi/2$; numerically $b_1\approx 2.678\,r_s$ and $b_2\approx 3.084\,r_s$.
\end{lemma}
\proof
Since $\delta^2=w_0^2-w_0^3$, the substitution $w=w_0t$ in the second integral of \eqref{deflection} gives
\begin{align}
\label{deflection-t}
\Delta+\pi=2\int_0^1\frac{dt}{\sqrt{(1-t)\big((1+t)-w_0(1+t+t^2)\big)}}
=2\int_0^1\frac{dt}{\sqrt{1-t^2}\,\sqrt{1-w_0\,g(t)}},
\end{align}
where $g(t):=\frac{1+t+t^2}{1+t}.$ Since $b^2=\tfrac{r_s^2}{w_0^2-w_0^3}$, we get that $b$ is a decreasing function of $w_0$ for $w_0\in (0,\tfrac23)$. In other words, when $w_0$ increases from $0$ to $\tfrac23$, then $b$ decreases from $\infty$ to $b_c$. It is sufficient to analyze the dependence of $\Delta$ on $w_0$.  
On $[0,1]$ we have $1\leq g(t)\leq \tfrac32$, with $g(t)=\tfrac32$ only at $t=1$. Hence for $w_0\in(0,\tfrac23)$ the integrand is finite on $[0,1)$, and it is strictly increasing in $w_0$, so $\Delta$ is a strictly increasing function of $w_0$. As $w_0\to0$ the integral tends to $2\int_0^1dt/\sqrt{1-t^2}=\pi$, and as $w_0\to\tfrac23$ the integrand behaves like $(1-t)^{-1}$ near $t=1$, so $\Delta\to\infty$. This is exactly what we need to prove.
\qed

\begin{lemma}
\label{le:deflection-bounds}
For every $b>b_c$ we have $w_0\geq\delta$ and
\[
2w_0\ \leq\ \Delta\ \leq\ 2w_0+\Big(\frac{15\pi}{16}-1\Big)\,w_0^2\Big(1-\frac{3w_0}{2}\Big)^{-5/2}.
\]
In particular, if $b\geq b_*:=3\sqrt{3/2}\;r_s\approx 3.674\,r_s$, then
\[
2\delta\ \leq\ \Delta\ \leq\ 2\delta+20\,\delta^2 .
\]
\end{lemma}
\proof
From $\delta^2=w_0^2(1-w_0)$ we get $w_0=\delta/\sqrt{1-w_0}\geq\delta$. For $0\leq x<1$, Taylor's formula with the Lagrange remainder gives
\[
1+\frac x2\ \leq\ (1-x)^{-1/2}\ \leq\ 1+\frac x2+\frac38\,x^2(1-x)^{-5/2}.
\]
We apply this to $x=w_0g(t)\leq\tfrac32w_0$ in \eqref{deflection-t}. Since $g(t)=t+\tfrac1{1+t}$, the substitution $t=\cos\vartheta$ gives
\[
\int_0^1\frac{dt}{\sqrt{1-t^2}}=\frac\pi2,\qquad
\int_0^1\frac{g(t)\,dt}{\sqrt{1-t^2}}=1+1=2,\qquad
\int_0^1\frac{g(t)^2\,dt}{\sqrt{1-t^2}}=\frac\pi4+(\pi-2)+\frac23=\frac{5\pi}4-\frac43 .
\]
Hence $\Delta+\pi\geq\pi+2w_0$ and $\Delta+\pi\leq\pi+2w_0+\tfrac34\big(\tfrac{5\pi}{4}-\tfrac43\big)w_0^2(1-\tfrac32w_0)^{-5/2}$, which is the first claim, because $\tfrac34(\tfrac{5\pi}4-\tfrac43)=\tfrac{15\pi}{16}-1$.

Suppose now that $b\geq b_*$. Then, since $w_0^2(1-w_0)$ is increasing
in $w_0\in(0,\tfrac23)$ and
\[
w_0^2(1-w_0)=(r_s/b)^2\leq (r_s/b_*)^2 = \tfrac2{27}=(1/3)^2(1-1/3),
\]
we have $w_0\leq\tfrac13$. Then $(1-\tfrac32w_0)^{-5/2}\leq 2^{5/2}$
and $w_0=(1-w_0)^{-1/2} \delta \leq\sqrt{3/2}\,\delta$. Moreover $(1-w_0)^{-1/2}\leq 1+w_0$, because $(1+x)^2(1-x)=1+x-x^2-x^3\geq1$ for $0\leq x\leq\tfrac13$, so $w_0\leq\delta(1+w_0)\leq\delta+\sqrt{3/2}\,\delta^2$. Therefore
\[
\Delta\leq 2\delta+2\sqrt{3/2}\,\delta^2+\Big(\frac{15\pi}{16}-1\Big)\cdot\frac32\cdot2^{5/2}\,\delta^2\leq 2\delta+20\,\delta^2,
\]
since $2\sqrt{3/2}<2.45$ and $(\tfrac{15\pi}{16}-1)\cdot\tfrac32\cdot 2^{5/2}<16.6$. The lower bound $\Delta\geq2w_0\geq2\delta$ was proved above.
\qed

\begin{remark}
Our choice of $b_*$ in Lemma \ref{le:deflection-bounds} satisfies $b_*>b_2$, so for $b\geq b_*$ the deflection angle is acute, $0<\Delta<\pi/2$, by Lemma \ref{le:deflection}. As $b$ approaches $b_c$, the deflection angle tends to infinity and the light ray winds around the lens before leaving it. The approximation of the light ray by its two asymptotes remains accurate far from the lens (Lemma \ref{le:asymptote-error} holds for every $b>b_c$), but the deflection angle is no longer small, so the expansion in $\delta$ and the thin lens approximation break down. The rays with $\Delta$ close to $2\pi n$, $n\geq1$, give rise to the so-called relativistic images, which require a separate treatment (see, e.g., \cite{VirbhadraEllis2000,Bozza2002}).
\end{remark}

\subsection{Asymptotic approximations}
\label{sec:asymptotic}

Let us define an \emph{asymptotic light ray} to be the broken line formed by the two asymptotes of a scattering light ray $\gamma$ such that $\Delta(b)<\tfrac\pi2+\phi$, where $b$ is the impact parameter of $\gamma$ and $\phi\in[0,\tfrac\pi2)$ is the angle between its outgoing asymptote and the optical axis. Since $\phi<\tfrac\pi2$, the inequality implies $\Delta(b)<\pi$, i.e., $b>b_1$, so $\gamma$ does not wind around the lens. It also guarantees that the incoming asymptote of $\gamma$ meets the source plane at a single point (see the proof of Proposition \ref{pr:exact-lens}).

Let $\theta$ be a point of the telescope plane, put $\phi=\arctan|\theta|$, and let $b=D_L\sin\phi$ be the distance from the lens to the line through $O$ and $\theta$. If $b>b_c$, then by Theorem \ref{th:scattering} this line is the outgoing asymptote of a unique scattering light ray, up to an affine reparametrization. Hence, if $\Delta(b)<\tfrac\pi2+\phi$, there is a unique asymptotic light ray through $O$ whose outgoing asymptote has telescope image $\theta$. Its incoming asymptote meets the source plane at a point whose telescope image we denote by $\beta$. The resulting map $\theta\mapsto\beta$ is called the \emph{asymptotic lens map}. The domain of the asymptotic lens map is described by the following simple lemma.
\begin{lemma}
\label{le:domain}
Let $\mathcal D$ be the set of points $\theta$ of the telescope plane such that, with $\phi=\arctan|\theta|$ and $b=D_L\sin\phi$, we have $b>b_c$ and $\Delta(b)<\tfrac\pi2+\phi$. Then $\mathcal D$ is nonempty if and only if $D_L>b_1$. In that case, the equation $\Delta(D_L\sin\phi)=\tfrac\pi2+\phi$ has a unique solution $\phi_\sharp\in(0,\tfrac\pi2)$, and
\[
\mathcal D=\{\theta\ |\ |\theta|>\tan\phi_\sharp\}.
\]
Moreover, $b_\sharp:=D_L\sin\phi_\sharp$ satisfies $b_1<b_\sharp<b_2$, and $b_\sharp\to b_2$ as $D_L/r_s\to\infty$.
\end{lemma}
\proof
Put $\phi=\arctan|\theta|\in[0,\tfrac\pi2)$. If $D_L\leq b_c$, then $D_L\sin\phi<b_c$ for all $\phi$, so $\mathcal D=\emptyset$; since $b_c<b_1$, the statement holds in this case. Suppose that $D_L>b_c$ and let $\phi_c\in(0,\tfrac\pi2)$ be defined by $D_L\sin\phi_c=b_c$. Then $b>b_c$ if and only if $\phi>\phi_c$, and on $(\phi_c,\tfrac\pi2)$ we consider the continuous function
\[
g(\phi)=\Delta(D_L\sin\phi)-\tfrac\pi2-\phi .
\]
By Lemma \ref{le:deflection}, $\Delta$ is strictly decreasing, and $D_L\sin\phi$ is strictly increasing in $\phi$, so $g$ is strictly decreasing. As $\phi\to\phi_c^+$ we have $D_L\sin\phi\to b_c^+$, so $\Delta\to\infty$ and $g\to+\infty$. As $\phi\to\tfrac\pi2^-$ we have $g(\phi)\to\Delta(D_L)-\pi$. Since $\mathcal D=\{\theta\ |\ \phi>\phi_c,\ g(\phi)<0\}$, it is nonempty if and only if $\Delta(D_L)<\pi$, i.e., $D_L>b_1$. In that case $g$ has a unique zero $\phi_\sharp\in(\phi_c,\tfrac\pi2)$, and $g(\phi)<0$ if and only if $\phi>\phi_\sharp$, which gives the description of $\mathcal D$.

Put $b_\sharp=D_L\sin\phi_\sharp$. Then $\Delta(b_\sharp)=\tfrac\pi2+\phi_\sharp\in(\tfrac\pi2,\pi)$, so $b_1<b_\sharp<b_2$ by Lemma \ref{le:deflection}. Finally, $\sin\phi_\sharp=b_\sharp/D_L<b_2/D_L$, so $\phi_\sharp\to0$ and $\Delta(b_\sharp)\to\tfrac\pi2$ as $D_L/r_s\to\infty$. Since $\Delta$ is a strictly decreasing continuous bijection $(b_c,\infty)\to(0,\infty)$, its inverse is continuous, and $b_\sharp\to\Delta^{-1}(\tfrac\pi2)=b_2$.
\qed

\begin{figure}[ht]
\centering
\begin{tikzpicture}[scale=1.35,>=Stealth]
% optical axis and the three planes (O at x=0, telescope plane x=1, lens plane x=4, source plane x=7.5)
\draw[gray] (-0.3,0)--(7.9,0);
\draw[gray] (1,-1.6)--(1,2.0) node[above,font=\small]{telescope plane};
\draw[gray] (4,-1.6)--(4,2.0) node[above,font=\small]{lens plane};
\draw[gray] (7.5,-1.6)--(7.5,2.0) node[above,font=\small]{source plane};
% points
\fill (0,0) circle (1.5pt) node[below]{$O$};
\fill (4,0) circle (1.8pt) node[below right]{\small lens};
\fill (7.5000,-0.5758) circle (1.5pt) node[right]{$S'$};
\fill[red!65] (7.5000,-1.1758) circle (1.5pt) node[right,red!65]{$S$};
% the light ray (sketch)
\draw[gray!70,line width=0.9pt] (7.500,-0.576) -- (7.223,-0.389) -- (6.969,-0.219) -- (6.736,-0.064) -- (6.522,0.076) -- (6.325,0.203) -- (6.144,0.318) -- (5.977,0.422) -- (5.824,0.516) -- (5.682,0.600) -- (5.552,0.677) -- (5.432,0.745) -- (5.320,0.807) -- (5.217,0.862) -- (5.121,0.911) -- (5.033,0.955) -- (4.950,0.993) -- (4.872,1.028) -- (4.800,1.057) -- (4.731,1.083) -- (4.667,1.106) -- (4.606,1.125) -- (4.547,1.141) -- (4.491,1.154) -- (4.437,1.165) -- (4.385,1.173) -- (4.334,1.179) -- (4.283,1.182) -- (4.233,1.184) -- (4.183,1.183) -- (4.133,1.181) -- (4.081,1.177) -- (4.029,1.171) -- (3.975,1.163) -- (3.919,1.154) -- (3.861,1.143) -- (3.800,1.130) -- (3.736,1.115) -- (3.668,1.098) -- (3.596,1.079) -- (3.518,1.059) -- (3.436,1.036) -- (3.347,1.011) -- (3.252,0.984) -- (3.150,0.954) -- (3.039,0.921) -- (2.919,0.885) -- (2.789,0.846) -- (2.649,0.804) -- (2.496,0.758) -- (2.330,0.708) -- (2.150,0.653) -- (1.954,0.593) -- (1.741,0.529) -- (1.509,0.458) -- (1.257,0.382) -- (0.982,0.298) -- (0.682,0.207) -- (0.356,0.108) -- (0.000,0.000);
% the asymptotic light ray: the two asymptotes of gamma, meeting at K
\draw[thick,red!65] (7.5000,-1.1758)--(4.2314,1.3089)--(0,0);
\draw[dashed,red!65] (4.2314,1.3089)--(3.5946,1.7931);
\fill[red!65] (4.2314,1.3089) circle (1.2pt);
% line of sight to S and telescope images
\draw[dotted,red!65] (0,0)--(7.5000,-1.1758);
\fill (1,0.3093) circle (1.3pt) node[above left=-1pt]{$\theta$};
\fill[red!65] (1,-0.1568) circle (1.3pt) node[below left=-1pt,red!65]{$\beta$};
% impact parameters
\draw[densely dotted] (4,0)--(3.6507,1.1293) node[midway,left=-1pt]{\small $b$};
\draw[densely dotted] (4,0)--(4.7154,0.9410) node[midway,right=-1pt]{\small $b$};
% angle phi at O
\draw (0.7,0) arc (0:17.19:0.7);
\node at (0.52,0.075) {\scriptsize $\phi$};
% deflection angle Delta at K (two small arcs)
\draw ($(4.2314,1.3089)+(142.76:0.6)$) arc (142.76:197.19:0.6);
\draw ($(4.2314,1.3089)+(142.76:0.67)$) arc (142.76:197.19:0.67);
\node at ($(4.2314,1.3089)+(169.97:0.92)$) {\small $\Delta$};
% distances
\draw[<->] (0,-1.6)--(4,-1.6) node[midway,below]{\small $D_L$};
\draw[<->] (4,-1.6)--(7.5,-1.6) node[midway,below]{\small $D_{LS}$};
\draw[<->] (0,-1.15)--(1,-1.15) node[midway,below]{\small $1$};
\end{tikzpicture}
\caption{The gray curve is a light ray $\gamma'$ from $S'$ to $O$. The red broken line is its asymptotic approximation: the two asymptotes of another light ray $\gamma$, with impact parameter $b$, whose outgoing asymptote passes through $O$ in the direction from which $\gamma'$ arrives. The incoming asymptote of $\gamma$ meets the source plane at a point $S$ near $S'$, but in general $S\neq S'$. The points $\theta$ and $\beta$ of the telescope plane are the telescope images of the direction of the outgoing asymptote and of $S$.}
\label{fig:asymptotic}
\end{figure}
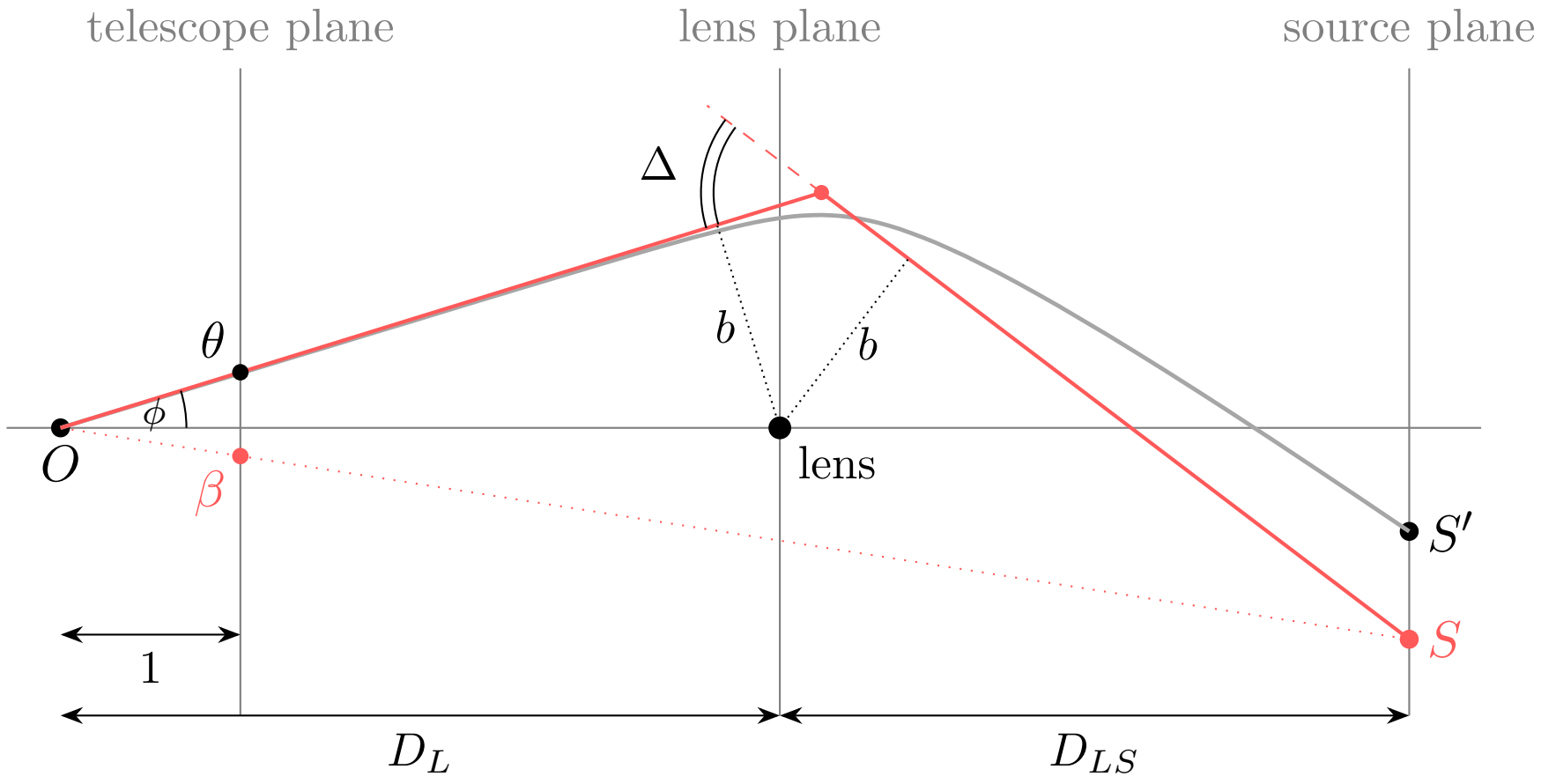

Given a scattering light ray $\gamma'$ arriving at $O$ from a
direction with telescope image $\theta\in\mathcal D$, we call the asymptotic light ray
through $O$ with image $\theta$ the \emph{asymptotic approximation} of
$\gamma'$. Note that it is formed by the asymptotes of a light ray
$\gamma$ which in general is different from $\gamma'$: the asymptotes
of $\gamma'$ pass only near $O$ and near the source -- see Figure
\ref{fig:asymptotic}.  

\begin{lemma}
\label{le:symmetry}
Let $\gamma$ be a scattering null geodesic, let $s_0$ be the unique
value of the geodesic parameter $s$ at which $r=|y|$ is minimal (see Theorem \ref{th:scattering}), let $p=y(s_0)/|y(s_0)|$, and let $R$ be the reflection of $\RR^3$ in the plane $\Pi_\gamma$ spanned by $p$ and the angular momentum $L$. Then
\[
y(2s_0-s)=R\,y(s)\qquad \text{for all } s\in\RR .
\]
In particular $q_-=-Rq_+$, and the incoming asymptote of $y$ is the image under $R$ of the outgoing one.
\end{lemma}
\proof
The curve $\tilde y(s)=R\,y(2s_0-s)$ solves the same equation $\ddot
y=-3By/|y|^5$, because $R$ is orthogonal and the equation is invariant
under $s\mapsto -s$. We have $\tilde y(s_0)=y(s_0)$, because
$y(s_0)\in\RR p\subset\Pi_\gamma$. Moreover $\dot r(s_0)=0$, so $\dot y(s_0)$
is orthogonal to $p$ and to $L$, that is, $\dot y(s_0)$ is orthogonal
to $\Pi_\gamma$ and $R\dot y(s_0)=-\dot y(s_0)$. Hence $\dot{\tilde
  y}(s_0)=-R\dot y(s_0)=\dot y(s_0)$, and $\tilde y=y$ by the
uniqueness of solutions. 
\qed

\bigskip
\noindent In particular, both asymptotes have distance $b$ from the lens, and the outgoing asymptote is obtained from the incoming one by the rotation by $\Delta$ around the axis $\RR L$ through the lens.

\begin{proposition}
\label{pr:exact-lens}
Let $\theta\in\mathcal D$, $\phi=\arctan|\theta|$, and $b=D_L\sin\phi$. Then the asymptotic lens map is
\[
\beta=\frac{\theta}{|\theta|}\cdot\frac{1}{D_S}\Big(\frac{D_L\sin\phi}{\cos(\Delta-\phi)}-D_{LS}\tan(\Delta-\phi)\Big),\qquad \Delta=\Delta(D_L\sin\phi).
\]
\end{proposition}
\proof
The asymptotic light ray is contained in the plane through $O$, the lens, and the direction $\theta$, because the motion of a scattering light ray is planar (see Lemma \ref{le:central}). Let us work in this plane, with the lens at the origin, the optical axis as the first coordinate axis oriented towards the source, so that
$O=(-D_L,0)$, and the second coordinate axis oriented so that the image $\theta$ lies on its positive half -- see Figure \ref{fig:asymptotic}. Note that the angle between the optical axis and the incoming asymptote (i.e. the asymptote through $S$) is $\pi-(\Delta-\phi)$. Therefore, $q_-=(-\cos(\Delta-\phi),\sin(\Delta-\phi))$ is the direction and $(\sin(\Delta-\phi),\cos(\Delta-\phi))$ is a unit normal vector to the incoming asymptote. Since the distance from the lens to the incoming asymptote is $b$ by Lemma \ref{le:symmetry}, we get that a point $p=(p_1,p_2)$ belongs to the incoming asymptote iff the orthogonal projection of $p$ on the unit normal vector has length $b$, that is, $p\cdot(\sin(\Delta-\phi),\cos(\Delta-\phi))=b$. In particular, if $(p_1,p_2)$ denote the coordinates of the point $S$ where the incoming asymptote meets the source plane, then since $p_1=D_{LS}$, we get $p_2=b/\cos(\Delta-\phi)-D_{LS}\tan(\Delta-\phi)$. Finally, using similar triangles, we get that the telescope image of the source is 
$\beta=\frac{\theta}{|\theta|}\, \frac{p_2}{D_S}$. Recalling the formula for $p_2$ and noting that $b=D_L\sin \phi$ we get the formula that we have to prove. 
\qed

%\noindent The assumption $\Delta(b)<\tfrac\pi2+\phi$ implies $\Delta<\pi$, i.e., $b>b_1$, so the light ray does not wind around the lens. Since $\phi>0$, it holds whenever $\Delta(b)\leq\tfrac\pi2$, i.e., $b\geq b_2\approx3.084\,r_s$. Conversely, if $D_L\gg r_s$, then $\sin\phi=b/D_L$ is small for every $b$ of order $r_s$, so the assumption fails for $b_1<b<b_2$ up to a small correction: those rays turn back towards the side of the observer (retro-lensing).

\subsection{Error estimates}
According to Theorem \ref{th:scattering}, a scattering null geodesic
$\gamma$ is uniquely determined by the pair $(q,f)\in T\mathbb
S^2$. There exists a unique affine parametrization of $\gamma$ such
that $q_+=q$ and $\xi_+=f$ where the notation is the same as in Theorem
\ref{th:scattering}. Indeed, an affine reparametrization $s\mapsto
as+c$ has the following effect: $q_+\mapsto a q_+$ and $\xi_+\mapsto
\xi_++c q_+$. From now on we will always parametrize the scattering
null geodesics in this way. Note that $E=|q_+|^2=1$ and $b=|f|=|L|$.  
\label{sec:errors}
\begin{lemma}
\label{le:asymptote-error}
Let $\gamma$ be a scattering null geodesic with affine parametrization
such that $q_+=q$ and $\xi_+=f$. Let $s$ be a value of the parameter
on the outgoing branch, that is, $\dot r(s)\geq0$, with
$\rho:=r(s)\geq 2b$ where $b=|f|$ is the impact parameter. Then the
distance from $y(s)$ to the outgoing asymptote and the angle between
$\dot y(s)$ and $q_+$ satisfy 
\[
\operatorname{dist}\big(y(s),f+\RR q\big)\leq\frac{r_sb^3}{3\rho^3},\qquad
\tan \Big(\angle\big(\dot y(s),q\big)\Big) \leq\frac{r_sb^3}{\rho^4}.
\]
The same bounds hold for the incoming asymptote at the points of the incoming branch.
\end{lemma}
\proof
Put $n=f/b$ and $e(s)=y(s)-f-sq$. The motion is planar, so $e(s)$ lies
in the plane spanned by $q$ and $n$, and the distance from $y(s)$ to
the asymptote is $|e(s)\cdot n|$. By Lemma \ref{le:asymptote}(a), $e$
and $\dot e$ tend to $0$ as $s\to\infty$, and $\ddot e=\ddot
y=-3By/|y|^5$ with $B=\tfrac{r_s}2b^2$. Recalling the integral
equation \eqref{eq:int_eq} we get
\[
e(s)=\int_s^\infty(\sigma-s)\,\ddot y(\sigma)\,d\sigma,\qquad \dot e(s)=-\int_s^\infty\ddot y(\sigma)\,d\sigma .
\]
In order to find an upper bound for $|e(s)\cdot n|$, we need to find
an upper bound for $|\ddot y(\sigma)\cdot n|$. We have
\begin{equation}\label{eq:ddoty_n}
  |\ddot y(\sigma)\cdot n| =\frac{3B}{r(\sigma)^5}
  |y(\sigma)\cdot n|=
  \frac{3B}{r(\sigma)^5} |b + e(\sigma)\cdot n|,
\end{equation}
where we used that $y(\sigma)= e(\sigma)+f + q \sigma$, $q\cdot
n=0$, and $f\cdot n= b$.

We claim that
\begin{equation}\label{eq:r-bound}
  r(\tau)\geq r(\sigma) + c (\tau-\sigma),\qquad \forall
  \tau\geq \sigma\geq s,
\end{equation}
where $c:= \sqrt{1-b^2/\rho^2}$. By the proof of Lemma
\ref{le:radial}, $\ddot r>0$, so $\dot r$ is 
increasing. Since $\dot r(s)\geq 0$, we get that $\dot r\geq 0$ on
$[s,\infty)$ and hence $r$ is increasing on $[s,\infty)$. Therefore,
$\dot r^2=1-b^2\varphi(r)\geq1-b^2/r^2\geq c^2$, that is, $\dot r \geq
c$ on the interval $[s,\infty)$.  The inequality \eqref{eq:r-bound}
follows by integrating $\dot r\geq c$ in the interval $[\sigma,\tau]$. 

Let us check that $|e(\sigma)|< b$ for all $\sigma\geq s$. Using
the inequality \eqref{eq:r-bound} we get
$|\ddot y(\tau)|= 3B/r(\tau)^4 \leq 3B/(r(\sigma) + c(\tau-\sigma))^4$
and
\[
|e(\sigma)|\leq \int_\sigma^\infty (\tau-\sigma)|\ddot y(\tau)|d\tau
\leq
3B \int_{\sigma}^\infty (\tau-\sigma) \frac{d\tau}{
  (r(\sigma) + c(\tau-\sigma))^4} = \frac{B}{2 c^2 r(\sigma)^2},
\]
where we used the following elementary formulas:
\[
  \int_0^\infty\frac{dt}{(\rho+ct)^k}=\frac{1}{c(k-1)\rho^{k-1}},\qquad
  \int_0^\infty\frac{t\,dt}{(\rho+ct)^{k+1}}=\frac{1}{c^2k(k-1)\rho^{k-1}},\qquad
  k>1.
\]
Using that $B=r_s b^2/2$ and $c^2= 1-b^2/\rho^2\geq 1-1/4=3/4$, we get
$B/(2c^2 r(\sigma)^2)\leq r_s (b/\rho)^2 /3\leq r_s/12 <b$ because for
scattering geodesics $b>b_c= 3\sqrt 3 r_s/2$. This proves that
$|e(\sigma)|<b$. Recalling \eqref{eq:ddoty_n} and \eqref{eq:r-bound},
we get $|\ddot 
y(\sigma)\cdot n|\leq 6B b /r(\sigma)^5\leq 6Bb /(\rho + c(\sigma-s))^5$
and
\[
  \operatorname{dist}\big(y(s),f+\RR q\big) = |e(s)\cdot n| \leq
  6Bb\int_0^\infty\frac{t\,dt}{(\rho+ct)^5}=
  \frac{r_sb^3}{4c^2\rho^3}\leq\frac{r_sb^3}{3\rho^3}.
\]
This proves the first estimate. For the second one, since $\dot y =q
+\dot e$, the tangent of the angle $\angle(\dot y,q)$ is
$|\dot e\cdot n|/(1+\dot e\cdot q)$. The numerator can be estimated as
above, that is,
\[
|\dot e(s)\cdot n|\leq 6Bb\int_0^\infty\frac{dt}{(\rho+ct)^5}=\frac{3r_sb^3}{4c\rho^4}\leq\frac{\sqrt3}{2}\,\frac{r_sb^3}{\rho^4}.
\]
For the denominator, using $|\ddot y(\sigma)| =3B/r(\sigma)^4\leq
3B/(\rho + c (\sigma-s))^4$, we find
\[
  |\dot e(s)\cdot q|\leq
  3B\int_0^\infty\frac{dt}{(\rho+ct)^{4}}=
  \frac{r_sb^2}{2c\rho^3}\leq\frac{1}{8\sqrt3},
\]
where  we used $r_s<b$, $b/\rho\leq1/2$, and $2c\geq \sqrt
3$. Combining the above estimates, we get 
\[
  \tan\Big( \angle\big(\dot y(s),q\big)\Big)\leq
  \frac{|\dot e\cdot n| }{  1-|\dot e\cdot q|} \leq
  \frac{\sqrt3/2}{1-1/(8\sqrt3)}\,\frac{r_sb^3}{\rho^4}\leq
  \frac{r_sb^3}{\rho^4}.
\]
The statement for the incoming branch follows from Lemma \ref{le:symmetry}.
\qed

%\begin{remark}
%The proof shows that the distance is in fact $\tfrac18r_sb^3/\rho^3\,(1+O(b/\rho))$, and the angle is $\tfrac38r_sb^3/\rho^4\,(1+O(b/\rho))$.
%\end{remark}

\paragraph{The true lens map.}
Suppose that the lens configuration is fixed, i.e., the data $(r_s,D_L,D_S)$ are given; in particular, $D_{LS}=D_S-D_L$ is also known. The {\em true lens map} is defined as follows. Let $y(s)$ be a scattering null geodesic passing through the observer, $y(s_O)=O$. We denote by $\theta$ the telescope image of the direction $-\dot y(s_O)$ from which the light ray arrives at $O$. Since a null geodesic is determined by its tangent direction at one point, up to an affine reparametrization, the light ray is determined by $\theta$. If it crosses the source plane before reaching $O$, then the crossing point $S$ is the source in our model, and we denote by $\beta$ the telescope image of $S$. The resulting map $\theta\mapsto\beta$ is the {\em true lens map}. The asymptotic lens map of Section \ref{sec:asymptotic} is obtained in the same way, after replacing the light ray by its asymptotic approximation. It is convenient to introduce the normalized coordinates
\[
\bx=\frac{\theta}{\theta_E},\qquad \by=\frac{\beta}{\theta_E},\qquad \theta_E^2:=2r_s\,\frac{D_{LS}}{D_LD_S}.
\]
The constant $\theta_E$ is the {\em Einstein radius}. We denote the true and the asymptotic lens maps in these coordinates by $\by_{\rm true}(\bx)$ and $\by_{\rm as}(\bx)$, respectively. We would like to estimate the error $|\by_{\rm true}(\bx)-\by_{\rm as}(\bx)|$ in terms of $\theta_E$, assuming that $d_L=D_L/D_S$ is fixed and that $\bx$ varies in the closed annulus $1/R\leq|\bx|\leq R$ for some fixed $R\geq1$.

We use Hardy's notation $f\asymp g$, read ``$f$ is of the same order as $g$''. In our setting $f$ and $g$ are positive functions of $\theta_E$, and $f\asymp g$ means that there are constants $C_1,C_2,\theta_0>0$, depending only on $d_L$ and $R$, such that $f(\theta_E)\leq C_1\,g(\theta_E)$ and $g(\theta_E)\leq C_2\,f(\theta_E)$ for all $0<\theta_E<\theta_0$. For example, $|\theta|=|\bx|\,\theta_E\asymp\theta_E$, and $r_s/D_S=d_L\theta_E^2/(2d_{LS})\asymp\theta_E^2$.

\begin{proposition}
\label{pr:asymptotic-error}
Fix $d_L\in(0,1)$ and $R\geq1$. There are constants $C,\theta_0>0$ such that for $\theta_E<\theta_0$ and $\tfrac1R\leq|\bx|\leq R$ the true lens map and the asymptotic lens map are defined and
\[
|\by_{\rm true}(\bx)-\by_{\rm as}(\bx)|\leq C\,\theta_E^4 .
\]
\end{proposition}
\proof
Recall the notation $d_L=D_L/D_S$, $d_{LS}=D_{LS}/D_S=1-d_L$, and
$r_s/D_S=d_L\theta_E^2/(2d_{LS})$.
All constants below, including the ones implied by the symbols $O$ and $\asymp$, depend only on $d_L$ and $R$, and all estimates hold for $0<\theta_E<\theta_0$. Finitely many times, we replace $\theta_0$ by a smaller positive constant that again depends only on $d_L$ and $R$.
Let $\theta=\theta_E\bx$ with $\tfrac1R\leq|\bx|\leq R$, and $\tan\phi=|\theta|$, so that $\phi\asymp\sin\phi\asymp\theta_E$, while $r_s/D_S\asymp\theta_E^2$. As in Proposition \ref{pr:exact-lens}, we work in the plane through $O$, the lens, and the direction $\theta$, with the lens at the origin, the first coordinate axis along the optical axis oriented towards the source, and the second coordinate axis oriented so that the image lies on its positive half. In this plane $O=(-D_L,0)$ and the source plane is the line $\{p_1=D_{LS}\}$.

{\em Reduction.} For $\psi$ and $c>b_c$ with $\Delta(c)<\tfrac\pi{2} + \psi$, put
\[
G(\psi,c):=\frac{c/D_S}{\cos(\Delta(c)-\psi)}-d_{LS}\tan(\Delta(c)-\psi).
\]
The proof of Proposition \ref{pr:exact-lens} shows the following. Take the line that has distance $c$ to the lens and makes the angle $\psi$ with the optical axis, and rotate it by $-\Delta(c)$ around the lens. Then $D_S\,G(\psi,c)$ is the second coordinate of the point where the rotated line meets the source plane. By Proposition \ref{pr:exact-lens}, the asymptotic lens map is
\[
\by_{\rm as}(\bx)=\beta_{\rm as}/\theta_E,\qquad
\beta_{\rm as}=\tfrac{\theta}{|\theta|}\,G(\phi,b),
\]
where $b:=D_L\sin \phi$ is the impact parameter of the asymptotic light ray. Suppose that the true light ray $\gamma'$ (the gray curve in Figure \ref{fig:asymptotic}), which arrives at $O$ from the direction $\theta$, crosses the source plane at the point $S'=(D_{LS},D_S\,G_{\rm true})$. Then $\by_{\rm true}(\bx)=\beta_{\rm true}/\theta_E$, where $\beta_{\rm true}=\tfrac{\theta}{|\theta|}\,G_{\rm true}$, because the motion is planar. Hence
\[
|\by_{\rm true}(\bx)-\by_{\rm as}(\bx)|=\theta_E^{-1}\,|G_{\rm true}-G(\phi,b)|,
\]
and we have to prove that $|G_{\rm true}-G(\phi,b)|=O(\theta_E^5)$.

Let $b'$ be the impact parameter of $\gamma'$ and let $\phi'$ be the angle between the outgoing asymptote of $\gamma'$ and the optical axis. The outgoing asymptote has distance $b'$ to the lens, and the incoming asymptote is obtained from it by the rotation by $-\Delta(b')$ around the lens. So the incoming asymptote of $\gamma'$ meets the source plane at the point $A=(D_{LS},D_S\,G(\phi',b'))$. We split the estimate as follows:
\begin{equation}
\label{split-error}
|G_{\rm true}-G(\phi,b)|\leq
|G_{\rm true}-G(\phi',b')|+|G(\phi',b')-G(\phi,b)|.
\end{equation}
The first term measures the distance from $S'$ to the incoming asymptote of $\gamma'$, and the second term measures how far the outgoing asymptote of $\gamma'$ is from the line through $O$ with direction $\theta$. Both are controlled by Lemma \ref{le:asymptote-error}, applied at $S'$ and at $O$, respectively. To apply it, we first need the sizes of $b$ and $b'$.

{\em The impact parameters.} We have
\[
\frac{b}{D_S}=d_L \sin \phi \asymp \tan\phi=|\theta|\asymp \theta_E.
\]
Since $r_s/D_S\asymp \theta_E^2$, the ratio $b/r_s \asymp \theta_E^{-1}$ can be made as large as we wish by decreasing $\theta_0$, and so can $D_L/b=d_L/(b/D_S)$ and $D_{LS}/b$. Let us choose $\theta_0$ such that $b\geq b_*$, $D_L\geq2b$, and $D_{LS}\geq2b$. In particular, $\Delta(b)<\tfrac\pi2$ by Lemma \ref{le:deflection} and the remark after Lemma \ref{le:deflection-bounds}, so $\theta\in\mathcal D$ and the asymptotic lens map is defined at $\theta$ (see Lemma \ref{le:domain}).

Let $y(s)$ be a parametrization of $\gamma'$, normalized by $E=1$, with $y(s_O)=O$. Then $|\dot y|^2=1+r_s(b')^2/r^3$ and $|y\times\dot y|=|L|=b'$. At $O$ we have $r=D_L$, and the angle between $\dot y(s_O)$ and $y(s_O)/|y(s_O)|$ is $\phi$, so $b'=D_L|\dot y(s_O)|\sin\phi$. Hence
\[
(b')^2=\frac{b^2}{1-u},\qquad u:=\frac{r_s\sin^2\phi}{D_L}=\frac{r_s}{D_S}\cdot\frac{\sin^2\phi}{d_L}=O(\theta_E^4).
\]
After decreasing $\theta_0$ we have $u\leq\tfrac12$, and then $0\leq(1-u)^{-1/2}-1\leq u$, so
\[
0\leq\frac{b'-b}{D_S}\leq u\,\frac{b}{D_S}=O(\theta_E^5).
\]
In particular $b'/D_S\asymp\theta_E$, and after decreasing $\theta_0$ we get $b'\geq b_*$, $D_L\geq2b'$, and $D_{LS}\geq2b'$. Moreover, $\dot r(s_O)=|\dot y(s_O)|\cos\phi>0$, and $\ddot r>0$ for $r>\tfrac32r_s$ by \eqref{eq:ddot_r}, so $r(s)\geq D_L+\dot r(s_O)(s-s_O)$ for $s\geq s_O$, i.e., $r(s)\to\infty$ as $s\to+\infty$. Since $b'>b_c$, Lemma \ref{le:radial}(b) shows that $\gamma'$ is a scattering light ray.

{\em The second term of \eqref{split-error}.} Since $\dot r(s_O)>0$, the point $O$ lies on the outgoing branch of $\gamma'$, with $\rho=D_L\geq2b'$. The motion is planar, so $|\phi'-\phi|=\angle(\dot y(s_O),q_+)$, and Lemma \ref{le:asymptote-error} gives
\[
|\phi'-\phi|\leq\frac{r_s(b')^3}{D_L^4}=\frac{r_s}{D_S}\Big(\frac{b'}{D_S}\Big)^3\frac{1}{d_L^4}=O(\theta_E^5).
\]
The partial derivatives of $G$ are
\[
G'_\psi(\psi,c)=\frac{d_{LS}-(c/D_S)\sin(\Delta(c)-\psi)}{\cos^2(\Delta(c)-\psi)},\qquad
D_S\,G'_c(\psi,c) =\frac{1}{\cos(\Delta(c)-\psi)}-D_S\,\Delta'(c)\,G'_\psi(\psi,c).
\]
Let $(\psi,c)$ be a point on the segment between $(\phi,b)$ and $(\phi',b')$. Then $\psi=O(\theta_E)$, $c\geq b_*$, and $c/D_S\asymp \theta_E$, because this holds at both end points. Hence $\delta_c:=r_s/c=(r_s/D_S)/(c/D_S)\asymp\theta_E$, and $\Delta(c)\leq 2\delta_c+20\delta_c^2=O(\theta_E)$ by Lemma \ref{le:deflection-bounds}. Therefore $\Delta(c)-\psi = O(\theta_E)$, and after decreasing $\theta_0$ we have $\cos(\Delta(c)-\psi)\geq\tfrac12$. This shows that $G'_\psi=O(1)$ on the segment. To bound $\Delta'(c)$, note that by \eqref{deflection-t} the deflection angle is a real-analytic function of $w_0\in[0,\tfrac23)$, and $w_0$ is a real-analytic function of $\delta$ with $dw_0/d\delta=1+O(\delta)$. Hence $d\Delta/d\delta=2+O(\delta)$ for $\delta\leq r_s/b_*$, and
\[
D_S\,|\Delta'(c)|=D_S\,\frac{r_s}{c^2}\,\Big|\frac{d\Delta}{d\delta}\Big|=\frac{r_s/D_S}{(c/D_S)^2}\,\big(2+O(\delta_c)\big)=O(1).
\]
So $D_S\,G'_c=O(1)$ on the segment as well. By the mean value theorem,
\[
|G(\phi',b')-G(\phi,b)|=O\Big(|\phi'-\phi|+\frac{|b'-b|}{D_S}\Big)=O(\theta_E^5).
\]

{\em The first term of \eqref{split-error}.} The points $S'=(D_{LS},D_S\,G_{\rm true})$ and $A=(D_{LS},D_S\,G(\phi',b'))$ both lie on the source plane. The incoming asymptote of $\gamma'$ passes through $A$ and makes the angle $\alpha_0=\Delta(b')-\phi'=O(\theta_E)$ with the optical axis, which is orthogonal to the source plane. Hence
\[
D_S\,|G_{\rm true}-G(\phi',b')|=|S'-A|=\frac{\operatorname{dist}(S',\text{incoming asymptote})}{\cos\alpha_0}\leq2\operatorname{dist}(S',\text{incoming asymptote}).
\]
To bound this distance by Lemma \ref{le:asymptote-error}, we need two facts: $S'$ exists, and it lies on the incoming branch of $\gamma'$ at distance at least $2b'$ from the lens.

Let $e_1$ be the unit vector along the optical axis, pointing from $O$ to the lens, and let $e_2$ be the unit vector in the plane of the motion, orthogonal to $e_1$, pointing to the side of the image. Then $\dot y(s_O)$ is proportional to $-\cos\phi\,e_1-\sin\phi\,e_2$, and since $y(s_O)=-D_Le_1$ we get $L/|L|=e_1\times e_2$. We write
\[
\dot y(s)=|\dot y(s)|\big(\cos\alpha(s)\,e_1+\sin\alpha(s)\,e_2\big)
\]
with a continuous function $\alpha$. Then $\dot y\times\ddot y=|\dot y|^2\dot\alpha\,L/|L|$. On the other hand, $\ddot y=-3By/|y|^5$ gives $\dot y\times\ddot y=3B\,L/|y|^5$. Hence
\[
\dot\alpha=\frac{3B|L|}{|\dot y|^2|y|^5}>0,
\]
i.e., the direction of $\dot y$ rotates strictly monotonically. As $s\to\pm\infty$ we have $\dot y\to q_\pm$, so $\alpha(s)\to\alpha_\pm$. Since $q_+=-\cos\phi'\,e_1-\sin\phi'\,e_2$, we have $\alpha_+=\pi+\phi'$. The polar angle of $y$ changes by $\pi+\Delta(b')$ along the light ray, and it tends to $\alpha_-+\pi$ as $s\to-\infty$ and to $\alpha_+$ as $s\to+\infty$. Hence $\alpha_+-\alpha_-=\Delta(b')$, i.e., $\alpha_-=\pi+\phi'-\Delta(b')$. By monotonicity,
\[
\pi+\phi'-\Delta(b')\leq\alpha(s)\leq\pi+\phi'\qquad\text{for all }s,
\]
so $\alpha(s)=\pi+O(\theta_E)$, and therefore $\dot y_1(s)=|\dot
y(s)|\cos\alpha(s)<0$ for all $s$. Hence the first coordinate $y_1(s)$
is strictly decreasing, and $y_1(s)\to\pm\infty$ as $s\to\mp\infty$,
because $y(s)-s\,q_\pm$ is bounded as $s\to\pm\infty$ and the first
coordinates of $q_\pm$ are negative. So the light ray crosses the
source plane at exactly one point $S'=y(s_{S'})$. At the point of
closest approach, $|y_1|\leq r_0<b'<D_{LS}$ where we used that
$D_{LS}>2b'$. Since $D_{LS}$ is the $y_1$-coordinate of $S'$, we get
that $S'$ comes before the point of closest approach,
i.e., $S'$ lies on the incoming branch, and $\rho=|S'|\geq
D_{LS}\geq2b'$. By Lemma \ref{le:asymptote-error}, 
\[
|G_{\rm true}-G(\phi',b')|\leq\frac{2r_s(b')^3}{3D_S\,D_{LS}^3}=\frac23\cdot\frac{r_s}{D_S}\Big(\frac{b'}{D_S}\Big)^3\frac{1}{d_{LS}^3}=O(\theta_E^5).
\]
Inserting both estimates into \eqref{split-error} gives $|G_{\rm true}-G(\phi,b)|=O(\theta_E^5)$, which proves the claim.
\qed

%\noindent In terms of $\delta$ and of the angle $\phi$ of the image, the proof shows that the error of the asymptotic approximation is $O(r_sb^3/D_L^4)=O(\delta\,\phi^4)$, i.e., it is smaller than the deflection angle $\Delta\approx2\delta$ by a factor of order $\phi^4$.

\subsection{Lens equation, time delay function, and wave optics}
\label{sec:lens-eq}

Let us write the asymptotic lens map explicitly in terms of $\bx$ and $\theta_E$. Put $\tan\phi=|\theta|=|\bx|\,\theta_E$. Then
\[
\frac{b}{D_S}=d_L\sin\phi=\frac{d_L\,|\bx|\,\theta_E}{\sqrt{1+|\bx|^2\theta_E^2}},\qquad
\delta=\frac{r_s}{b}=\frac{\theta_E\sqrt{1+|\bx|^2\theta_E^2}}{2d_{LS}|\bx|}.
\]
Using
\[
  \cos(\Delta-\phi)=\cos\phi\,(\cos\Delta+\tan\phi\,\sin\Delta),\qquad
  \tan(\Delta-\phi)=\frac{
    \sin\Delta-\tan\phi\cos\Delta }{
    \cos\Delta+\tan\phi\,\sin\Delta},
\]
we can write the formula of Proposition \ref{pr:exact-lens} as
\[
\by_{\rm as}(\bx,\theta_E)=\frac{\bx}{|\bx|}\cdot\frac{1}{\theta_E}\cdot
\frac{d_L|\bx|\theta_E-d_{LS}\big(\sin\Delta-|\bx|\theta_E\cos\Delta\big)}{\cos\Delta+|\bx|\theta_E\sin\Delta},
\]
where $\Delta=\Delta(b)$ is the deflection angle. Therefore, we can
view $\by_{\rm as}(\bx,\theta_E)$ as a function of $\bx$ depending on
the parameter $\theta_E$. By Proposition \ref{pr:asymptotic-error},
the asymptotic lens map approximates the true lens map up to
$O(\theta_E^4)$, so it is enough to expand $\by_{\rm
  as}(\bx,\theta_E)$ in the powers of $\theta_E$ up to order
$\theta_E^3$. Substituting the expression for $\delta$ into
\eqref{deflection}, we get 
\[
\Delta=\frac{\theta_E}{d_{LS}|\bx|}+\frac{15\pi}{64}\,\frac{\theta_E^2}{d_{LS}^2|\bx|^2}+\theta_E^3\Big(\frac{2}{3d_{LS}^3|\bx|^3}+\frac{|\bx|}{2d_{LS}}\Big)+O(\theta_E^4),
\]
uniformly for $\tfrac1R\leq|\bx|\leq R$. Inserting this into the
formula for $\by_{\rm as}$ and using Taylor's formula, we get
\[
\by_{\rm as}(\bx,\theta_E)=\bx-\frac{\bx}{|\bx|^2}+f_1(\bx)\,\theta_E+f_2(\bx)\,\theta_E^2+O(\theta_E^3),
\]
where
\[
f_1(\bx)=-\frac{15\pi}{64\,d_{LS}}\,\frac{\bx}{|\bx|^3},\qquad
f_2(\bx)=\frac{\bx}{|\bx|}\Big(-\frac{1}{d_{LS}^2|\bx|^3}+\frac{2-d_L}{2d_{LS}^2|\bx|}-\Big(\frac{1}{d_{LS}}+\frac12\Big)|\bx|\Big).
\]
Keeping only the leading order term we get 
\begin{equation}\label{lens-eq}
  \by=\bx-\frac{\bx}{|\bx|^2}
   =\Big(\bx_1-\frac{\bx_1}{\bx_1^2+\bx_2^2},\ \bx_2-\frac{\bx_2}{\bx_1^2+\bx_2^2}\Big).
 \end{equation}
The map $\RR^2\setminus\{0\}\to\RR^2$, $\bx\mapsto\by$, is called the 
{\em lens map}. 

\paragraph{Geometric optics perspective.} For fixed position $\by\neq 0$ of the source there are
two images
\[
\bx_\pm = \frac{\by}2\, (1\pm \sqrt{1+4|\by|^{-2}} ).
\]
If $\by=0$, that is, the observer, the lens, and the source are
aligned, then the set of images is the unit circle $|\bx|=1$. This is the
so-called \emph{Einstein ring}. It is straightforward to check that
$\operatorname{det}\pd{\by}{\bx} = 1-1/|\bx|^4$. The Einstein ring is
the critical set of the lens map and its image $\by=0$ is the {\em
  caustic}. The brightness of an image is proportional to its
magnification $1/|\operatorname{det} \pd{\by}{\bx}| $ except for images
whose source is at the caustic where the magnification becomes
infinity. In other words, geometric optics fails when the source is at the caustic.

\paragraph{Wave optics perspective.}
In order to explain the flux of light, including the case when the source is at the caustic, the lens map has to be 
interpreted using the language of oscillatory integrals. 
The key observation is that the images of a source at $\by$ are the critical points with respect to $\bx$ of the {\em time delay function} (Fermat potential)
\[
\tau(\bx;\by) := \tfrac12|\bx-\by|^2-\log|\bx| .
\]
Indeed, $\partial\tau/\partial\bx=\bx-\by-\bx/|\bx|^2$ vanishes exactly when $\by=\bx-\bx/|\bx|^2$, and the Hessian of $\tau$ with respect to $\bx$ is the Jacobian matrix of the lens map, $\operatorname{Hess}_{\bx}\tau=\pd{\by}{\bx}$. Up to a constant factor, $\tau(\bx;\by)$ is the difference between the arrival time of the light along the broken path from the source through the point $D_L\theta_E\bx$ of the lens plane to the observer and the arrival time along the straight path in the absence of the lens; the term $\tfrac12|\bx-\by|^2$ is the geometric delay and $-\log|\bx|$ is the Shapiro delay. Thus the statement that the images are the critical points of $\tau$ is Fermat's principle.

In wave optics the source emits a monochromatic wave of angular frequency $\omega$, and by the Huygens--Fresnel principle the wave at the observer is the superposition of the waves along all broken paths, with phases proportional to the arrival times. The ratio of the lensed and the unlensed amplitude is the {\em amplification factor}
\[
F(\by)=\frac{w}{2\pi\ii}\int_{\RR^2}e^{\ii w\,\tau(\bx;\by)}\,d^2x,\qquad w=\frac{2r_s\,\omega}{c}\,(1+z_L),
\]
where $z_L$ is the redshift of the lens, and the normalization is fixed by $F=1$ in the absence of the lens. This is the Fresnel--Kirchhoff integral; it is an oscillatory integral, whose precise meaning is explained in Section \ref{sec:complexification}. The flux measured by the observer is $|F(\by)|^2$ times the unlensed flux.

Geometric optics is the limit $w\to\infty$, i.e., the wavelength is much smaller than the Schwarzschild radius. For $\by\neq0$ the phase $\tau(\,\cdot\,;\by)$ has exactly two critical points, the images $\bx_\pm$, and they are non-degenerate: $\bx_+$ is a minimum, because $\det\pd{\by}{\bx}>0$ and $\operatorname{tr}\pd{\by}{\bx}=2$ at $|\bx_+|>1$, and $\bx_-$ is a saddle point, because $\det\pd{\by}{\bx}<0$ at $|\bx_-|<1$. 
The method of stationary phase gives
\[
\int_{\RR^2}e^{\ii w\tau(\bx;\by)}\,d^2x=\frac{2\pi}{w}\sum_\pm|\mu_\pm|^{1/2}\,e^{\ii w\tau_\pm}\,e^{\pi\ii\sigma_\pm/4}+O(w^{-2}),
\]
where $\mu_\pm=\big(\det\pd{\by}{\bx}(\bx_\pm)\big)^{-1}$ are the magnifications of the images, $\tau_\pm=\tau(\bx_\pm;\by)$, and $\sigma_\pm$ is the signature of $\operatorname{Hess}_{\bx}\tau(\bx_\pm;\by)=\pd{\by}{\bx}(\bx_\pm)$, i.e., $\sigma_+=2$ for the minimum $\bx_+$ and $\sigma_-=0$ for the saddle point $\bx_-$. Hence
\[
F(\by)=|\mu_+|^{1/2}e^{\ii w\tau_+}-\ii\,|\mu_-|^{1/2}e^{\ii w\tau_-}+O(w^{-1})
\]
and
\[
|F(\by)|^2=|\mu_+|+|\mu_-|+2\sqrt{|\mu_+\mu_-|}\,\sin\big(w(\tau_--\tau_+)\big)+O(w^{-1}).
\]
The first two terms are the magnifications of the two images in geometric optics, and their sum is the classical total magnification
\[
|\mu_+|+|\mu_-|=\frac{|\by|^2+2}{|\by|\sqrt{|\by|^2+4}} .
\]
The third term is the interference of the two images. For $w\gg1$ it oscillates rapidly with the frequency and averages out over any frequency band of a realistic detector, so the observed brightness of each image is proportional to its magnification, as in geometric optics.
Since $\tau_--\tau_+\approx2|\by|$ for small $|\by|$, the expansion is valid when $w|\by|\gg1$.

The stationary phase expansion breaks down at the caustic. For $\by=0$ the critical set of $\tau(\,\cdot\,;0)=\tfrac12|\bx|^2-\log|\bx|$ is the whole Einstein ring, so the critical points are not isolated and the magnification in geometric optics is infinite. The oscillatory integral, however, remains finite: we will see in Corollary \ref{co:ND} that
\[
|F(0)|^2=\frac{\pi w}{1-e^{-\pi w}}\approx\pi w,\qquad w\to\infty .
\]
Thus wave optics replaces the infinite magnification at the caustic by a large but finite one, of order $w$, and the Fresnel--Kirchhoff integral interpolates uniformly between the regime of geometric optics, $w|\by|\gg1$, and the neighborhood of the caustic. This is the reason why the lens map has to be interpreted through the oscillatory integral $F$.

\paragraph{The lens map as a Lagrangian map.} 
The space $\mathcal S$ of scattering light rays has a natural symplectic structure, induced from the canonical symplectic structure of $T^*M$, where $M=M^+_{\rm Kr}$ is the Kruskal spacetime. 
Indeed, the geodesics of $M$ are the projections of the integral curves of the Hamiltonian $\tfrac12 g_{\rm Kr}^{-1}(p,p)$ on $T^*M$, and $\mathcal S$ is obtained by applying the method of characteristics twice. First, the null geodesics lie on the hypersurface where this Hamiltonian vanishes, i.e., $H=0$ in the notation of Lemma \ref{le:integrals}; every hypersurface is coisotropic, its characteristics are the trajectories of the geodesic flow, and the space of characteristics is the $6$-dimensional symplectic manifold of null geodesics, up to translations of the affine parameter. Second, since $P$ is an integral of motion, it descends to this manifold, and its level set $\{P=P_0\}$ is again a hypersurface, whose characteristics are the orbits of the time translations $v\mapsto e^\epsilon v$. The space of these characteristics is the $4$-dimensional symplectic manifold $\mathcal S$; fixing $P$ also removes the rescalings $s\mapsto as$ of the affine parameter. Equivalently, since $H$ and $P$ Poisson commute, $\mathcal S$ is the Marsden--Weinstein reduction of $T^*M$ with respect to the Hamiltonian $\RR^2$-action generated by $(H,P)$, at the value $(0,P_0)$. The bijection of Theorem \ref{th:scattering} is a symplectomorphism onto the open subset $\{|f|>b_c\}$ of $TS^2\cong T^*S^2$, up to the constant factor $r_sP_0$; the same holds for the incoming asymptote, so the scattering map is a symplectomorphism (see Proposition \ref{pr:symplecto} in Appendix \ref{app:symplectic}). We refer to \cite{ArnoldGivental} for background on symplectic reduction and on the symplectic geometry of systems of rays.

Let $\mathcal S_\Pi\subset\mathcal S$ be the open subset of light rays that travel from the side of the source to the side of the observer without winding around the lens (see Appendix \ref{app:symplectic} for the precise definition). Each such ray crosses the source plane $\Pi$ exactly once and transversally. Assigning to it the crossing point and the restriction of its momentum to $T\Pi$ identifies $\mathcal S_\Pi$ with an open subset of $T^*\Pi$, and the map $\pi:\mathcal S_\Pi\to\Pi$, which assigns to a ray its crossing point, becomes the cotangent projection (Proposition \ref{pr:source-plane}). In particular, $\pi$ is a Lagrangian fibration: its fibers are the sets of rays passing through a point of the source plane. The light rays in $\mathcal{S}_\Pi$ passing through the observer form a Lagrangian submanifold $\Lambda_O\subset\mathcal S_\Pi$, which we identify with an open subset of the telescope plane by means of the direction from which the ray arrives at $O$ (Corollary \ref{co:lagrangian}). Hence the true lens map, which assigns to the image $\theta$ the telescope image of the point where the corresponding ray crosses $\Pi$, is the Lagrangian map
\[
\pi|_{\Lambda_O}:\Lambda_O\longrightarrow\Pi .
\]
Its critical values form the caustic, and the images of a source $S\in\Pi$ are the points of the intersection of the two Lagrangian submanifolds $\Lambda_O$ and $\pi^{-1}(S)$.

The following discussion is heuristic; we do not attempt to make the limit precise. At the level of the lens maps, it is justified by Proposition \ref{pr:asymptotic-error} and the expansion of $\by_{\rm as}$ above. The thin lens approximation is the limit $\theta_E\to0$ in the normalized coordinates $(\bx,\by)$. Formally, in this limit the symplectic form, rescaled by $1/(2r_s)$, becomes $d\bx\wedge d\by$, and $\Lambda_O$ becomes the Lagrangian submanifold $\{\by=\nabla S(\bx)\}$, where $S(\bx)=\tfrac12|\bx|^2-\log|\bx|$. Its projection to the $\by$-plane folds along the Einstein ring, so over the source plane it is described by a generating family of functions with the auxiliary variable $\bx$, and the time delay function $\tau(\bx;\by)=S(\bx)-\bx\cdot\by+\tfrac12|\by|^2$ is such a family: the images of $\by$ are the critical points of $\tau(\,\cdot\,;\by)$. For background on generating families and Lagrangian maps, see \cite{ArnoldGivental,AGZV1982}.

The generating family of a Lagrangian submanifold is not
unique. Adding a function of $\by$, changing the auxiliary variables
by a diffeomorphism depending on $\by$, or adding a non-degenerate
quadratic form in new variables gives another generating family of the
same Lagrangian submanifold, and by a theorem of H\"ormander \cite[Section 3.1]{Hormander1971}
(for homogeneous phase functions) any two
generating families are locally related by these operations (see also
\cite[Section 19.4]{AGZV1982}). The corresponding oscillatory integrals have the same leading term in the stationary phase expansion, up to a phase factor and a constant normalization, but they differ in the higher order terms and near the caustic. Our choice of $\tau$ is dictated by physics: $\tau$ is the arrival time along the broken paths through the lens plane, and Nakamura and Deguchi \cite{NakamuraDeguchi1999} derived from a path integral that, in the thin lens approximation, the amplification of the flux of a monochromatic spherical wave is $|F|^2$, with $F$ the Fresnel--Kirchhoff integral of $\tau$.

\section{Wave optics and toric mirror symmetry}
\label{sec:mirror}

\subsection{The Fresnel--Kirchhoff integral}
\label{sec:FK}
Recall from Section \ref{sec:lens-eq} that, in the thin lens approximation, the amplification factor of a point lens is given by the Fresnel--Kirchhoff integral (see \cite{SchneiderEhlersFalco1992,NakamuraDeguchi1999})
\begin{align}
\label{amplification}
F(\by)=\frac{w}{2\pi\ii}\int_{\RR^2} e^{\ii w\,\tau(\bx;\by)}\,d^2x,\qquad 
w=\frac{2r_s\,\omega}{c}\,(1+z_L),
\end{align}
where $\tau(\bx;\by)=\tfrac12|\bx-\by|^2-\log|\bx|$ is the time delay function and $z_L$ is the redshift of the lens. The factor $1+z_L$ accounts for the cosmological stretching of the wavelength between the lens and the observer. The integral \eqref{amplification} is not absolutely convergent; its precise meaning is explained in Section \ref{sec:complexification}. Geometric optics is accurate if $w\gg1$: for visible light and a lens of one solar mass $w\approx10^{11}$, while for gravitational waves of frequency $100$ Hz and a lens of $100$ solar masses $w\approx1$, and the full integral \eqref{amplification} is needed \cite{TakahashiNakamura2003}. The integral can be computed in closed form.

\begin{proposition}[\cite{Peters1974,DeguchiWatson1986,NakamuraDeguchi1999}]
\label{pr:ND}
The amplification factor of a point lens is
\[
F(\by)=e^{\pi w/4}\Big(\frac w2\Big)^{\ii w/2}\,\Gamma\Big(1-\frac{\ii w}{2}\Big)\ {}_1F_1\Big(\frac{\ii w}{2};\,1;\,\frac{\ii w}{2}|\by|^2\Big),
\]
where ${}_1F_1$ is Kummer's confluent hypergeometric function. In particular, the flux ratio is 
\[
|F(\by)|^2=\frac{\pi w}{1-e^{-\pi w}}\ \Big|{}_1F_1\Big(\frac{\ii w}{2};\,1;\,\frac{\ii w}{2}|\by|^2\Big)\Big|^2 .
\]
\end{proposition}
Peters \cite[Eq.~(3.2)]{Peters1974} found the exact solution of the wave equation for a plane wave scattered by a point mass in terms of Kummer's function, with an unspecified normalization; the closed formula for the amplification factor is given in \cite[Eq.~(21)]{DeguchiWatson1986}. In \cite{NakamuraDeguchi1999} the time delay function is normalized by subtracting its minimal value, which multiplies $F$ by a constant phase. We give a proof of Proposition \ref{pr:ND} in Section \ref{sec:complexification} (see Corollary \ref{co:ND}).

\subsection{Complexification and Kummer's equation}
\label{sec:complexification}
Put
\[
u=\bx_1+\ii\bx_2,\quad v=\bx_1-\ii\bx_2,\quad t_1=\by_1+\ii\by_2,\quad t_2=\by_1-\ii\by_2 ,
\]
and treat $u,v,t_1,t_2$ as independent complex variables. Then $2\tau=W$, where
\begin{align}
\label{W}
W(u,v;t)=(u-t_1)(v-t_2)-m\log u-m\log v,\qquad m=1 .
\end{align}
We keep the parameter $m$: the case $m=0$ corresponds to the absence of the lens, and in Section \ref{sec:central-charge} $m$ will be related to an equivariant parameter. We also replace $\ii w/2$ by a complex parameter $1/h$; the physical value is $h=2/(\ii w)$. Let 
\[
\Gamma=\{(u,v)\in(\CC^*)^2\ |\ v=\overline u\}
\]
be the real slice, oriented by $d^2x=d\bx_1\wedge d\bx_2$. On $\Gamma$ we have $uv=|\bx|^2>0$, and we put $e^{W/h}=e^{(u-t_1)(v-t_2)/h}\,(uv)^{-m/h}$ with the positive branch of $(uv)^{-m/h}$. Since $du\wedge dv=-2\ii\,d^2x$, the amplification factor is 
\[
F(\by)=\frac{1}{2\pi\ii h}\int_\Gamma e^{W/h}\,du\wedge dv,\qquad h=\frac{2}{\ii w},\quad t_2=\overline{t}_1 .
\]

\paragraph{Regularization.} Let $m>0$ and suppose that ${\rm Re}(1/h)<0$. On $\Gamma$ we have ${\rm Re}\big((u-t_1)(v-t_2)/h\big)={\rm Re}(1/h)|\bx|^2+O(|\bx|)$ and $|(uv)^{-m/h}|=|\bx|^{-2m{\rm Re}(1/h)}$, so the integral
\[
f(t_1,t_2):=\int_\Gamma e^{W/h}\,du\wedge dv
\]
converges absolutely and defines an entire function of $(t_1,t_2)\in\CC^2$, which depends holomorphically on $h$. We put $F_h(\by)=f(t_1,t_2)/(2\pi\ii h)$ with $t_2=\overline t_1$, and we define the amplification factor \eqref{amplification} as the limit of $F_h$ as $1/h\to\ii w/2$ with ${\rm Re}(1/h)<0$. Note that $F_h=1$ for $m=0$.

This interpretation of the oscillatory integral \eqref{amplification} agrees with the definition of an oscillatory integral by H\"ormander \cite{Hormander1971}: for $m=1$ and every cut-off function $\chi\in C^\infty_c(\RR^2)$ with $\chi=1$ near $0$, the limit of $F_h(\by)$ as $1/h\to\ii w/2$ equals
\[
\frac{w}{2\pi\ii}\,\lim_{\delta\to0^+}\int_{\RR^2}e^{\ii w\tau(\bx;\by)}\chi(\delta\bx)\,d^2x .
\]
Indeed, $|\nabla_{\bx}\tau|\geq|\bx|/2$ for $|\bx|\geq2|\by|+2$. Outside this disk, the operator $\mathsf L=(\ii w|\nabla\tau|^2)^{-1}\nabla\tau\cdot\nabla$ satisfies $\mathsf L\,e^{\ii w\tau}=e^{\ii w\tau}$. Integrating by parts twice with $\mathsf L$ shows that both regularizations, the damping factor $e^{-2\epsilon\tau}$ for $1/h=\ii w/2-\epsilon$ and the cut-off $\chi(\delta\bx)$, have the same limit, by dominated convergence. We will not need this fact.

\begin{lemma}
\label{le:rotation}
There is an entire function $g$ such that $f(t_1,t_2)=g(t_1t_2)$.
\end{lemma}
\proof
For $|\lambda|=1$ the substitution $(u,v)\mapsto(\lambda u,\overline\lambda v)$ preserves $\Gamma$, its orientation, the form $du\wedge dv$, and the function $uv$, and it transforms $(u-t_1)(v-t_2)$ into $(u-\overline\lambda t_1)(v-\lambda t_2)$. Hence $f(\lambda t_1,\lambda^{-1}t_2)=f(t_1,t_2)$ for $|\lambda|=1$. Since $f$ is holomorphic, the function $\alpha\mapsto f(e^{\ii\alpha}t_1,e^{-\ii\alpha}t_2)$ is holomorphic in $\alpha\in\CC$ and constant for real $\alpha$, so $f(\lambda t_1,\lambda^{-1}t_2)=f(t_1,t_2)$ for all $\lambda\in\CC^*$. Put $g(q)=f(q,1)$. Then $f(t_1,t_2)=g(t_1t_2)$ for $t_2\neq0$, and by continuity for all $(t_1,t_2)$.
\qed

\begin{proposition}
\label{pr:whittaker}
The function $f$ satisfies the differential equations
\[
h^2\,\frac{\partial^2f}{\partial t_1\partial t_2}=h\,t_1\frac{\partial f}{\partial t_1}+m\,f,\qquad t_1\frac{\partial f}{\partial t_1}=t_2\frac{\partial f}{\partial t_2},
\]
and the function $g$ of Lemma \ref{le:rotation} satisfies
\begin{align}
\label{kummer}
(h\theta)^2g=q\,(h\theta+m)\,g,\qquad \theta=q\frac{d}{dq}.
\end{align}
\end{proposition}
\proof
On $(\CC^*)^2$ we have $d\big(u\,e^{W/h}dv\big)=\big(1+\tfrac{u}{h}\partial_uW\big)e^{W/h}\,du\wedge dv$ and $u\,\partial_uW=u(v-t_2)-m$. Let us apply Stokes' theorem to the annulus $\{\epsilon\leq|\bx|\leq R\}\subset\Gamma$. The boundary term on $|\bx|=R$ tends to $0$ as $R\to\infty$ because of the Gaussian factor, and the boundary term on $|\bx|=\epsilon$ is $O(\epsilon^2)$ because $|u\,e^{W/h}|=O(\epsilon)$ there. Hence
\[
\int_\Gamma u(v-t_2)\,e^{W/h}\,du\wedge dv=(m-h)\,f .
\]
Differentiating under the integral sign, $h\,\partial_{t_1}f=-\int_\Gamma(v-t_2)e^{W/h}du\wedge dv$ and
\[
h^2\,\partial_{t_1}\partial_{t_2}f=\int_\Gamma\big(h+(u-t_1)(v-t_2)\big)e^{W/h}\,du\wedge dv
=h f+(m-h)f+h\,t_1\partial_{t_1}f,
\]
where we used $(u-t_1)(v-t_2)=u(v-t_2)-t_1(v-t_2)$. This is the first equation. The second one follows from Lemma \ref{le:rotation}. Substituting $f=g(t_1t_2)$, we get $\partial_{t_1}\partial_{t_2}f=g'+qg''$ and $t_1\partial_{t_1}f=qg'$, so $h^2(qg''+g')=hqg'+mg$. Multiplying by $q$ we get \eqref{kummer}.
\qed

\begin{corollary}
\label{co:ND}
For ${\rm Re}(1/h)<0$ we have
\[
F_h(\by)=\Big(-\frac1h\Big)^{m/h}\,\Gamma\Big(1-\frac mh\Big)\ {}_1F_1\Big(\frac mh;\,1;\,\frac{|\by|^2}{h}\Big),
\]
where $(-1/h)^{m/h}$ is defined by the principal branch of the logarithm. In particular, Proposition \ref{pr:ND} holds.
\end{corollary}
\proof
In the variable $x=q/h$ we have $\theta=x\,d/dx$, and \eqref{kummer} becomes $\theta^2g=x(\theta+\tfrac mh)g$, i.e., Kummer's equation $xg''+(1-x)g'-\tfrac mh\,g=0$ with parameters $a=\tfrac mh$, $b=1$. Its exponents at $q=0$ are $0,0$, so the solutions of \eqref{kummer} that are holomorphic at $q=0$ form a one-dimensional space, spanned by ${}_1F_1(\tfrac mh;1;\tfrac qh)$; the other solutions have a logarithmic singularity. Since $g$ is entire, $g(q)=g(0)\,{}_1F_1(\tfrac mh;1;\tfrac qh)$, and on the real slice $q=t_1\overline t_1=|\by|^2$. For $\by=0$ we have $W=|\bx|^2-2m\log|\bx|$, so in polar coordinates
\[
g(0)=-2\ii\cdot2\pi\int_0^\infty e^{r^2/h}\,r^{1-2m/h}\,dr=-2\pi\ii\,\Gamma\Big(1-\frac mh\Big)\Big(-\frac1h\Big)^{\frac mh-1},
\]
where we used $\int_0^\infty e^{-ar^2}r^{s-1}dr=\tfrac12\Gamma(\tfrac s2)a^{-s/2}$ for ${\rm Re}\,a>0$ and ${\rm Re}\,s>0$, with $a=-1/h$ and $s=2-2m/h$. Dividing by $2\pi\ii h$ we get the formula for $F_h$. The RHS is continuous at $1/h=\ii w/2$, so letting $1/h\to\ii w/2$ and putting $m=1$ we get Proposition \ref{pr:ND}, because $(-\ii w/2)^{\ii w/2}=e^{\pi w/4}(w/2)^{\ii w/2}$. Finally, $|e^{\pi w/4}(w/2)^{\ii w/2}|^2=e^{\pi w/2}$ and $|\Gamma(1-\tfrac{\ii w}2)|^2=\tfrac{\pi w/2}{\sinh(\pi w/2)}$, which gives the formula for $|F|^2$.
\qed

\subsection{Miniversal unfolding and the Frobenius structure}
\label{sec:frobenius}
Following Kyoji Saito, we would like to introduce the flat structure
on the base of a miniversal unfolding of $W$. Let us point out that
$W(u,v;t_1,t_2)$ is not a miniversal family. This is already visible
by Lemma \ref{le:rotation}: the two-parameter family depends
essentially only on $q=t_1t_2$. The miniversal unfolding can be
constructed as follows. For $t=(t^0,t^1)\in M:=\CC^2$ put $q=e^{t^1}$ and 
\begin{align}
\label{unfolding}
\mathcal{W}(u,v;t)=(u-q)(v-1)-q-m\log u-m\log v+t^0,\qquad (u,v)\in(\CC^*)^2 ,
\end{align}
where $m\in\CC^*$. Note that the family $W$ is induced from
$\mathcal{W}$ by the map $(t_1,t_2)\mapsto(t^0,t^1)=(q,\log q)$,
$q=t_1t_2$
\begin{align}
\label{lens-in-unfolding}
  W(u,v;t_1,t_2)=\mathcal{W}\big(t_2u,\,v/t_2;\
  t^0=t_1t_2,\ t^1=\log(t_1t_2)\big).
\end{align}
The function $\mathcal{W}$ is multivalued, but its relative differential
\[
d_{(\CC^\times)^2}\mathcal{W}=\Big(v-1-\frac{m}{u}\Big)du+\Big(u-q-\frac{m}{v}\Big)dv
\]
is single valued, so the twisted de Rham complex
\[
\big(\Omega^\bullet_{Z/M}[[z]],\ zd-d\mathcal{W}\wedge\big),\qquad Z=(\CC^\times)^2\times M,
\]
makes sense. Moreover, $\mathcal{W}$ is a family of functions in the
sense of \cite[Definition 4.1]{MilanovSaito}: the projection $Z\to M$ is a
Stein map, and by Proposition \ref{pr:miniversal}(a) below the relative
critical set is a double cover of $M$, hence finite and proper over $M$ (for $q$ in a compact subset of $\CC^\times$ the roots $u$ of $u^2-qu-mq$ and the numbers $u+m$ stay away from $0$ and $\infty$).
The theory of primitive forms in \cite[Chapter 4]{MilanovSaito} involves
$\mathcal{W}$ only through $d\mathcal{W}$, so it extends to this setting,
provided we drop the Euler vector field and the homogeneity axiom of a
primitive form. In this sense, the Kodaira--Spencer map
\[
  KS:T_tM\to\operatorname{Jac}(\mathcal{W}_t), \qquad
  \partial/\partial t^a\mapsto[\partial \mathcal{W}/\partial t^a],\qquad a=0,1,
\]
is an isomorphism and $\zeta=\tfrac{du}{u}\wedge\tfrac{dv}{v}$ is a
primitive form, which gives a Frobenius structure on $M$ (see also
\cite{SaitoTakahashi2008}). We will not rely on this general theory: we
construct the Frobenius structure directly, and the primitivity of
$\zeta$ follows as a corollary.

Put
$\partial_a=\partial/\partial t^a$,
$\theta=\partial_1=q\,\partial/\partial q$, and let us introduce the
logarithmic coordinates $s_1=\log u$, $s_2=\log v$, so that the
primitive form becomes the standard volume form $\zeta=ds_1\wedge ds_2$. 
\begin{proposition}
\label{pr:miniversal}
Let $t=(t^0,t^1)\in M$, so that $q=e^{t^1}\neq0$. Then the following statements hold.
\begin{enumerate}
\item[(a)] The critical points of $\mathcal{W}_t$ are $(u,v)=(u,1+m/u)$, where $u$ is a root of $u^2-qu-mq=0$. They are non-degenerate and distinct unless $q=-4m$, where they merge into a degenerate critical point of type $A_2$.
\item[(b)] Put $P:=-u$. Then $\operatorname{Jac}(\mathcal{W}_t)$ has the basis $1,P$ and
\[
\operatorname{Jac}(\mathcal{W}_t)\cong\CC[P]\big/\big(P^2-q(m-P)\big).
\]
\item[(c)] $KS(\partial_0)=1$ and $KS(\partial_1)=P$, so $KS$ is an isomorphism, i.e., \eqref{unfolding} is an (infinitesimally) miniversal unfolding of each $\mathcal{W}_t$.
\end{enumerate}
\end{proposition}
\proof
From $u\partial_u\mathcal{W}=0$ we get $v=(u+m)/u$; substituting in $v\partial_v\mathcal{W}=0$ and multiplying by $u$ gives $(u+m)(u-q)-mu=u^2-qu-mq=0$. In the coordinates $s_1,s_2$ the Hessian of $\mathcal{W}$ at a critical point is
\[
\begin{pmatrix}u(v-1)&uv\\ uv&v(u-q)\end{pmatrix}=\begin{pmatrix}m&u+m\\u+m&m\end{pmatrix},\qquad \det=-u(u+2m),
\]
where we used that for a critical point $(u,v)$ we have
$u(v-1)=v(u-q)=m$ and $uv=u+m$. Since $mq\neq0$, the roots $u$ are
non-zero, and $u=-2m$ is a root only if $4m^2+2mq-mq=0$, i.e.,
$q=-4m$, which is exactly when the discriminant $q^2+4mq$ vanishes;
then the two critical points merge into one degenerate critical point,
of corank one and Milnor number two, i.e., of type $A_2$. This proves
(a).

The same elimination shows that the map
$\CC[u^{\pm1},(u+m)^{-1}]\to\operatorname{Jac}(\mathcal{W}_t)$ is
surjective with kernel generated by $u^2-qu-mq$. 
Note that the relation $u^2-qu-mq=0$ implies that $u^{-1}=(u-q)/(mq)$ and $(u+m)^{-1}=q\,u^{-2}=(u-q)^2/(m^2q)$. Therefore,
\[
  \operatorname{Jac}(\mathcal{W}_t)\cong
  \CC[u^{\pm1},(u+m)^{-1}]/(u^2-qu-mq) \cong
  \CC[u]/(u^2-qu-mq).
\]
which is (b) in terms of $P=-u$.

Finally $\partial_0\mathcal{W}=1$ and $\partial_1\mathcal{W}=q\,\partial_q\big((u-q)(v-1)-q\big)=-qv$, and $qv=u$ modulo $u\partial_u\mathcal{W}-v\partial_v\mathcal{W}=qv-u$. Hence $KS(\partial_1)=-u=P$, which proves (c).
\qed

%\begin{remark} For $q\neq0,-4m$ the algebra
%  $\operatorname{Jac}(\mathcal{W}_t)$ is semisimple, and the critical
 % values of $\mathcal{W}_t$ are canonical coordinates. At $q=0$ the
 % two critical points escape to $u=0$; for real $\by$ this is the case
 % $\by=0$ of the Einstein ring, where the critical set of
 % $\tau(\,\cdot\,;0)$ is the circle $|\bx|=1$.
%\end{remark}

\paragraph{Frobenius structure.} Following Dubrovin \cite{Dubrovin1996}, we will interpret Saito's flat structure as a Frobenius structure on $M$. Let us identify 
$T_tM$ with $\operatorname{Jac}(\mathcal{W}_t)$ via $KS$. This defines
a commutative associative product $\circ$ on $TM$ with unit
$\partial_0$, and by Proposition \ref{pr:miniversal} 
\begin{align}
\label{product}
\partial_0\circ\partial_a=\partial_a,\qquad \partial_1\circ\partial_1=q\,(m\,\partial_0-\partial_1) .
\end{align}
The volume form $\zeta$ defines the {\em residue pairing} on
$\operatorname{Jac}(\mathcal{W}_t)$, 
\[
\eta(\phi,\psi):=\operatorname{Res}\frac{\phi\,\psi\,\zeta}{u\partial_u\mathcal{W}_t\cdot v\partial_v\mathcal{W}_t}=\sum_{d\mathcal{W}_t=0}\frac{\phi\,\psi}{\det\operatorname{Hess}_s\mathcal{W}_t},
\]
where the second expression holds whenever the critical points are
non-degenerate and extends to $q=-4m$ by continuity. As we already
mentioned above, $\zeta$ is a primitive form so the data
$(M,\circ,\eta)$ defines a Frobenius structure on $M$. However, since the Frobenius structure is rather simple, it is easier to argue directly that $(M,\circ,\eta)$ is a Frobenius structure and to 
obtain that $\zeta$ is a primitive form as a corollary. 
\begin{proposition}
\label{pr:frobenius}
The product \eqref{product}, the residue pairing $\eta$, and the unit $\partial_0$ give $M$ the structure of a $2$-dimensional (non-conformal) Frobenius manifold with flat coordinates $(t^0,t^1)$:
\[
\eta(\partial_0,\partial_0)=\frac1{m^2},\qquad \eta(\partial_0,\partial_1)=\frac1m,\qquad \eta(\partial_1,\partial_1)=0,
\]
and Frobenius potential 
\[
\Phi(t)=\frac{(t^0)^3}{6m^2}+\frac{(t^0)^2t^1}{2m}+e^{t^1},\qquad \eta(\partial_a\circ\partial_b,\partial_c)=\partial_a\partial_b\partial_c\Phi .
\]
\end{proposition}
\proof
By the proof of Proposition \ref{pr:miniversal}, $\det\operatorname{Hess}_s\mathcal{W}=-u(u+2m)$ at a critical point. Let $u_\pm$ be the roots of $u^2-qu-mq$, so that $u_++u_-=q$, $u_+u_-=-mq$, and $w_\pm=u_\pm+2m$ are the roots of $w^2-(q+4m)w+4m^2+mq$. Then $\sum1/u_\pm=-1/m$ and $\sum1/w_\pm=(q+4m)/(4m^2+mq)=1/m$, so
\[
\eta(1,1)=-\sum\frac{1}{u(u+2m)}=-\frac1{2m}\sum\Big(\frac1u-\frac1{u+2m}\Big)=\frac1{m^2},\qquad 
\eta(1,P)=\sum\frac{1}{u+2m}=\frac1m,
\]
\[
\eta(P,P)=-\sum\frac{u}{u+2m}=-\sum\Big(1-\frac{2m}{u+2m}\Big)=0 .
\]
Thus $\eta$ is non-degenerate and constant in $(t^0,t^1)$, so it is a flat metric with flat coordinates $t^0,t^1$. The product is $\eta$-invariant because it is the multiplication in $\operatorname{Jac}(\mathcal{W}_t)$ and $\eta$ is a residue pairing. The tensor $c_{abc}=\eta(\partial_a\circ\partial_b,\partial_c)$ is $c_{000}=1/m^2$, $c_{001}=1/m$, $c_{011}=0$, and, by \eqref{product}, $c_{111}=q\,\eta(m\partial_0-\partial_1,\partial_1)=q$. These are the third derivatives of $\Phi$. Associativity is automatic in dimension $2$ because $\partial_0$ is the unit.
\qed

In Proposition \ref{pr:QH} we will see that, after the identification $\partial_0\mapsto1$, $\partial_1\mapsto P$, the Frobenius manifold $(M,\circ,\eta)$ is the $T$-equivariant quantum cohomology of $\operatorname{Tot}\mathcal{O}_{\PP^1}(-1)$ with equivariant parameter $\lambda=m$ and Novikov variable $q=1$. 

\medskip
Let us prove next that the twisted de Rham cohomology of $\mathcal W$ has the expected rank. In the logarithmic coordinates $s_1=\log u$, $s_2=\log v$ we have $d_{(\CC^\times)^2}\mathcal W=\mathcal W_1\,ds_1+\mathcal W_2\,ds_2$, where
\[
\mathcal W_1:=u\partial_u\mathcal W=u(v-1)-m,\qquad \mathcal W_2:=v\partial_v\mathcal W=v(u-q)-m .
\]
For an open subset $U\subset M$ put $Z_U=(\CC^\times)^2\times U$, and let $\Omega^k(Z_U)$ be the space of holomorphic relative $k$-forms on $Z_U\to U$, i.e., $\Omega^0(Z_U)=\mathcal O(Z_U)$, $\Omega^1(Z_U)=\mathcal O(Z_U)ds_1\oplus\mathcal O(Z_U)ds_2$, and $\Omega^2(Z_U)=\mathcal O(Z_U)\,\zeta$. The relative de Rham differential $d$ and the operator $d\mathcal W\wedge$ are $\mathcal O(U)$-linear.

\begin{lemma}
\label{le:free}
Let $U\subset M$ be a Stein open subset, and let $\mathcal H(U)$ be the second cohomology of the complex
\[
K_U=\big(\Omega^\bullet(Z_U)[[z]],\ zd-d\mathcal W\wedge\big).
\]
Then $\mathcal H(U)$ is a free $\mathcal O(U)[[z]]$-module of rank $2$ with basis $[\zeta]$ and $[\partial_1\mathcal W\,\zeta]$.
\end{lemma}
\proof
{\em Step 1: the case $z=0$.} We claim that the Koszul complex $\big(\Omega^\bullet(Z_U),-d\mathcal W\wedge\big)$ is exact in degrees $0$ and $1$, and that the map
\[
\mathcal O(U)^2\to\Omega^2(Z_U)/d\mathcal W\wedge\Omega^1(Z_U),\qquad (a,b)\mapsto(a-bu)\,\zeta ,
\]
is an isomorphism.

{\em The critical set.} Put $g=u^2-qu-mq$. Since $\mathcal W_1=uv-(u+m)$ and $\mathcal W_2=v(u-q)-m$, we have
\[
u\,\mathcal W_2=g+(u-q)\,\mathcal W_1 .
\]
Since $u$ is invertible on $Z_U$, the ideals $(\mathcal W_1,\mathcal W_2)$ and $(\mathcal W_1,g)$ coincide, both in $\mathcal O(Z_U)$ and in every local ring $\mathcal O_{Z_U,x}$. Let $C\subset Z_U$ be the analytic subspace defined by this ideal. A point $(u,v,t)\in Z_U$ lies in $C$ if and only if $v=(u+m)/u$ and $g(u,t)=0$. Conversely, every root $u$ of $g(\cdot,t)$ gives a point of $C$, because we need $u\neq0$ and $v=(u+m)/u\neq0$, i.e., $u\neq0,-m$, and indeed $g(0,t)=-mq\neq0$ and $g(-m,t)=m^2\neq0$. Since $\mathcal W_1=u\big(v-(u+m)/u\big)$, the projection $(u,v,t)\mapsto(u,t)$ identifies $C$ with the hypersurface $\{g=0\}\subset\CC^\times\times U$, i.e., $\mathcal O_C\cong\mathcal O_{\CC^\times\times U}/(g)$. In particular, the projection $\pi:C\to U$ is finite: its fibers consist of the at most two roots of the monic quadratic polynomial $g(\cdot,t)$, and these roots stay in a compact subset of $\CC^\times$ when $t$ varies in a compact subset of $U$.

{\em The Koszul complex of sheaves.} The complex $\big(\Omega^\bullet(Z_U),-d\mathcal W\wedge\big)$ is the complex of global sections of the Koszul complex of sheaves $\big(\Lambda^\bullet\Omega^1_{Z_U/U},-d\mathcal W\wedge\big)$ of the section $d\mathcal W=\mathcal W_1ds_1+\mathcal W_2ds_2$ of $\Omega^1_{Z_U/U}\cong\mathcal O_{Z_U}^{\oplus2}$. This complex of sheaves is exact, except in degree $2$, where its cohomology is $\mathcal O_C$. It suffices to check this on stalks. If $x\notin C$, then $\mathcal W_1$ or $\mathcal W_2$ is a unit in $\mathcal O_{Z_U,x}$, and the stalk of the Koszul complex at $x$ is exact in all degrees. If $x\in C$, then, since $\partial\mathcal W_1/\partial v=u\neq0$, the functions $(u,\mathcal W_1,t^0,t^1)$ are local coordinates at $x$. Hence $\mathcal W_1$ is not a zero divisor in $\mathcal O_{Z_U,x}$, and $\mathcal O_{Z_U,x}/(\mathcal W_1)$ is the ring of germs of holomorphic functions in $(u,t)$, which is a domain, in which $g$ is a non-zero element. Thus $\mathcal W_1,g$ is a regular sequence in $\mathcal O_{Z_U,x}$. Since $\mathcal W_1,\mathcal W_2$ is obtained from $\mathcal W_1,g$ by an invertible triangular change of generators, it is also a regular sequence. Therefore the stalk of the Koszul complex at $x$ is exact except in degree $2$, where its cohomology is $\mathcal O_{Z_U,x}/(\mathcal W_1,\mathcal W_2)=\mathcal O_{C,x}$.

{\em Global sections.} Let us break the Koszul complex of sheaves into short exact sequences of coherent sheaves on $Z_U$. Since $Z_U$ is Stein, their first cohomology vanishes by Cartan's Theorem B, so taking global sections preserves exactness. Hence $\big(\Omega^\bullet(Z_U),-d\mathcal W\wedge\big)$ is exact in degrees $0$ and $1$, and
\[
\Omega^2(Z_U)/d\mathcal W\wedge\Omega^1(Z_U)\cong\Gamma(C,\mathcal O_C)=\Gamma(U,\pi_*\mathcal O_C),\qquad f\,\zeta\mapsto f|_C .
\]
Since $\mathcal O_C\cong\mathcal O_{\CC^\times\times U}/(g)$ and $g$ is a monic polynomial of degree $2$ in $u$, the Weierstrass division theorem shows that every germ of $\pi_*\mathcal O_C$ can be written uniquely as $a-bu$, with $a,b$ germs of holomorphic functions on $U$. By uniqueness, these local representations glue, so $(a,b)\mapsto a-bu$ is an isomorphism $\mathcal O(U)^2\cong\Gamma(U,\pi_*\mathcal O_C)$. Composing with the isomorphism above, we get the claim.

{\em The basis.} Finally, $\partial_1\mathcal W=-qv$ and $qv-u=\mathcal W_1-\mathcal W_2$, so $\partial_1\mathcal W\,\zeta\equiv-u\,\zeta$ modulo $d\mathcal W\wedge\Omega^1(Z_U)$. By the claim, the classes of $\zeta$ and $\partial_1\mathcal W\,\zeta$ form an $\mathcal O(U)$-basis of $\Omega^2(Z_U)/d\mathcal W\wedge\Omega^1(Z_U)$.

{\em Step 2: generation.} Let $\omega\in\Omega^2(Z_U)[[z]]$. Suppose that $\omega\equiv\omega_n+z^n\rho$ modulo the image of $zd-d\mathcal W\wedge$, where $\omega_n=\sum_{k<n}z^k(a_k+b_k\partial_1\mathcal W)\zeta$ with $a_k,b_k\in\mathcal O(U)$, and $\rho\in\Omega^2(Z_U)[[z]]$. By Step 1 we can write $\rho|_{z=0}=(a_n+b_n\partial_1\mathcal W)\zeta-d\mathcal W\wedge\eta_n$ with $\eta_n\in\Omega^1(Z_U)$. Then
\[
z^n\rho-z^n(a_n+b_n\partial_1\mathcal W)\zeta-(zd-d\mathcal W\wedge)(z^n\eta_n)=z^n\big(\rho-\rho|_{z=0}\big)-z^{n+1}d\eta_n\in z^{n+1}\,\Omega^2(Z_U)[[z]] .
\]
Starting with $n=0$ and iterating, we get $a_k,b_k$ and $\eta_k$ for all $k\geq0$. The series $\sum_kz^k\eta_k$ converges $z$-adically, so $\omega=\sum_kz^k(a_k+b_k\partial_1\mathcal W)\zeta+(zd-d\mathcal W\wedge)\sum_kz^k\eta_k$. Hence $[\zeta]$ and $[\partial_1\mathcal W\,\zeta]$ generate $\mathcal H(U)$.

{\em Step 3: independence.} Suppose that $(f_0+f_1\partial_1\mathcal W)\zeta=(zd-d\mathcal W\wedge)\eta$ with $f_0,f_1\in\mathcal O(U)[[z]]$, not both zero. Write $f_i=z^ng_i$, where $g_0|_{z=0}$ and $g_1|_{z=0}$ are not both zero. If $n\geq1$, then reducing modulo $z$ gives $d\mathcal W\wedge\eta|_{z=0}=0$. By Step 1, $\eta|_{z=0}=\xi\,d\mathcal W$ for some $\xi\in\mathcal O(Z_U)$. Then $\eta':=\eta+(zd-d\mathcal W\wedge)\xi=\eta-\eta|_{z=0}+z\,d\xi$ is divisible by $z$. Moreover, $(zd-d\mathcal W\wedge)\eta'=(zd-d\mathcal W\wedge)\eta$, because $(zd-d\mathcal W\wedge)^2=0$. Since multiplication by $z$ is injective, we may divide by $z$ and replace $n$ by $n-1$. After $n$ steps we get $(g_0+g_1\partial_1\mathcal W)\zeta=(zd-d\mathcal W\wedge)\eta''$. Modulo $z$, this says that $(g_0|_{z=0}+g_1|_{z=0}\,\partial_1\mathcal W)\zeta\in d\mathcal W\wedge\Omega^1(Z_U)$, which contradicts Step 1.
\qed

\medskip

Using the data $(M,\circ,\eta)$, let us recall the so-called \emph{Dubrovin connection}. It is the connection on $TM\times\CC^*_z$ defined by 
\[
\nabla_{\partial_a}=\partial_a+\frac1z\,\partial_a\circ,\qquad a=0,1 ,
\]
where $\partial_a$ on the right acts on the components in the flat
frame. Let $\Gamma\subset(\CC^*)^2$ be a real $2$-cycle, equipped with a branch of $(uv)^{m/z}$, along which ${\rm Re}(\mathcal{W}_t/z)\to+\infty$ at infinity, and put
\[
I_\Gamma(t,z)=\int_\Gamma e^{-\mathcal{W}_t/z}\,\zeta .
\]
In the next proposition we compute the differential equations satisfied by the oscillatory integrals. If a function $I$ satisfies \eqref{qde} below, then its gradient $\sum_{a,b}\eta^{ab}\,\partial_aI\,\partial_b$ is a flat section of $\nabla$, because $\eta$ is constant and the tensor $c_{abc}=\eta(\partial_a\circ\partial_b,\partial_c)$ is symmetric; in this sense the oscillatory integrals are solutions of the Dubrovin connection. Moreover, the proof of Proposition \ref{pr:dubrovin} uses only Stokes' theorem, i.e., it is a computation in the twisted de Rham cohomology $\mathcal H$ of Lemma \ref{le:free}. This cohomology carries the Gauss--Manin connection $\nabla^{\rm GM}_{\partial_a}[\omega]=[\partial_a\omega-\tfrac1z\,\partial_a\mathcal W\,\omega]$, which corresponds to differentiation under the integral sign of $\int e^{-\mathcal W/z}\omega$. By Lemma \ref{le:free} (see \cite[Proposition 4.24]{MilanovSaito} for the general statement), the classes $[\zeta]$ and $-z\nabla^{\rm GM}_{\partial_1}[\zeta]=[\partial_1\mathcal W\,\zeta]$ form a basis of $\mathcal H$, and \eqref{qde} shows that the map $\partial_a\mapsto-z\nabla^{\rm GM}_{\partial_a}[\zeta]$ identifies the connection $\partial_a-\tfrac1z\,\partial_a\circ$, i.e., the Dubrovin connection with $z$ replaced by $-z$, with the Gauss--Manin connection $\nabla^{\rm GM}$ of $\mathcal H$. This has two consequences. First, the Dubrovin connection is flat for all $z$, which gives another proof of the fact that $(M,\circ,\eta)$ is a Frobenius structure. Second, $\zeta$ is a primitive form in the sense explained above, because choosing a form for which the Gauss--Manin connection takes the form of a Dubrovin connection is equivalent to choosing a primitive form (see \cite{SaitoTakahashi2008} and \cite[Section 4.6]{MilanovSaito}).
\begin{proposition}
\label{pr:dubrovin}
The oscillatory integrals satisfy
\begin{align}
\label{qde}
(-z\partial_a)(-z\partial_b)\,I_\Gamma=\sum_cc_{ab}^c\,(-z\partial_c)\,I_\Gamma,\qquad \partial_a\circ\partial_b=\sum_cc_{ab}^c\,\partial_c ,
\end{align}
that is $-z\partial_0I_\Gamma=I_\Gamma$ and
$(z\theta)^2I_\Gamma=q\,(z\theta+m)\,I_\Gamma$. 
\end{proposition}
\proof
Since $\partial_0\mathcal{W}=1$, we have $-z\partial_0I_\Gamma=I_\Gamma$, which is \eqref{qde} for $a=0$. Since $\partial_1\mathcal{W}=-qv$, we get $(-z\partial_1)^2I_\Gamma=\int_\Gamma(zqv+q^2v^2)e^{-\mathcal{W}/z}\zeta$, while by \eqref{product} the RHS of \eqref{qde} for $a=b=1$ is $q(m+qv)$ integrated against $e^{-\mathcal{W}/z}\zeta$. By Stokes' theorem, $\int_\Gamma\big(u\partial_ug-\tfrac1z\,g\,u\partial_u\mathcal{W}\big)e^{-\mathcal{W}/z}\zeta=0$ for every Laurent polynomial $g$, and similarly for $v\partial_v$. Applied to $v\partial_v$ with $g=zq$, to $u\partial_u$ with $g=zqv$, and to $v\partial_v$ with $g=zqv$, this gives that the integrals of
\[
quv-q^2v-qm,\qquad quv^2-quv-qmv,\qquad qzv-quv^2+q^2v^2+qmv
\]
against $e^{-\mathcal{W}/z}\zeta$ vanish. Adding the last two and then using the first one, we get $\int_\Gamma(zqv+q^2v^2-q^2v-qm)e^{-\mathcal{W}/z}\zeta=0$, which is \eqref{qde} for $a=b=1$. 
\qed

\medskip
Let us clarify the relation between the differential equation \eqref{kummer} and the Dubrovin connection. Denote by $\mathcal{W}^{(m)}$ the unfolding \eqref{unfolding} with parameter $m$ and by $I^{(m)}_\Gamma$ its oscillatory integrals. Put $z=-h$. The integration form of Section \ref{sec:complexification} is $du\wedge dv=uv\,\zeta$, and $uv\,e^{-\mathcal{W}^{(m)}/z}=e^{-\mathcal{W}^{(m+z)}/z}$. Hence, by \eqref{lens-in-unfolding}, after the substitution $(u,v)\mapsto(t_2u,v/t_2)$ we get
\[
f(t_1,t_2)=\int_\Gamma e^{W/h}\,du\wedge dv=I^{(m-h)}_{\Gamma'}\big(t^0=q,\ t^1=\log q,\ z=-h\big),\qquad q=t_1t_2,
\]
where $\Gamma'=\{(u,v)\,|\,u=q\,\overline v\}$ is the image of the
real slice. The cycle $\Gamma'$ depends on $q$, but this does not
affect the differential equations: for $q$ close to a fixed $q_0>0$,
the cycles $\{u=s\,\overline v\}$ with $s$ between $q_0$ and $q$ lie in
the region where the integrand decays at infinity, so by Stokes'
theorem we may replace $\Gamma'$ by the fixed cycle
$\{u=q_0\overline v\}$. In other words, $g(q)$
is the oscillatory integral of the Frobenius manifold with parameter
$m-h$, restricted to the curve $t^0=q$.
Put $m'=m-h=m+z$. By Proposition \ref{pr:dubrovin},
$-z\partial_0I^{(m')}=I^{(m')}$, so
$I^{(m')}(t^0,t^1)=e^{-t^0/z}\,\widetilde I(e^{t^1})$ with $\widetilde
I(q):=I^{(m')}(0,\log q)$, and the second equation in \eqref{qde},
specialized to $t^0=0$, gives $(z\theta)^2\widetilde I=q(z\theta+m')\widetilde I$. On the curve $t^0=q$ we have $g=e^{-q/z}\widetilde I$, and since $e^{-q/z}\circ z\theta\circ e^{q/z}=z\theta+q$, the function $g$ satisfies $(z\theta+q)^2g=q(z\theta+q+m+z)g$, i.e., after expanding,
\[
(z\theta)^2g=q\,(m-z\theta)\,g .
\]
With $z=-h$ this is \eqref{kummer}. 
%Thus \eqref{kummer} is the equation for the flat sections of the Dubrovin connection of the Frobenius manifold of Proposition \ref{pr:frobenius} with $m$ replaced by $m-h$, restricted to the curve $(t^0,t^1)=(q,\log q)$ that carries the lens family. This is the shift $\lambda=m-h$ and the evaluation at $\tau=q\cdot1$ that appear in Corollary \ref{co:FK}.

\begin{remark}
\label{re:whittaker}
In the variable $x=q/h$, \eqref{kummer} becomes $\theta^2g=x(\theta+\tfrac mh)g$, i.e., Kummer's equation $xg''+(1-x)g'-\tfrac mh\,g=0$ with parameters $a=\tfrac mh$, $b=1$. The substitution $\mathsf{w}(x)=e^{-x/2}x^{1/2}g(hx)$ transforms it into the Whittaker equation
\[
\frac{d^2\mathsf{w}}{dx^2}+\Big(-\frac14+\frac{\kappa}{x}+\frac{1}{4x^2}\Big)\mathsf{w}=0,\qquad \kappa=\frac12-\frac mh,
\]
with parameters $(\kappa,\mu)=(\tfrac12-\tfrac mh,0)$, see \cite[\textsection 13.14]{DLMF}. Hence the Fresnel--Kirchhoff integral, multiplied by $e^{-x/2}x^{1/2}$, is a solution of the Whittaker equation, and the Whittaker equation is a gauge transform of the restriction of the equations \eqref{qde} of the Dubrovin connection, with $m$ replaced by $m-h$, to the curve $(t^0,t^1)=(q,\log q)$.
\end{remark}

\subsection{Toric manifolds, central charges, and Givental's mirror}
\label{sec:toric}
In this section we recall the necessary background on toric manifolds and their mirrors, including the case of non-compact toric manifolds with a torus action.

\paragraph{GIT data.} Let $K=(\CC^\times)^r$ act on $\CC^n$ by 
\[
t\cdot x=(t^{a_1}x_1,\dots,t^{a_n}x_n),\qquad t^{a_j}:=t_1^{a_{1j}}\cdots t_r^{a_{rj}},
\]
where $A=(a_{ij})$ is an $r\times n$ integer matrix ($A$ stands for action) with columns $a_1,\dots,a_n\in\ZZ^r$. We assume that $A$ has rank $r$ and that the image of $A^T:\ZZ^r\to\ZZ^n$ is saturated, so that $t\mapsto(t^{a_1},\dots,t^{a_n})$ embeds $K$ as a subtorus of $(\CC^\times)^n$. Let $V\subset\RR^n$ be the subspace spanned by the rows of $A$, let $V^\perp$ be its orthogonal complement, and let $\pi:\RR^n\to V$ be the orthogonal projection. Then:
\begin{itemize}
\item the cocharacter lattice of $K$ is ${\rm Hom}(\CC^\times,K)=A^T(\ZZ^r)=V\cap\ZZ^n$;
\item the character lattice of $K$ is ${\rm Hom}(K,\CC^\times)=\ZZ^n/(V^\perp\cap\ZZ^n)\cong\pi(\ZZ^n)$, where $\pi(\mu)$ for $\mu\in \ZZ^n$ corresponds to the restriction to $K$ of the character $x\mapsto x^\mu$ of $(\CC^\times)^n$;
\item the natural pairing between characters and cocharacters is the dot product of $\RR^n$.
\end{itemize}
In particular, $K$ acts on the coordinate $x_j$ with weight $D_j:=\pi(e_j)\in\pi(\ZZ^n)$, where $e_1,\dots,e_n$ is the standard basis. Let $p_1,\dots,p_r\in\pi(\ZZ^n)$ be the characters $t\mapsto t_1,\dots,t\mapsto t_r$. Then $D_j=\sum_i a_{ij}p_i$.

\paragraph{The toric manifold.} Choose a {\em stability condition} $\zeta\in V$, generic in the sense that it does not lie on any hyperplane spanned by $D_j$'s. Let
\[
\mathcal{A}=\Big\{I\subset\{1,\dots,n\}\ \Big|\ \zeta\in\sum_{j\in I}\RR_{>0}D_j\Big\}
\]
be the set of {\em anticones}, let $U_\zeta=\{x\in\CC^n\ |\ \{j\ |\ x_j\neq0\}\in\mathcal{A}\}$, and let $X=U_\zeta/K$. We assume:
\begin{enumerate}
\item[(i)] for every $I\in\mathcal{A}$ the vectors $D_j$, $j\in I$, span the lattice $\pi(\ZZ^n)$;
\item[(ii)] for every $j$ the complement $\{1,\dots,n\}\setminus\{j\}$ is an anticone.
\end{enumerate}
By (i), $K$ acts freely on $U_\zeta$ and $X$ is a smooth toric variety of dimension $D:=n-r$, which in general is non-compact. Since $\mathcal{A}$ is closed under taking supersets, (ii) means that the divisor $\{x_j=0\}$ of $X$ is non-empty for every $j$; we denote it also by $D_j$. Equivalently, the complement of $U_\zeta$ in $\CC^n$ has codimension at least $2$. Condition (ii) excludes redundant coordinates: if $\{1,\dots,n\}\setminus\{j\}$ is not an anticone, then $x_j$ does not vanish on $U_\zeta$, the line bundle $\mathcal{O}(D_j)$ is trivial, $D_j=0$ in $H^2(X,\ZZ)$, and the characters $p_i$ satisfy the linear relation $\sum_ia_{ij}P_i=0$ in $H^2(X,\ZZ)$; in this case one can use $x_j$ to remove one coordinate and one factor of $K$. 

\paragraph{Curve classes.} A character $\chi$ of $K$ defines a line bundle $U_\zeta\times_K\CC_\chi$ on $X$. Since the complement of $U_\zeta$ has codimension at least $2$ by (ii), this gives an isomorphism $\pi(\ZZ^n)\cong{\rm Pic}(X)= H^2(X,\ZZ)$ under which the character $D_j$ corresponds to the class of the divisor $D_j$. Dually, $H_2(X,\ZZ)\cong V\cap\ZZ^n$, and for $\beta\in V\cap\ZZ^n$ the intersection number of $\beta$ with the divisor $D_j$ is the $j$-th coordinate $\beta_j$ of $\beta$. Let $P_i\in H^2(X,\ZZ)$ be the class corresponding to $p_i$; then $P_1,\dots,P_r$ is a basis of $H^2(X,\ZZ)$ and we put $q^\beta=q_1^{\langle P_1,\beta\rangle}\cdots q_r^{\langle P_r,\beta\rangle}$, where $q_1,\dots,q_r$ are the Novikov variables. The nef cone of $X$ is the closure of the chamber $\bigcap_{I\in\mathcal{A}}\sum_{j\in I}\RR_{\ge0}D_j$ containing $\zeta$, and the monoid ${\rm NE}(X)\subset H_2(X,\ZZ)$ of effective curve classes consists of the classes that pair non-negatively with the nef cone (see \cite{CoxLittleSchenck2011}).

\paragraph{Equivariant cohomology.} Let $T=(\CC^\times)^k$ act on $\CC^n$ by $s\cdot x=(s^{b_1}x_1,\dots,s^{b_n}x_n)$, where $b_1,\dots,b_n\in\ZZ^k$ are the columns of a $k\times n$ integer matrix $B$. This action commutes with $K$, so $T$ acts on $X$. We assume that the fixed point set $X^T$ is compact; in the examples $T$ scales the non-compact directions of $X$. Let $\lambda_1,\dots,\lambda_k$ be the generators of $H^*_T({\rm pt};\CC)=\CC[\lambda_1,\dots,\lambda_k]$, and put
\[
w_j=\sum_l b_{lj}\lambda_l,\qquad u_j=\sum_i a_{ij}P_i+w_j\in H^2_T(X;\CC),
\]
so that $u_j$ is the $T$-equivariant first Chern class of the line bundle $\mathcal{O}(D_j)$, with $T$ acting on the fibers with weight $w_j$, and $P_i$ are the equivariant lifts with trivial $T$-weights. Then (see \cite{HauselSturmfels2002})
\[
H^*_T(X;\CC)=\CC[P_1,\dots,P_r,\lambda_1,\dots,\lambda_k]/I_{\rm SR},
\]
where the Stanley--Reisner ideal $I_{\rm SR}$ is generated by the products $\prod_{j\in J}u_j$ for all $J\subset\{1,\dots,n\}$ whose complement contains no anticone. The Euler sequence $0\to\mathcal{O}^r\to\bigoplus_j\mathcal{O}(D_j)\to TX\to0$ gives
\[
c_1^T(TX)=\sum_{j=1}^n u_j,\qquad \Gh_X:=\prod_{j=1}^n\Gamma(1+u_j),
\]
where $\Gh_X$ is the equivariant Gamma class. Since $X^T$ is compact, the equivariant integral $\int_X:H^*_T(X;\CC)\to\CC(\lambda_1,\dots,\lambda_k)$ is defined by the localization formula $\int_X\phi=\int_{X^T}\phi|_{X^T}/e_T(N_{X^T})$.

\paragraph{\texorpdfstring{The $J$-function and the $I$-function.}{The J-function and the I-function.}} The $T$-equivariant $J$-function of $X$ is 
\[
J(\tau,z):=-z+\tau+\sum_{\beta\in{\rm NE}(X)}\sum_{k=0}^\infty\frac{q^\beta}{k!}\,
\ev^T_{0*}\Big(\frac{1}{-z-\psi_0}\cup\ev_1^*\tau\cup\dots\cup\ev_k^*\tau\Big),\qquad \tau\in H^*_T(X;\CC),
\]
where the $(\beta,k)=(0,0),(0,1)$ terms are omitted, $\ev_i$ are the evaluation maps of the moduli space of genus-$0$ stable maps to $X$ of degree $\beta$ with $k+1$ marked points, $\psi_0$ is the psi class at the $0$-th marked point, and the pushforward $\ev^T_{0*}$ is defined by virtual localization. By the string equation, $J(\tau+c\,1,z)=e^{-c/z}J(\tau,z)$. The $T$-equivariant $I$-function of $X$ is
\[
I(q,z):=-z\sum_{\beta\in V\cap\ZZ^n}q^\beta\prod_{j=1}^n\frac{\prod_{k\le0}(u_j-kz)}{\prod_{k\le\beta_j}(u_j-kz)},
\]
where the ratio means $\prod_{k=\beta_j+1}^0(u_j-kz)$ if $\beta_j<0$ and $1/\prod_{k=1}^{\beta_j}(u_j-kz)$ if $\beta_j\ge0$. If $\{j\,|\,\beta_j\ge0\}$ contains no anticone, the corresponding term contains the factor $\prod_{j:\beta_j<0}u_j\in I_{\rm SR}$ and vanishes, while the remaining $\beta$ belong to ${\rm NE}(X)$. Suppose that $I(q,z)=-z+\tau(q)+O(z^{-1})$. Then the mirror theorem of Givental \cite{Givental1996,Givental1998}, proved for toric stacks (including non-compact ones with torus actions as above) by Coates--Corti--Iritani--Tseng \cite{CCIT2015}, states that
\begin{align}
\label{mirror-thm}
J(\tau(q),z)=I(q,z).
\end{align}
The map $q\mapsto\tau(q)$ is called the {\em mirror map}.

\paragraph{Central charges.} We grade $H^*_T(X;\CC)$ by the complex degree, with $\deg\lambda_l=1$, and define the operators
\[
\deg(\phi)=k\,\phi,\qquad \theta(\phi)=\Big(\frac D2-k\Big)\phi\qquad\text{for }\phi\text{ of degree }k,\qquad \rho(\phi)=c_1^T(TX)\cup\phi,
\]
extended to the appropriate completions of $H^*_T(X;\CC)$. For a $T$-equivariant coherent sheaf $E$ on $X$ we put
\[
\Psi(E):=(2\pi)^{\frac{1-D}{2}}\,\Gh_X\cup q_1^{-P_1}\cdots q_r^{-P_r}\cup(2\pi\ii)^{\deg}\operatorname{ch}_T(E),
\]
\[
Z(E)(\tau,z):=\frac{1}{\sqrt{2\pi}}\int_X\frac{J(\tau,z)}{-z}\cup z^{\theta}z^{\rho}\,\Psi(E),
\]
where $z^\theta=e^{\theta\log z}$ and $z^\rho=e^{\rho\log z}$. We call $Z(E)$ the {\em central charge} of $E$. (We write $D=\dim_\CC X$, to avoid a clash with the number $n$ of homogeneous coordinates.) The factor $q^{-P}$ makes $Z(E)$ a function of the products $q_ie^{t_i}$, where $\tau=\sum_it_iP_i+\cdots$, by the divisor equation.

\paragraph{Givental's mirror.} Let $x_1,\dots,x_n$ be the coordinates on $(\CC^\times)^n$, let $\mathfrak{q}:(\CC^\times)^n\to(\CC^\times)^r$, $\mathfrak{q}_i(x)=\prod_jx_j^{a_{ij}}$, and for $q\in(\CC^\times)^r$ let $Y_q=\mathfrak{q}^{-1}(q)$, a torus of dimension $D$. Givental's mirror potential and the holomorphic volume form are
\[
W_q=\sum_{j=1}^n\big(x_j-w_j\log x_j\big)\Big|_{Y_q},\qquad 
\omega_q=\frac{d\log x_1\wedge\dots\wedge d\log x_n}{d\log\mathfrak{q}_1\wedge\dots\wedge d\log\mathfrak{q}_r}\Big|_{Y_q},
\]
see \cite{Givental1996,Givental1998,HoriVafa2000}. The logarithmic terms come from the $T$-action; $e^{-W_q/z}=e^{-\sum_jx_j/z}\prod_jx_j^{w_j/z}$ is a multivalued function. We consider oscillatory integrals $\int_\Gamma e^{-W_q/z}\omega_q$ over real $D$-dimensional cycles $\Gamma\subset Y_q$, equipped with a branch of $\prod_jx_j^{w_j/z}$, along which ${\rm Re}(W_q/z)\to+\infty$ at infinity, so that the integrals converge.

\paragraph{Mirror symmetry for central charges.} The mirror symmetry statement is that central charges are oscillatory integrals: for every $E$ there is a cycle $\Gamma_E$ as above such that
\begin{align}
\label{central-charge-mirror}
Z(E)(\tau(q),z)=(2\pi z)^{-D/2}\int_{\Gamma_E}e^{-W_q/z}\,\omega_q .
\end{align}
For compact toric manifolds (with trivial $T$) this is a theorem of Iritani \cite{Iritani2009}, stated there in a different normalization of the central charge; in that case the structure sheaf $\mathcal{O}_X$ corresponds to the positive real locus $Y_q\cap\RR^n_{>0}$ for $q\in\RR^r_{>0}$ and $z>0$. For line bundles on compact Fano toric orbifolds it was reproved by Aleshkin--Fang--Wang \cite{AFW2025}, using a Fourier transform of the equivariant mirror symmetry of $\CC^n$. For non-compact toric manifolds with a torus action as above, we are not aware of a proof in the literature. In the next section we prove \eqref{central-charge-mirror} for $X=\operatorname{Tot}\mathcal{O}_{\PP^1}(-1)$ and every $E\in K_T(X)$ (Theorem \ref{th:main}), and we show that the oscillatory integral for the structure sheaf $\mathcal{O}_L$ of a fiber is the Fresnel--Kirchhoff integral \eqref{amplification}.

\section{The Fresnel--Kirchhoff integral as a central charge}
\label{sec:central-charge}

\subsection{\texorpdfstring{The toric data of $\operatorname{Tot}\mathcal{O}_{\PP^1}(-1)$}{The toric data of Tot O(-1)}}
Let $n=3$, $r=1$, and $A=(1,1,-1)$, i.e., $K=\CC^\times$ acts on $\CC^3$ with weights $(1,1,-1)$. Then $V=\RR(1,1,-1)$, the cocharacter lattice is $V\cap\ZZ^3=\ZZ\ell$ with $\ell=(1,1,-1)$, and $D_1=D_2=\tfrac13\ell=p_1$, $D_3=-p_1$. For $\zeta>0$ the anticones are the subsets of $\{1,2,3\}$ containing $1$ or $2$, so $U_\zeta=\{(x_1,x_2)\neq(0,0)\}$ and 
\[
X=U_\zeta/\CC^\times=\operatorname{Tot}\mathcal{O}_{\PP^1}(-1)=\operatorname{Bl}_0\CC^2,
\]
with the projection $[x_1:x_2:x_3]\mapsto[x_1:x_2]$ to $\PP^1$; the fiber coordinate is $x_3$. The divisor $D_3=\{x_3=0\}$ is the zero section $C\cong\PP^1$, the exceptional curve of the blowup, and $D_1=\{x_1=0\}$ is the fiber $L$ over $[0:1]$. We have $H^2(X,\ZZ)=\ZZ P$, $P=P_1$, $H_2(X,\ZZ)=\ZZ\ell$ with $\langle P,\ell\rangle=1$, $\ell$ is the class of $C$, and ${\rm NE}(X)=\ZZ_{\ge0}\ell$; we write $q^{d\ell}=q^d$. The dimension is $D=2$.

Let $T=\CC^\times$ act by scaling the fiber, i.e., $B=(0,0,1)$, and let $\lambda$ be the equivariant parameter. The fixed point set $X^T=C$ is compact. We have $u_1=u_2=P$, $u_3=\lambda-P$, and the only Stanley--Reisner relation is $u_1u_2=P^2=0$, so
\[
H^*_T(X;\CC)=\CC[P,\lambda]/(P^2),\qquad c_1^T(TX)=P+\lambda,\qquad \Gh_X=\Gamma(1+P)^2\,\Gamma(1+\lambda-P).
\]
The normal bundle of $C$ is $\mathcal{O}_{\PP^1}(-1)$ with $T$-weight $\lambda$, so $e_T(N_C)=\lambda-P$ and the localization formula gives
\begin{align}
\label{loc-O(-1)}
\int_X(\phi_0+\phi_1P)=\int_{\PP^1}\frac{\phi_0+\phi_1P}{\lambda-P}=\frac{\phi_0}{\lambda^2}+\frac{\phi_1}{\lambda},\qquad \phi_0,\phi_1\in\CC(\lambda).
\end{align}
For $\beta=d\ell$ we have $\beta=(d,d,-d)$, so the $I$-function is
\[
I(q,z)=-z\sum_{d=0}^\infty q^d\,\frac{\prod_{i=0}^{d-1}(\lambda-P+iz)}{\prod_{k=1}^{d}(P-kz)^2}.
\]
The term of degree $d\geq1$ is $O(z^{-d})$, so $I(q,z)=-z+O(z^{-1})$, the mirror map is trivial, $\tau(q)=0$, and by \eqref{mirror-thm} $J(0,z)=I(q,z)$. Setting $P=0$ we get
\begin{align}
\label{I0}
\frac{I(q,z)}{-z}\Big|_{P=0}=\sum_{d=0}^\infty\frac{(\lambda/z)_d}{(d!)^2}\Big(\frac qz\Big)^d={}_1F_1\Big(\frac\lambda z;\,1;\,\frac qz\Big),
\end{align}
where $(a)_d=a(a+1)\cdots(a+d-1)$, because $\prod_{i=0}^{d-1}(\lambda+iz)=z^d(\lambda/z)_d$.

\paragraph{Quantum cohomology and the Frobenius manifold of Section \ref{sec:frobenius}.} Let $\tau=t^0\,1+t^1P$, put $\partial_a=\partial/\partial t^a$, $\phi_0=1$, $\phi_1=P$, and let $\phi_a\circ_\tau\phi_b=\sum_cc_{ab}^c(\tau)\,\phi_c$ be the $T$-equivariant quantum product. The $J$-function satisfies the quantum differential equations (see \cite{Givental1996})
\begin{align}
\label{qde-X}
(-z\partial_a)(-z\partial_b)\,\mathcal J=\sum_cc_{ab}^c(\tau)\,(-z\partial_c)\,\mathcal J,\qquad \mathcal J(\tau,z):=\frac{J(\tau,z)}{-z}.
\end{align}
(With our sign conventions, this can be checked at $q=0$, where $\mathcal J=e^{-\tau/z}$ and $c_{ab}^c$ are the structure constants of the cup product.) By the string and divisor equations and the mirror theorem $J(0,z)=I(q,z)$,
\begin{align}
\label{J-tau}
\mathcal J(\tau,z)=e^{-(t^0+t^1P)/z}\sum_{d=0}^\infty Q^d\,\frac{\prod_{i=0}^{d-1}(\lambda-P+iz)}{\prod_{k=1}^{d}(P-kz)^2},\qquad Q:=q\,e^{t^1}.
\end{align}

\begin{proposition}
\label{pr:QH}
The $T$-equivariant quantum product of $X$ at $\tau=t^0\,1+t^1P$ is given by
\[
1\circ_\tau\phi=\phi,\qquad P\circ_\tau P=Q\,(\lambda-P),\qquad Q=q\,e^{t^1},
\]
and the equivariant Poincar\'e pairing is $(1,1)=\lambda^{-2}$, $(1,P)=\lambda^{-1}$, $(P,P)=0$. Consequently, for every $m\in\CC^*$, the specialization $\lambda=m$, $q=1$ of the $T$-equivariant quantum cohomology of $X$, restricted to $\tau\in\CC\,1\oplus\CC\,P$, is isomorphic to the Frobenius manifold $(M,\circ,\eta)$ of Proposition \ref{pr:frobenius} via $(t^0,t^1)\mapsto t^0\,1+t^1P$, $\partial_0\mapsto1$, $\partial_1\mapsto P$. In particular, the genus-$0$ potential of $X$ coincides with the Frobenius potential $\Phi$ of Proposition \ref{pr:frobenius}, up to quadratic terms.
\end{proposition}
\proof
The unit axiom gives $1\circ_\tau\phi=\phi$, and the pairing is given by \eqref{loc-O(-1)}. Put $D_a=-z\partial_a$. Since $D_1\big(e^{-t^1P/z}Q^d\big)=(P-dz)\,e^{-t^1P/z}Q^d$, applying $D_1^2$ to the term of degree $d$ in \eqref{J-tau} cancels one factor $(P-dz)^2$ of the denominator, and the term with $d=0$ is killed because $P^2=0$. On the other hand, $\lambda-D_1=\lambda+z\partial_1$ multiplies the term of degree $d-1$ by $\lambda-P+(d-1)z$. Comparing the terms of the two sides, we get
\[
D_1^2\,\mathcal J=Q\,(\lambda D_0-D_1)\,\mathcal J,
\]
where $D_0\mathcal J=\mathcal J$. Subtracting \eqref{qde-X} with $a=b=1$, we get
\[
\big(c_{11}^0(\tau)-\lambda Q\big)\,D_0\mathcal J+\big(c_{11}^1(\tau)+Q\big)\,D_1\mathcal J=0 .
\]
The coefficients do not depend on $z$. Moreover, every term of degree $d\ge1$ in \eqref{J-tau}, and also its image under $D_1$, is $O(z^{-1})$ as $z\to\infty$. Hence $D_0\mathcal J=1+O(z^{-1})$ and $D_1\mathcal J=P+O(z^{-1})$, coefficientwise in $Q$. Letting $z\to\infty$, we get $c_{11}^0=\lambda Q$ and $c_{11}^1=-Q$, i.e., $P\circ_\tau P=Q(\lambda-P)$. For $\lambda=m$ and $q=1$ we have $Q=e^{t^1}$, so the product and the pairing coincide with \eqref{product} and with the pairing $\eta$ of Proposition \ref{pr:frobenius}. The last statement follows, because the third derivatives of both potentials are $\eta(\partial_a\circ\partial_b,\partial_c)$.
\qed

\noindent Note that \eqref{qde-X} for $\lambda=m$ and $q=1$ is the system \eqref{qde} of Proposition \ref{pr:dubrovin}. In other words, the components of $J/(-z)$ and the oscillatory integrals $I_\Gamma$ of the unfolding $\mathcal W$ satisfy the same system of differential equations. Theorem \ref{th:main} and Remark \ref{re:general-tau} below identify particular solutions on both sides.

\subsection{\texorpdfstring{The central charges of $\mathcal{O}_L$ and $\mathcal{O}_X$}{The central charges of O\_L and O\_X}}
\begin{lemma}
\label{le:ZOL}
Let $\mathcal{O}_L$ be the structure sheaf of the fiber $L=D_1$, with its natural $T$-equivariant structure. Then
\[
Z(\mathcal{O}_L)(0,z)=\frac{\ii}{z}\,z^{\lambda/z}\,\Gamma\Big(\frac\lambda z\Big)\ {}_1F_1\Big(\frac\lambda z;\,1;\,\frac qz\Big).
\]
\end{lemma}
\proof
The exact sequence $0\to\mathcal{O}(-D_1)\to\mathcal{O}\to\mathcal{O}_L\to0$ gives $\operatorname{ch}_T(\mathcal{O}_L)=1-e^{-u_1}=1-e^{-P}=P$, since $P^2=0$. Hence $(2\pi\ii)^{\deg}\operatorname{ch}_T(\mathcal{O}_L)=2\pi\ii P$, and since every class multiplied by $P$ may be evaluated at $P=0$,
\[
\Psi(\mathcal{O}_L)=(2\pi)^{-\frac12}\,\Gamma(1+P)^2\Gamma(1+\lambda-P)\,q^{-P}\cdot2\pi\ii P=\ii\sqrt{2\pi}\,P\,\Gamma(1+\lambda).
\]
Since $\rho=P+\lambda$, we get $z^\rho\Psi(\mathcal{O}_L)=\ii\sqrt{2\pi}\,P\,\Gamma(1+\lambda)\,z^{\lambda}$. The operator $z^\theta$ acts on a homogeneous class of degree $k$ by $z^{1-k}$, i.e., $z^\theta\phi(P,\lambda)=z\,\phi(P/z,\lambda/z)$, so
\[
z^\theta z^\rho\Psi(\mathcal{O}_L)=\ii\sqrt{2\pi}\,P\,\Gamma\Big(1+\frac\lambda z\Big)\,z^{\lambda/z}.
\]
By \eqref{loc-O(-1)}, $\int_XP\cup\alpha=\alpha|_{P=0}/\lambda$ for every $\alpha$. Using $J(0,z)=I(q,z)$ and \eqref{I0} we get
\[
Z(\mathcal{O}_L)(0,z)=\frac{1}{\sqrt{2\pi}}\cdot\frac1\lambda\,{}_1F_1\Big(\frac\lambda z;1;\frac qz\Big)\cdot\ii\sqrt{2\pi}\,\Gamma\Big(1+\frac\lambda z\Big)z^{\lambda/z},
\]
and $\Gamma(1+\tfrac\lambda z)/\lambda=\Gamma(\tfrac\lambda z)/z$.
\qed

For the structure sheaf of $X$ we need another solution of Kummer's equation. Recall that {\em Tricomi's confluent hypergeometric function} $U(a,b,x)$ is the solution of Kummer's equation $xg''+(b-x)g'-ag=0$ with $U(a,b,x)\sim x^{-a}$ as $x\to+\infty$. For ${\rm Re}\,a>0$ and ${\rm Re}\,x>0$ it is given by the integral representation \cite[13.4.4]{DLMF}
\begin{align}
\label{tricomi-int}
U(a,b,x)=\frac{1}{\Gamma(a)}\int_0^\infty e^{-xy}\,y^{a-1}(1+y)^{b-a-1}\,dy ,
\end{align}
and for $b=1$ it has the logarithmic expansion at $x=0$ \cite[13.2.9]{DLMF}
\begin{align}
\label{tricomi-exp}
U(a,1,x)=-\frac{1}{\Gamma(a)}\sum_{d=0}^\infty\frac{(a)_d}{(d!)^2}\,x^d\big(\log x+\psi(a+d)-2\psi(1+d)\big),
\end{align}
where $\psi=\Gamma'/\Gamma$. In particular, $U(a,1,x)$ and ${}_1F_1(a;1;x)$ form a basis of solutions of Kummer's equation with $b=1$.

\begin{lemma}
\label{le:ZO}
Let $a=\lambda/z\notin\ZZ_{\le0}$ and $x=q/z$. Then
\[
Z(\mathcal{O}_X)(0,z)=\frac{z^{a}}{2\pi z}\,\Gamma(a)^2\,U(a,1,x).
\]
\end{lemma}
\proof
Put $\widetilde P=P/z$. As in the proof of Lemma \ref{le:ZOL}, $z^\theta z^\rho\Psi(\mathcal{O}_X)=\frac{z}{\sqrt{2\pi}}\,z^{a}\,\Gamma(1+\widetilde P)^2\,\Gamma(1+a-\widetilde P)\,x^{-\widetilde P}$, where we used $q^{-\widetilde P}z^{\widetilde P}=x^{-\widetilde P}$. By \eqref{I0}, before setting $P=0$,
\[
\frac{I(q,z)}{-z}=\sum_{d=0}^\infty x^d\,\frac{(a-\widetilde P)_d}{\big((1-\widetilde P)_d\big)^2}.
\]
Since $\Gamma(1+\widetilde P)\Gamma(1-\widetilde P)=\pi\widetilde P/\sin(\pi\widetilde P)\equiv1$ modulo $P^2$, and $(a-\widetilde P)_d\,\Gamma(1+a-\widetilde P)=(a-\widetilde P)\,\Gamma(a+d-\widetilde P)$, we get, modulo $P^2$,
\[
\frac{I(q,z)}{-z}\cup z^\theta z^\rho\Psi(\mathcal{O}_X)=\frac{z^{1+a}}{\sqrt{2\pi}}\,(a-\widetilde P)\,G(\widetilde P),\qquad G(\varepsilon)=\sum_{d=0}^\infty\frac{\Gamma(a+d-\varepsilon)}{\Gamma(1+d-\varepsilon)^2}\,x^{d-\varepsilon}.
\]
By \eqref{loc-O(-1)}, for a power series $\phi$ we have $\int_X\phi(\widetilde P)=\phi(0)/\lambda^2+\phi'(0)/(z\lambda)=\big(\phi(0)+a\phi'(0)\big)/(z^2a^2)$, and for $\phi(\varepsilon)=(a-\varepsilon)G(\varepsilon)$ this equals $G'(0)/z^2$. Hence, using $J(0,z)=I(q,z)$,
\[
\begin{aligned}
Z(\mathcal{O}_X)(0,z)&=\frac{z^{a}}{2\pi z}\,G'(0)=-\frac{z^a}{2\pi z}\sum_{d=0}^\infty\frac{\Gamma(a+d)}{(d!)^2}\,x^d\big(\log x+\psi(a+d)-2\psi(1+d)\big)\\
&=\frac{z^a}{2\pi z}\,\Gamma(a)^2\,U(a,1,x),
\end{aligned}
\]
where the last equality is \eqref{tricomi-exp}.
\qed

\noindent Note that the double poles of $\Gamma(1+\widetilde P)^2$, i.e., the condition $P^2=0$, produce the logarithmic terms of $U(a,1,x)$, while for $\mathcal{O}_L$ the factor $P$ in $\operatorname{ch}_T(\mathcal{O}_L)$ removes them, and $U$ is replaced by ${}_1F_1$.

\subsection{\texorpdfstring{Mirror symmetry for $\operatorname{Tot}\mathcal{O}_{\PP^1}(-1)$}{Mirror symmetry for Tot O(-1)}}
\label{sec:mirror-X}
For $X=\operatorname{Tot}\mathcal{O}_{\PP^1}(-1)$ the mirror is $Y_q=\{x\in(\CC^\times)^3\ |\ x_1x_2=q\,x_3\}$, with
\[
W_q=x_1+x_2+x_3-\lambda\log x_3,\qquad \omega_q=d\log x_1\wedge d\log x_2 .
\]
Let us compare with the complexified time delay function \eqref{W}. The map
\begin{align}
\label{mirror-coords}
(u,v)\mapsto(x_1,x_2,x_3)=(-t_2u,\ -t_1v,\ uv)
\end{align}
identifies $(\CC^*)^2$ with $Y_q$ for $q=t_1t_2$, and under this identification
\[
W(u,v;t)=W_q+t_1t_2\quad\text{with }\lambda=m,\qquad \omega_q=d\log u\wedge d\log v .
\]
Thus the complexified time delay function is Givental's mirror potential of $\operatorname{Tot}\mathcal{O}_{\PP^1}(-1)$ with equivariant parameter $\lambda=m$, up to the constant $t_1t_2$. The integration form of the Fresnel--Kirchhoff integral is $du\wedge dv=x_3\,\omega_q$, and $x_3\,e^{-W_q/z}=e^{-W'_q/z}$, where $W'_q$ is the mirror potential with $\lambda$ replaced by $\lambda+z$. Therefore, with $z=-h$, the integrand $e^{W/h}du\wedge dv$ corresponds to $e^{-q/z}\,e^{-W_q/z}\omega_q$ with $\lambda=m-h$.

\paragraph{The two cycles.} Let $q>0$. We define two real $2$-dimensional cycles in $Y_q$, both equipped with the positive branch of $x_3^{\lambda/z}$:
\begin{enumerate}
\item[(i)] the positive real locus $\Gamma_{\mathcal{O}}=Y_q\cap\RR^3_{>0}$, parametrized by $(x_1,x_2)\in\RR^2_{>0}$ and oriented by $d\log x_1\wedge d\log x_2$;
\item[(ii)] the image of the real slice $\Gamma$ of Section \ref{sec:complexification} under \eqref{mirror-coords} with $t_1=t_2=\sqrt q$,
\begin{align}
\label{GammaL}
\Gamma_L=\{(x_1,\overline x_1,|x_1|^2/q)\ |\ x_1\in\CC^*\}\subset Y_q,
\end{align}
with the orientation opposite to the complex orientation of the $x_1$-plane (i.e., opposite to the one induced by $d^2x$ on $\Gamma$).
\end{enumerate}
If ${\rm Re}(1/z)>0$ and ${\rm Re}(\lambda/z)>0$, then $|e^{-W_q/z}|$ decays exponentially as some $x_j\to\infty$ along either cycle, and like $|x_3|^{{\rm Re}(\lambda/z)}$ as $x_3\to0$, so the oscillatory integrals over $\Gamma_{\mathcal{O}}$ and $\Gamma_L$ converge absolutely.

\begin{theorem}
\label{th:main}
Let $q>0$, ${\rm Re}(1/z)>0$, and ${\rm Re}(\lambda/z)>0$. Then:
\begin{enumerate}
\item[(a)] $\displaystyle Z(\mathcal{O}_L)(0,z)=\frac{1}{2\pi z}\int_{\Gamma_L}e^{-W_q/z}\,\omega_q$;
\item[(b)] $\displaystyle Z(\mathcal{O}_X)(0,z)=\frac{1}{2\pi z}\int_{\Gamma_{\mathcal{O}}}e^{-W_q/z}\,\omega_q$;
\item[(c)] the mirror symmetry statement \eqref{central-charge-mirror} holds for every $E\in K_T(X)$.
\end{enumerate}
\end{theorem}
\proof
Put $a=\lambda/z$ and $x=q/z$, so that ${\rm Re}\,a>0$ and ${\rm Re}\,x>0$. In each case we compute the oscillatory integral and compare it with Lemma \ref{le:ZOL} or Lemma \ref{le:ZO}. All powers are defined by the principal branch of the logarithm.

(a) Put $h=-z$ and $m=\lambda-z$, so that ${\rm Re}(1/h)<0$, $\lambda=m-h$, and ${\rm Re}(1-m/h)={\rm Re}\,a>0$; the latter is the condition for the convergence of the integral $f$ of Section \ref{sec:complexification} near $\bx=0$, and the arguments of that section apply verbatim. By the discussion above, with $t_1=t_2=\sqrt q$,
\[
\int_\Gamma e^{W/h}\,du\wedge dv=e^{q/h}\int_\Gamma e^{-W_q/z}\,\omega_q=-e^{q/h}\int_{\Gamma_L}e^{-W_q/z}\,\omega_q ,
\]
where $\Gamma$ is oriented by $d^2x$. By the definition of $F_h$ and Corollary \ref{co:ND},
\[
\begin{aligned}
\frac{1}{2\pi z}\int_{\Gamma_L}e^{-W_q/z}\omega_q&=\frac{e^{-q/h}}{2\pi h}\int_\Gamma e^{W/h}du\wedge dv=\ii\,e^{-q/h}F_h(\by)\\
&=\ii\,e^{-q/h}\Big(-\frac1h\Big)^{m/h}\Gamma\Big(1-\frac mh\Big)\,{}_1F_1\Big(\frac mh;1;\frac qh\Big),
\end{aligned}
\]
where $|\by|^2=q$. We have $1-m/h=a$, $q/h=-x$, and $(-1/h)^{m/h}=z^{-1}z^{a}$ for the principal branches. By Kummer's transformation ${}_1F_1(1-a;1;-x)=e^{-x}{}_1F_1(a;1;x)$, we get $e^{x}\,{}_1F_1(1-a;1;-x)={}_1F_1(a;1;x)$, so the RHS equals $\tfrac{\ii}{z}z^a\Gamma(a)\,{}_1F_1(a;1;x)$, which is $Z(\mathcal{O}_L)(0,z)$ by Lemma \ref{le:ZOL}. In particular,
\begin{align}
\label{ZF}
Z(\mathcal{O}_L)(0,z)=\ii\,e^{-q/h}F_h(\by),\qquad q=|\by|^2 .
\end{align}

(b) We parametrize $\Gamma_{\mathcal{O}}$ by $(x_1,x_2)\in\RR^2_{>0}$, with $x_3=x_1x_2/q$. Integrating first over $x_2$ by means of $\int_0^\infty e^{-cx_2}x_2^{a-1}dx_2=\Gamma(a)c^{-a}$ with $c=(1+x_1/q)/z$, ${\rm Re}\,c>0$, and then substituting $x_1=qy$, we get
\[
\begin{aligned}
\int_{\Gamma_{\mathcal{O}}}e^{-W_q/z}\omega_q&=\int_0^\infty\!\!\int_0^\infty e^{-(x_1+x_2+x_1x_2/q)/z}\Big(\frac{x_1x_2}{q}\Big)^{a}\frac{dx_1}{x_1}\frac{dx_2}{x_2}\\
&=\Gamma(a)\,z^{a}\int_0^\infty e^{-xy}\,y^{a-1}(1+y)^{-a}\,dy=\Gamma(a)^2z^aU(a,1,x),
\end{aligned}
\]
by \eqref{tricomi-int} with $b=1$. Dividing by $2\pi z$ and comparing with Lemma \ref{le:ZO} we get (b).

(c) The group $K_T(X)\cong K_T(\PP^1)$ is a free module over the representation ring $R(T)=\ZZ[e^{\pm\lambda}]$ with basis $\mathcal{O}_X$, $\mathcal{O}(-D_1)$, hence also with basis $\mathcal{O}_X$, $\mathcal{O}_L=\mathcal{O}_X-\mathcal{O}(-D_1)$. Both sides of \eqref{central-charge-mirror} are additive in $E$, and for $\mathcal{O}_X$ and $\mathcal{O}_L$ the statement is (b) and (a), with $\Gamma_{\mathcal{O}_X}=\Gamma_{\mathcal{O}}$ and $\Gamma_{\mathcal{O}_L}=\Gamma_L$ (note that the mirror map is trivial, $\tau(q)=0$). Tensoring $E$ by the character $e^{k\lambda}$ of $T$ multiplies $\operatorname{ch}_T(E)$ by $e^{k\lambda}$, hence, after applying $(2\pi\ii)^{\deg}$ and $z^\theta$, it multiplies $Z(E)(0,z)$ by $e^{2\pi\ii k\lambda/z}$; on the mirror side the same factor is obtained by changing the branch of $x_3^{\lambda/z}$ along $\Gamma_E$ by $\log x_3\mapsto\log x_3+2\pi\ii k$.
\qed

\begin{remark}
\label{re:general-tau}
Theorem \ref{th:main} extends to all $\tau=t^0\,1+t^1P$; if $\lambda$ is specialized to a number, these are all points of $H^*_T(X;\CC)$. By the string and divisor equations, $J(\tau,z)=e^{-(t^0+t^1P)/z}J(0,z)|_{q\mapsto qe^{t^1}}$. On the other hand, the factor $q^{-P}$ in $\Psi(E)$ becomes $q^{-P/z}$ after applying $z^\theta$ (see the proof of Lemma \ref{le:ZOL}), so $e^{-t^1P/z}q^{-P/z}=(qe^{t^1})^{-P/z}$. Hence
\[
Z(E)(t^0\,1+t^1P,z)=e^{-t^0/z}\,Z(E)(0,z)\big|_{q\mapsto qe^{t^1}} .
\]
Therefore, for $t^0\in\CC$ and $t^1\in\RR$, Theorem \ref{th:main} gives
\[
Z(E)(t^0\,1+t^1P,z)=\frac1{2\pi z}\int_{\Gamma_E}e^{-(W_Q+t^0)/z}\,\omega_Q,\qquad Q=qe^{t^1}>0,
\]
with the cycles $\Gamma_E\subset Y_Q$ of Theorem \ref{th:main}. Both sides are holomorphic in $t^1$, so the identity continues analytically in $t^1$, with the cycles deformed continuously. Let us now put $q=1$ and $\lambda=m$, and pull back via $(u,v)\mapsto(x_1,x_2,x_3)=(-u,-Qv,uv)$, i.e., \eqref{mirror-coords} with $t_1=Q$, $t_2=1$. Then $W_Q+t^0=(u-Q)(v-1)-Q-m\log u-m\log v+t^0$ is exactly the unfolding $\mathcal W$ of \eqref{unfolding} at $(t^0,t^1)$, and $\omega_Q=\zeta$. Thus every central charge is an oscillatory integral $\tfrac1{2\pi z}I_\Gamma(t,z)$ of the unfolding, over the whole Frobenius manifold of Proposition \ref{pr:QH}.
\end{remark}

\subsection{The lensing integral as a central charge}
\begin{corollary}
\label{co:FK}
Let ${\rm Re}(1/h)<0$, $m>0$, $z=-h$, and $\lambda=m-h$. Then the regularized Fresnel--Kirchhoff integral is a central charge:
\[
F_h(\by)=-\ii\,Z(\mathcal{O}_L)(q\cdot1,\,z)\Big|_{q=|\by|^2}.
\]
In particular, letting $1/h\to\ii w/2$ and $m=1$, the amplification factor \eqref{amplification} of a point lens is $F(\by)=-\ii\,Z(\mathcal{O}_L)(q\cdot1,z)$ with $q=|\by|^2$, $z=2\ii/w$, and $\lambda=1+z$.
\end{corollary}
\proof
We have ${\rm Re}(1/z)>0$ and ${\rm Re}(\lambda/z)=1-m\,{\rm Re}(1/h)>0$, so \eqref{ZF} holds. By the string equation, $Z(\mathcal{O}_L)(q\cdot1,z)=e^{-q/z}Z(\mathcal{O}_L)(0,z)=e^{q/h}Z(\mathcal{O}_L)(0,z)=\ii F_h(\by)$. Finally, for $1/h=\ii w/2$ we have $z=-h=2\ii/w$ and $\lambda=1-h=1+z$.
\qed

\appendix

\section{Null geodesics}
\label{app:null}
We would like to give an explicit parametrization of all null geodesics in the complexified Kruskal space time $M_{\rm Kr}$.  To begin with, note that
the solutions to the differential equation \eqref{eq:dot_r} can be written in terms of elliptic integrals. Indeed, let us divide \eqref{eq:dot_r} by $r_s^2$ and substitute
\begin{align*}
w:=\frac{r_s}{r},\quad \frac{1}{r_s} \frac{dr}{ds} = \frac{dw}{dz},
\end{align*}
where we changed the parametrization of the geodesic by $s=s(z)$ so that the second relation holds, that is, 
\[
dz= - w^2 ds.
\]
With these substitutions, the differential equation for $r$ takes the following form:
\begin{align}
\label{geo_radius}
\Big(\frac{dw}{dz}\Big)^2 = 
I w^3 - I w^2 + H w + (P^2-H).
\end{align}
Furthermore, since the null geodesics are singled out by the constraint $H=0$, the differential equations for the null geodesics, with respect to the parameter $z$, take the following form: 
\begin{align}
\label{null_geo_w}
\Big(\frac{dw}{dz}\Big)^2 = 
I w^3 - I w^2 + P^2,
\end{align}
\begin{align}
\label{null_geo_x}
\frac{\partial^2 x}{\partial z^2} + I x =0,
\end{align}
and 
\begin{align}
\label{null_geo_v}
\frac{dv}{v} = \frac{P dz + dw}{w^3-w^2}.
\end{align}
The solutions to the differential equations \eqref{null_geo_w}--\eqref{null_geo_v} depend on the value of the integrals $I$ and $P$. There are four cases: $I=0$, $P=0$, $27P^2-4I=0$, and $IP(27P^2-4I)\neq 0$. 

\subsection{Linear null geodesics}
Let us consider first the case when $I=0$. Recalling Lemma \ref{le:integrals} and Lemma \ref{le:momentum}, we get that $\dot{x}^2=0$ and 
\begin{align*}
\Big(P-\frac{\dot{r}}{r_s}\Big)\, 
\Big(P+\frac{\dot{r}}{r_s}\Big) =0.
\end{align*}
Recalling \eqref{geo_de}, since $A=B=0$, we get $\ddot{y}=0$. Since $y=xr/r_s$, using the above relation $\ddot{r}=0$ and $\dot{r}=\pm P r_s$, we get 
\[
r\ddot{x}+2\dot{x}\dot{r} = 0\quad 
\Rightarrow\quad
r^2 \dot{x} =\text{const}.
\]
Since $\dot{r}$ is also a constant, we must have 
\begin{align*}
r^2\frac{dx}{dr}=\text{const}\quad
\Rightarrow \quad
x= \frac{r_s}{r}\,\mathbf{e}_1 + \mathbf{e}_2,\quad \mathbf{e}_1,\mathbf{e}_2\in \CC^3, 
\end{align*}
where $\mathbf{e}_1$ and $\mathbf{e}_2$ are constant vectors. (We use boldface to distinguish them from the scalar constants $A$ and $B$ in \eqref{geo_de}.)
Since $\dot{x}^2=0$ and $x^2=r_s^2$, they should satisfy the following constraints: 
$\mathbf{e}_1^2=\mathbf{e}_1\cdot \mathbf{e}_2=0$ and $\mathbf{e}_2^2=r_s^2$. 
For $r$ we must have 
\[
r = c s + d,\quad c=\pm P\,r_s,
\]
where $d$ is some constant. We have 
\[
cs+d= r=r_s/w,\quad 
c ds = -r_s dw/w^2,\quad
dz=-w^2 ds=r_s dw/c\quad \Rightarrow\quad 
dw = \pm P dz.
\]
We get
\[
\frac{dv}{v} = \frac{n\, dw}{w^3-w^2},\quad n=0 \text{ or } 2.
\]
Since
\beq\label{int_w0}
\int \frac{dw}{w^3-w^2} = \frac{1}{w}+
\log \Big(1-\frac{1}{w}\Big) +\text{ const },
\eeq
we arrive at the following formulas for the null geodesics:
\begin{align}
\label{rat_geo}
x = \mathbf{e}_1 u  + \mathbf{e}_2,\qquad
w = u , \qquad
v = C \Big(1-\frac{1}{u}\Big)^n e^{n/u},
\end{align}
where $\mathbf{e}_1,\mathbf{e}_2\in \CC^3$ and $C\in \CC$ are constants such that 
$\mathbf{e}_1^2=\mathbf{e}_1\cdot \mathbf{e}_2=0$, $\mathbf{e}_2^2=r_s^2$ and $n=0$ or $2.$ Note that the $x$-component of the geodesic is the complex line $\mathbf{e}_2+\CC\,\mathbf{e}_1$, which lies on the quadric $Q:=\{x^2=r_s^2\}\subset \CC^3$ because $\mathbf{e}_1$ is isotropic and orthogonal to $\mathbf{e}_2$. More precisely, the intersection of $Q$ with its affine tangent plane $\mathbf{e}_2+T_{\mathbf{e}_2}Q$ at $\mathbf{e}_2\in Q$ consists of the two lines $\mathbf{e}_2+\CC\,\mathbf{e}$, where $\mathbf{e}$ runs over the two isotropic directions in $T_{\mathbf{e}_2}Q=\mathbf{e}_2^\perp$, and the $x$-component of the geodesic is one of them.  

The parameter $u$ in \eqref{rat_geo} takes values in $\CC^*$ when $n=0$ and in $\CC^*\setminus{\{1\}}$ when $n=2$. In the latter case $v$ has a zero at $u=1$. By definition, the Kruskal time $v\in \CC^*$ so we have to remove $u=1$. 

\subsection{Trigonometric null geodesics}
Suppose now that $I\neq 0$. Put 
\begin{align}
\label{alpha}
\alpha:= P^2/I.
\end{align}
Let us consider the case when the polynomial $w^3-w^2+\alpha$ has multiple zeros, that is, $\alpha=0$ or $\alpha=\tfrac{4}{27}$. 
The differential equation \eqref{null_geo_w} can be written in the following way:
\begin{align*}
d(\sqrt{I}z) = \pm
\frac{dw}{\sqrt{w^3-w^2+\alpha}}.
\end{align*}
We get 
\begin{align*}
\int \frac{dw}{\sqrt{w^3-w^2+\alpha}} = \pm 
(\sqrt{I} z + 2c),
\end{align*}
where $c$ is a scalar constant. If $\alpha=0$ or $\tfrac{4}{27}$, the LHS can be integrated in terms of trigonometric functions, that is, 
\[
\int \frac{dw}{\sqrt{w^3-w^2}} = 2\tan^{-1}\left(\sqrt{w-1}\right) + \text{ const }
\]
and 
\[
\int \frac{dw}{\sqrt{w^3-w^2+\frac{4}{27}}} = -2 \tanh^{-1}\left( \sqrt{w+\frac{1}{3}} \right) + 
\text{ const }.
\]
The integration constant can be absorbed into $c$. Therefore, after putting 
\beq\label{u-def}
u:=\frac{\sqrt{I} z}{2} +c,
\eeq
we get 
\[
w=
\begin{cases}
    1+ \tan^2(u) & \mbox{ if } \alpha=0, \\
    -\frac{1}{3} + \tanh^2(u) & \mbox{ if } \alpha=\frac{4}{27}.
\end{cases}
\]
The solutions of the differential equation \eqref{null_geo_x} can be written explicitly in terms of trigonometric functions
\[
x= \mathbf{e}_1\, \cos (2u) + \mathbf{e}_2\, \sin(2u)
\]
where  $\mathbf{e}_1,\mathbf{e}_2\in \CC^3$ must satisfy the constraints
$\mathbf{e}_1^2=\mathbf{e}_2^2=r_s^2$ and $\mathbf{e}_1\cdot \mathbf{e}_2=0$. In particular, the $x$-component of the geodesic must belong to the complex 2-dimensional subspace of $\CC^3$ spanned by $\mathbf{e}_1$ and $\mathbf{e}_2$. 

It remains only to integrate \eqref{null_geo_v}.
Note that $P=0$ for $\alpha=0$, so the equation becomes 
\[
\frac{dv}{v} = \frac{dw}{w^3-w^2}
\quad \Rightarrow\quad 
v=C \Big(1-\frac{1}{w}\Big) e^{1/w}, 
\]
where we used \eqref{int_w0} and $C$ is an integration constant. Recalling $w=1+\tan^2(u)$, we get 
\[
v= C \sin^2(u) e^{\cos^2(u)}. 
\]
The geodesics with $\alpha=0$ take the following form: 
\[
x=\mathbf{e}_1\, \cos (2u) + \mathbf{e}_2\, \sin(2u),\qquad
w=1+\tan^2(u),\qquad
v=C \sin^2(u) e^{\cos^2(u)},
\]
where the parameter $u$ must be such that $w$ and $v$ are well-defined and take values in $\CC^*$. In other words, 
\[
u\in \Big(\CC\setminus{\ZZ\pi/2} \Big)/\ZZ\pi = 
\CC/\ZZ\pi\setminus{\{[0],[\pi/2]\}},
\]
where we quotient the domain of $u$ (by $\ZZ\pi$) because the parametrization is $\pi$-periodic. Note that the domain for $u$ is a sphere with four punctures.  

Suppose now that $\alpha=\tfrac{4}{27}$. Note that 
\[
dw = \pm 2 \sqrt{w^3-w^2+\alpha}\, du,\qquad
Pdz = 2 \sqrt{\alpha}\, du.
\]
The equation \eqref{null_geo_v} takes the following form:
\[
\frac{dv}{v} = \frac{2(
\sqrt{\alpha} \pm \sqrt{w^3-w^2+\alpha} )\, du}{
w^3-w^2 } =
\frac{2du}{\pm\sqrt{w^3-w^2+\alpha} - \sqrt{\alpha}}.
\]
On the other hand, 
\[
\pm\sqrt{w^3-w^2+\alpha} = \frac{1}{2}\, 
\frac{dw}{du} = \frac{\sinh(u)}{\cosh^3(u)}.
\]
We get that 
\[
\frac{dv}{v} = \frac{4du}{f(u)-2\sqrt{\alpha}},
\qquad 
f(u):= \frac{2\sinh(u)}{\cosh^3(u)} = 
\partial_u \, \tanh^2(u).
\]
\begin{lemma}
\label{le:hyp-frac}
Let $u_1$ and $u_2$ be complex numbers such that $\tanh(u_1)=1/\sqrt{3}$ and $\tanh(u_2)=-2/\sqrt{3}$. Then 
\[
\frac{4}{f(u)-2\sqrt{\alpha}} = -  
\frac{1}{\sqrt{\alpha}}\, 
\frac{1}{\sinh^2(u-u_1)} -
2\,\frac{\cosh(u-u_1)}{\sinh(u-u_1)} +
2\, \frac{\cosh(u-u_2)}{\sinh(u-u_2)} - 
\frac{2}{\sqrt{\alpha}}.
\]
\end{lemma}
\proof
Let us compute the multiplicities of the zeros of $f(u)-2\sqrt{\alpha}$. Put $t=\tanh(u)$. Then 
\[
f(u)-2\sqrt{\alpha}=2(t-t^3 -\frac{2}{3\sqrt{3}} )=
-2(t-1/\sqrt{3})^2 (t+2/\sqrt{3}).
\]
Therefore, the zeros of $f(u)-2\sqrt{\alpha}$ are at the points $u=u_1+k\pi\ii$ and $u=u_2+k\pi\ii$ ($k\in \ZZ$) of multiplicities respectively $2$ and $1$. It is straightforward to check that the RHS of the identity that we want to prove has the same principal parts at these points as the LHS, so the difference of both sides is an entire function. Both sides are $\pi\ii$-periodic and inside the strip $0\leq \operatorname{Im}(u)\leq\pi$ both have a finite limit as $\operatorname{Re}(u)\to \pm \infty$. This implies that the difference is a bounded entire function, so by Liouville's theorem it is a constant. As $\operatorname{Re}(u)\to+\infty$ we have $f(u)\to 0$ and $\coth(u-u_i)\to 1$, so both sides tend to $-\tfrac{2}{\sqrt{\alpha}}$. Hence the constant is $0$. 
\qed

Using the decomposition in 
Lemma \ref{le:hyp-frac}, we get
\[
\int\frac{4du}{f(u)-2\sqrt{\alpha}} = 
\frac{1}{\sqrt{\alpha}}\coth(u-u_1) + 
2\log \frac{\sinh(u-u_2)}{\sinh(u-u_1)} -
\frac{2u}{\sqrt{\alpha}}  +
\text{ const }. 
\]
The geodesics for the case $\alpha=\tfrac{4}{27}$ take the following form:
\[
x=\mathbf{e}_1\cos(2u)+\mathbf{e}_2\sin(2u),\quad
w=-\frac{1}{3}+\tanh^2(u),\quad
v=C\, \left(
\frac{\sinh(u-u_2)}{\sinh(u-u_1)}\right)^{2}\,
e^{\frac{1}{\sqrt{\alpha}}(
-2u + \coth(u-u_1))
} .
\]
The domain for the parameter $u$ should be such that the poles and the zeroes of $w$ and $v$ are excluded, that is, 
\[
u\notin \{\tfrac{\pi\ii}{2}+k\pi\ii,\ \pm u_1+k\pi\ii,\ u_2+k\pi\ii\ |\ k\in \ZZ \}.
\]
Let us point out that 
\[
w=\frac{\sinh(u-u_1)\sinh(u+u_1)}{\cosh^2(u)\cosh^2(u_1)}\, .
\]

\subsection{Elliptic null geodesics}

Suppose now that $\alpha\neq 0$ and $\alpha\neq \tfrac{4}{27}.$
Since we have the freedom to shift the parameter $z$ of our geodesic, we may assume that $z=0$ corresponds to $w=0$. The solution of the differential equation \eqref{null_geo_w} can be obtained by inverting the elliptic integral 
\begin{align*}
z= -\int_{0}^w \frac{du}{\sqrt{Iu^3-Iu^2+P^2}}.
\end{align*}
In order to make the inversion formula compatible with the standard notation, let us rewrite the elliptic integral as
\begin{align}
\label{elliptic_integral}
c+\frac{\sqrt{I}z}{2} = \int_{w}^\infty
\frac{du}{\sqrt{4(u-e_1)(u-e_2)(u-e_3)}} = 
\int_{w-\tfrac{1}{3}}^\infty
\frac{dx}{\sqrt{4(x-\overline{e}_1)(x-\overline{e}_2)(x-\overline{e}_3)}},
\end{align}
where $e_i$ ($1\leq i\leq 3$) are the zeros of $u^3-u^2+\alpha=0$, $\overline{e}_i=e_i-\tfrac{1}{3}$, and  
\begin{align*}
c=\int_0^\infty 
\frac{du}{\sqrt{4(u-e_1)(u-e_2)(u-e_3)}} = 
\int_{-\tfrac{1}{3}}^\infty 
\frac{dx}{\sqrt{4(x-\overline{e}_1)(x-\overline{e}_2)(x-\overline{e}_3)} }.
\end{align*}
Note that 
\begin{align*}
4(x-\overline{e}_1)(x-\overline{e}_2)(x-\overline{e}_3)=
4 x^3 -g_2 x-g_3,
\end{align*}
where $g_2=\tfrac{4}{3}$ and $g_3=\tfrac{8}{27}-4\alpha$. As long as $\alpha\neq 0$ or $\tfrac{4}{27}$, the equation
\begin{align}
\label{elliptic_curve}
y^2= 4x^3-g_2x -g_3,\quad 
g_2:=\frac{4}{3}, \quad 
g_3:=\frac{8}{27}-4\alpha
\end{align}
defines an elliptic curve with one puncture at $x=\infty$. The integral \eqref{elliptic_integral} should be interpreted as an integral $\int_{w-\tfrac{1}{3}}^\infty \tfrac{dx}{y}$ on the elliptic curve \eqref{elliptic_curve}. For fixed $w$, the value of the integral depends on the choice of the integration path. However, if we fix $z$, then $w$ is uniquely determined by \eqref{elliptic_integral}, that is, 
\begin{align*}
w(z)= \frac{1}{3} + \wp(c+\tfrac{\sqrt{I}z}{2}),
\end{align*}
where $\wp(u)$ is the Weierstrass $\wp$-function of the elliptic curve \eqref{elliptic_curve} (see \cite{lang1999}, Chapter XIV)
\begin{align*}
\wp(u)=\frac{1}{u^2} + \sum_{(m_1,m_2)\neq (0,0)} \Big(
\frac{1}{(u-m_1\Omega_1-m_2\Omega_2)^2} - 
\frac{1}{(m_1\Omega_1+m_2\Omega_2)^2}
\Big),
\end{align*}
where $\Omega_1$ and $\Omega_2$ are complex numbers such that $\ZZ \Omega_1 + \ZZ \Omega_2$ is a rank 2 lattice in $\CC$. It is common to choose $\Omega_1$ and $\Omega_2$ such that $\tau:=\Omega_2/\Omega_1$ is in the upper half-plane: $\operatorname{Im}(\tau)>0$. 
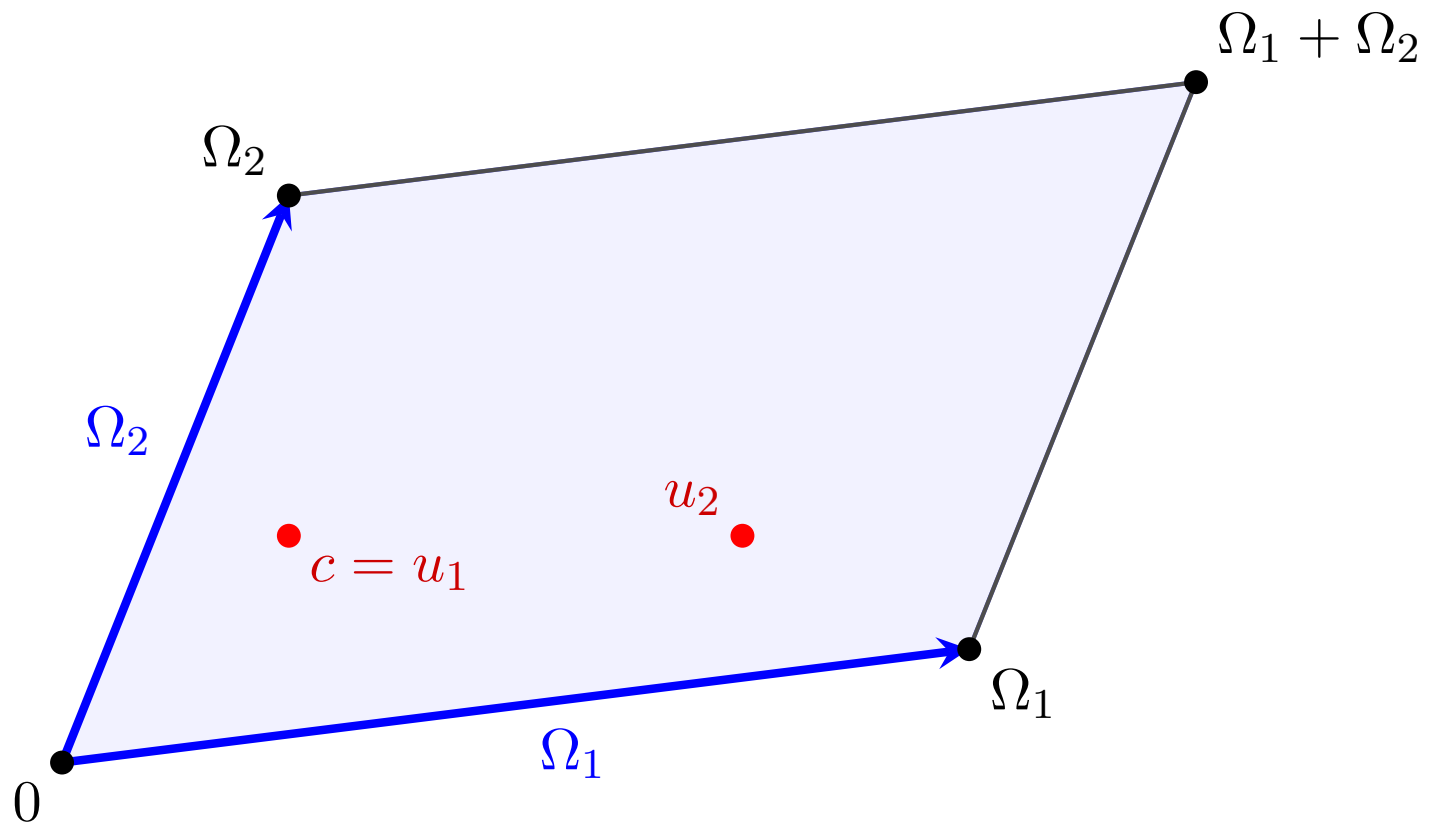
\begin{figure}[htbp]
    \centering
    \begin{tikzpicture}[>=stealth, scale=1.5]
        % Coordinates for the main lattice vertices
        \coordinate (O) at (0,0);
        \coordinate (W1) at (4,0.5);
        \coordinate (W2) at (1,2.5);
        \coordinate (W12) at (5,3); % W1 + W2

        % Midpoints for dividing lines
        \coordinate (M1) at (2,0.25);    % 0.5 * W1
        \coordinate (M2) at (0.5,1.25);  % 0.5 * W2
        \coordinate (M3) at (4.5,1.75);  % W1 + 0.5 * W2
        \coordinate (M4) at (3,2.75);    % W2 + 0.5 * W1

        % Fill the main fundamental domain
        \fill[blue!5, draw=blue!60, thick] (O) -- (W1) -- (W12) -- (W2) -- cycle;

        % Draw the fundamental periods as base vectors
        \draw[->, ultra thick, blue] (O) -- (W1) node[midway, below right] {$\Omega_1$};
        \draw[->, ultra thick, blue] (O) -- (W2) node[midway, above left] {$\Omega_2$};

        % Draw remaining outer boundaries
        \draw[thick, black!70] (W1) -- (W12);
        \draw[thick, black!70] (W2) -- (W12);

        % Add point 'c' in the interior of the piece containing 0
        \coordinate (C) at (1,1);
        \fill[red] (C) circle (1.5pt) node[below right, red!80!black] {$c=u_1$};

        % Add point 'u_2 = \Omega_1 + \Omega_2 - 2c', i.e. u_2 = -2u_1 mod the lattice
        \coordinate (U2) at (3,1);
        \fill[red] (U2) circle (1.5pt) node[above left, red!80!black] {$u_2$};

        % Label the primary vertices
        \fill[black] (O) circle (1.5pt) node[below left] {$0$};
        \fill[black] (W1) circle (1.5pt) node[below right] {$\Omega_1$};
        \fill[black] (W2) circle (1.5pt) node[above left] {$\Omega_2$};
        \fill[black] (W12) circle (1.5pt) node[above right] {$\Omega_1 + \Omega_2$};
    \end{tikzpicture}
    \caption{The fundamental parallelogram, showing the points $u_1$ and $u_2\equiv -2u_1$. }
    \label{fig:fundamental_domain}
\end{figure}
There is an ambiguity in the definition of the constant $c$ due to the choice of the integration path. Since $\wp(c)=-\tfrac{1}{3}$, we can remove the ambiguity by requiring that $\wp'(c)=2\sqrt{\alpha}$. 
The formula for $v(z)$ is a little bit more involved but still it can be expressed in terms of the standard elliptic functions 
\begin{align*}
\zeta(u):=
\frac{1}{u} + \sum_{(m_1,m_2)\neq (0,0)} \Big(
\frac{1}{u-m_1\Omega_1-m_2\Omega_2} + 
\frac{1}{m_1\Omega_1+m_2\Omega_2} + 
\frac{u}{(m_1\Omega_1+m_2\Omega_2)^2}
\Big)
\end{align*}
and 
\begin{align*}
\sigma(u):= u\, \prod_{(m_1,m_2)\neq (0,0)} \Big(
1-\frac{u}{m_1\Omega_1+m_2\Omega_2}\Big)
\exp\Big(
\frac{u}{m_1\Omega_1+m_2\Omega_2}+
\frac{1}{2}
\frac{u^2}{(m_1\Omega_1+m_2\Omega_2)^2}
\Big)
\end{align*}
We have $\wp(u)=-\zeta'(u)$, $\zeta(u)=\tfrac{\sigma'(u)}{\sigma(u)}$, and 
\begin{align*}
\frac{dv}{v} = \frac{4du}{\wp'(u)-2\sqrt{\alpha}},
\end{align*}
where $u:=c+\tfrac{\sqrt{I}z}{2}$. The poles of the RHS are exactly at the points where $\wp(u)=\tfrac{-1}{3}$ or $\wp(u)=\tfrac{2}{3}$. Since the order of the poles is at most respectively $2$ or $1$ and the RHS is doubly periodic, we get that it can be expressed as a linear combination of $\wp(u-u_1)$, $\zeta(u-u_1)$, and $\zeta(u-u_2)$ where $u_1$ and $u_2$ are such that 
\[
\wp(u_1)= -\tfrac{1}{3},\qquad 
\wp'(u_1)= 2\sqrt{\alpha},\qquad
\wp(u_2)= \tfrac{2}{3},\qquad 
\wp'(u_2)= 2\sqrt{\alpha}\ .
\]
Note that $\wp''(u_1)=6\wp(u_1)^2-\tfrac{g_2}{2}=0$, so $u_1$ is a double zero and $u_2$ a simple zero of the elliptic function $\wp'(u)-2\sqrt{\alpha}$, whose only pole is a triple pole at $u=0$. Since the zeros of an elliptic function add up to its poles modulo the lattice, we get $u_2\equiv -2u_1$.
By comparing coefficients in the Laurent series expansions we can easily prove that 
\begin{align*}
\frac{4}{\wp'(u)-2\sqrt{\alpha}} = 
-\frac{1}{\sqrt{\alpha}} \wp(u-u_1)-2\zeta(u-u_1)+2\zeta(u-u_2) + \gamma,
\end{align*}
where the constant $\gamma$ is found by letting $u\to 0$: the LHS tends to $0$, and since $\zeta$ is odd and $\wp(u_1)=-\tfrac13$, we get
\begin{align*}
\gamma = 2\zeta(u_2)-2\zeta(u_1)-\frac{1}{3\sqrt{\alpha}}.
\end{align*}
If we choose the representative $u_2=-2u_1$, then the duplication formula $\zeta(2u)=2\zeta(u)+\tfrac{\wp''(u)}{2\wp'(u)}$ and $\wp''(u_1)=0$ give $\zeta(u_2)=-2\zeta(u_1)$, that is, $\gamma=-6\zeta(u_1)-\tfrac{1}{3\sqrt{\alpha}}$. We get the following formula: 
\begin{align*}
v= C\, 
\left(\frac{
\sigma(u-u_2)}{
\sigma(u-u_1)}\right)^2\, 
\exp\Big(
\gamma u + 
\frac{1}{\sqrt{\alpha}} \zeta(u-u_1)
\Big)\, ,
\end{align*}
where $C$ is some integration constant and $u=\tfrac{\sqrt{I}z}{2}+c$. 
The geodesics in the Kruskal spacetime can be parametrized as follows:
\begin{align*}
    x & =\mathbf{e}_1 \cos(2u) + \mathbf{e}_2\sin(2u),\\
    w & = \frac{1}{3}+\wp(u),\\
    v & = C\, 
\left(\frac{
\sigma(u-u_2)}{
\sigma(u-u_1)} \right)^2 \, 
e^{ \gamma u + 
\tfrac{1}{\sqrt{\alpha}} \zeta(u-u_1)}\, .
\end{align*}
Note that we have a product formula for $w$ (see \cite{lang1999}, Chapter XIV, Theorem 4.2)
\begin{align*}
w=
    \wp(u)-\wp(u_1) = -
    \frac{\sigma(u+u_1)\sigma(u-u_1)}{\sigma^2(u)\sigma^2(u_1)}\, .
\end{align*}

\section{The symplectic structure of the space of light rays}
\label{app:symplectic}
In this appendix we prove the statements of the paragraph {\em The
  lens map as a Lagrangian map} in Section \ref{sec:lens-eq}. We use
the coordinates $(\sigma,y)$ on $M=M^+_{\rm Kr}$, where $\sigma=\log
v$, $y\in\RR^3\setminus\{0\}$, $r=|y|$, and $\hat y=y/r$, and the
coordinates $(\sigma,y,p_\sigma,p_y)$ on $T^*M$. The Liouville form is
$\Theta=p_\sigma\,d\sigma+p_y\cdot dy$ and the symplectic form is
$\omega=d\Theta$. On 
\[
TS^2=\{(q,f)\in\RR^3\times\RR^3\ |\ |q|=1,\ q\cdot f=0\}
\]
we use the Liouville form $\Theta_{TS^2}=f\cdot dq$ and
$\omega_{TS^2}=d\Theta_{TS^2}$, i.e., the canonical symplectic form of
$T^*S^2$ under the identification $TS^2\cong T^*S^2$ given by the
round metric.

\paragraph{Hamiltonian formulation.}
We use the Lagrangian $L=\tfrac12 g_{\rm Kr}(\dot x,\dot x)$ in the
coordinates $(\sigma,y)$, i.e.,
\[
  L=\tfrac12\Big(r_s^2(1-\tfrac{r_s}r)\,\dot\sigma^2-
  2r_s\,\dot\sigma\,\dot r+ \dot r^2-|\dot y|^2\Big).
\]
Note that $L$ differs by  the factor
$\tfrac12$ from the Lagrangian $\mathcal L$ in 
Section \ref{sec:geodesics} and by the absence of the Lagrange
multiplier term. Nevertheless, the Euler-Lagrange equations
corresponding to $L$ and $\mathcal L$ are equivalent, so we may use $L$
instead of $\mathcal L$.  Recall that the Euler-Lagrange equations are
transformed into the Hamiltonian equations via the \emph{Legendre transform}:
$p_\sigma=\partial L/\partial\dot\sigma=v\,\partial L/\partial\dot v$
and $p_y=\partial L/\partial\dot y$, and the corresponding Hamiltonian
$\mathcal{H}=\dot \sigma p_\sigma  + \dot y \cdot p_y -L =L$ where for the last
equality we used that $L$ is quadratic in the velocities. Recalling
the above formula for $L$, we get
\begin{align}
\label{legendre}
p_\sigma=r_s^2\Big(1-\frac{r_s}r\Big)\dot\sigma-r_s\dot r=r_s^2P,\qquad p_y=-\dot y+(\dot r-r_s\dot\sigma)\,\hat y,
\end{align}
where $P$ is the integral of motion of Lemma
\ref{le:integrals}. Expressing $\dot \sigma$ and $\dot y$ in terms of
$p_\sigma$ and $p_y$ we get
\[
\dot\sigma=-\frac{p_r}{r_s},\qquad
\dot y=-p_y+\Big(\frac{r_s}{r}\,p_r-\frac{p_\sigma}{r_s}\Big)\hat y,\qquad
\dot r=\frac{y\cdot\dot y}{r}=-\Big(1-\frac{r_s}{r}\Big)p_r-\frac{p_\sigma}{r_s}.
\]
Therefore, the Lagrangian $L$ is identified via the Legendre transform
with the following Hamiltonian:
\begin{align}
\label{hamiltonian}
\mathcal{H}=-\frac12 |p_y|^2-\frac{1}{r_s}\,p_\sigma\,p_r+\frac{r_s}{2r}\,p_r^2,\qquad p_r:=\hat y\cdot p_y .
\end{align}
Recall that a vector field $X$ is said to be Hamiltonian with
Hamiltonian $f$ if $\iota_X\omega =-df$. The Hamiltonian vector field
corresponding to $\mathcal H$ is
\[
X_{\mathcal H}=-\frac{p_r}{r_s}\,\partial_\sigma+\big(-p_y+c\,\hat y\big)\cdot\partial_y
+\Big(-\frac{c}{r}\,p_\perp+\frac{r_s\,p_r^2}{2r^2}\,\hat y\Big)\cdot\partial_{p_y},
\qquad c=\frac{r_s}{r}\,p_r-\frac{p_\sigma}{r_s},\quad p_\perp=p_y-p_r\hat y .
\]
\paragraph{The reduced space.} Fix $P_0>0$ and put $\widetilde
N=\{\mathcal{H}=0,\ p_\sigma=r_s^2P_0\}$. Let $\widetilde N_{\rm scat}\subset\widetilde N$ be the set of points whose geodesic is scattering. Put $b=|L|/(r_sP_0)$, where $L=y\times\dot y$. We claim that
\[
\widetilde N_{\rm scat}=\widetilde N\cap\big\{|L|>b_c\,r_sP_0,\ r>\tfrac32r_s\big\}.
\]
Indeed, if $b>b_c$, then $\{r>0\ |\
b^2\varphi(r)\leq1\}=(0,r_1]\cup[r_0,\infty)$ with $r_1<\tfrac32
r_s<r_0$ (see the proof of Lemma \ref{le:radial}). Since $\dot
r^2=r_s^2P_0^2(1-b^2\varphi(r))\geq0$ by Lemma \ref{le:central}, a
null geodesic with $r>\tfrac32r_s$ at one point satisfies $r\geq r_0$
everywhere. Then $\ddot r>0$ by \eqref{eq:ddot_r}, and the argument in
the proof of Lemma \ref{le:radial}(b) shows that $r\to\infty$ at both
ends. The converse is Lemma \ref{le:radial}(a). This completes the
proof of our claim. In particular, $\widetilde N_{\rm scat}$ is open
in $\widetilde N$. 

Since $\mathcal{H}$ does not
depend on $\sigma$, we have $\{\mathcal{H},p_\sigma\}=-\tfrac{\partial
  \mathcal H}{\partial \sigma}=0$. We claim that $\widetilde N_{\rm
  scat}$ is a codimension 2 smooth submanifold of $T^*M$. Indeed,
according to the implicit function theorem, we have to
check that $d\mathcal H$ and $dp_\sigma$ are linearly independent at
every point of $\widetilde N_{\rm scat}$ or equivalently that the
corresponding Hamiltonian vector fields $X_{\mathcal H}$ and
$X_{p_\sigma}=\partial_\sigma$ are linearly independent. On the other
hand, the $y$-component of
$X_{\mathcal{H}}$ is $-p_y+c \hat y = \dot y$ and 
along a scattering geodesic $|\dot y|^2=E+2B/r^3>0$. By comparing the
$y$-components of $X_{\mathcal{H}}$ and $\partial_\sigma$ we conclude
that they are linearly independent on $\widetilde N_{\rm scat}$ as
claimed. The Hamiltonian vector fields $X_{\mathcal H}$ and
$X_{p_\sigma}$ are tangent to $\widetilde N_{\rm scat}$ and since
$[X_{\mathcal H} , X_{p_\sigma} ]=0$,  we get that the two vector
fields define a foliation on $\widetilde N_{\rm scat}$ whose leaves
are the orbits of the $\RR^2$-action generated by the $X_{\mathcal
  H}$-flow (i.e., the geodesic flow) and the $X_{p_\sigma}$-flow
(i.e., the time translation flow). 

Regard $\dot r=\hat y\cdot\partial\mathcal{H}/\partial p_y$ as a
function on $T^*M$ and put $\Sigma=\widetilde N_{\rm
  scat}\cap\{\sigma=0,\ \dot r=0\}$. Every orbit meets $\Sigma$
exactly once, because the point of closest approach is unique by Lemma
\ref{le:radial}(a), and the time translations normalize
$\sigma$. Moreover, $\Sigma$ is transversal to the orbits, because
$d\sigma(\partial_\sigma)=1$, $d\dot r(\partial_\sigma)=0$, and $d\dot
r(X_{\mathcal{H}})=\{\mathcal H, \dot r\}=\ddot r>0$. Hence the space
of orbits is a smooth $4$-manifold, identified with $\Sigma$, and it
carries the reduced symplectic form $\omega_{\mathcal S}$,
characterized by $\varpi^*\omega_{\mathcal S}=\omega|_{\widetilde
  N_{\rm scat}}$, where $\varpi:\widetilde N_{\rm scat}\to \Sigma=
\mathcal S$ is the quotient map. Since $P=P_0$ fixes the affine parametrization up to translations, the space of orbits is the set $\mathcal{S}$ of Theorem \ref{th:scattering}.

\begin{proposition}
\label{pr:symplecto}
The map $\Phi:\mathcal{S}\to\mathcal{U}:=\{(q,f)\in TS^2\ |\ |f|>b_c\}$ of Theorem \ref{th:scattering} is a diffeomorphism and 
\[
\Phi^*\omega_{TS^2}=\frac{1}{r_sP_0}\,\omega_{\mathcal S}.
\]
The same holds for the map $\Phi_-$ that assigns to a light ray its incoming asymptote, oriented by $q_-$. In particular, the scattering map $\Phi\circ\Phi_-^{-1}$ preserves $\omega_{TS^2}$.
\end{proposition}
\proof
{\em Reduction to $r_sP_0=1$.} The dilation $(\sigma,y,p_\sigma,p_y)\mapsto(\sigma,y,cp_\sigma,cp_y)$, $c>0$, maps $\widetilde N_{\rm scat}$ at $P_0$ onto $\widetilde N_{\rm scat}$ at $cP_0$, multiplies $\omega$ by $c$, and maps orbits onto orbits, because $\mathcal H$ is homogeneous of degree $2$ in $p$; it does not change the geodesics as curves, so it commutes with $\Phi$. Hence we may assume $r_sP_0=1$, i.e., $|q_+|=1$.

Let $\Psi=\Phi^{-1}:\mathcal U\to \mathcal S$ be the inverse map. Let
us first prove that $\Psi$ is smooth. 
By Lemma \ref{le:asymptote}(b), Lemma \ref{le:radial}(b), and the smooth dependence of solutions of ordinary differential equations on initial conditions, the solution $y(s;q,f)$ of $\ddot y=-3By/|y|^5$, $B=\tfrac{r_s}2|f|^2$, with $y-f-sq\to0$ as $s\to\infty$, is defined for all $s\in\RR$ and depends smoothly on $(s,q,f)\in\RR\times\mathcal U$. Hence the map $j:\RR\times\mathcal U\to\widetilde N_{\rm scat}$,
\[
j(s,q,f)=\Big(\sigma=0,\ y=y(s;q,f),\ p_\sigma=r_s,\ p_y=-\dot y-\frac{1+r_s\dot r/r}{1-r_s/r}\,\hat y\Big),
\]
is smooth, where $p_y$ is given by \eqref{legendre} with $P=1/r_s$. Since $j(0,q,f)$ lies on the orbit representing $\Psi(q,f)$, we have $\Psi=\varpi\circ j(0,\cdot)$, which is smooth because $\varpi$ is. 

We have to prove that $\Psi^*\omega_{\mathcal S}=r_sP_0\,
\omega_{TS^2}$. Since $r_sP_0=1$, this means $\Psi^*\omega_{\mathcal S}=\omega_{TS^2}$. The idea of the proof is the following. Both
$\mathcal S$ and $\mathcal U$ carry a natural 
$\operatorname{SO}(3)$-action such that $\Psi$ is
$\operatorname{SO}(3)$-equivariant map. Recall that if a Lie group $G$
acts on a manifold $N$, then every element $\xi\in
\operatorname{Lie}(G)$ determines a vector field $\xi_N$ on $N$
defined by $\xi_N(x)=\tfrac{d}{d\epsilon} \exp(\epsilon \xi)
x|_{\epsilon=0}\in T_xN$.
We refer to $\xi_N$ as the \emph{infinitesimal generator} of the
action of $\xi$ on $N$. The key idea of the proof is that both
symplectic forms are uniquely determined by the contractions with the
infinitesimal generators: $\iota_{\xi_{\mathcal S}}\omega_{\mathcal
  S}$ and $\iota_{\xi_{\mathcal U}}\omega_{TS^2}$. Therefore,
the main difficulty in the proof is to check
that $\iota_{\xi_{\mathcal U}}\omega_{TS^2}=
\Psi^*\iota_{\xi_{\mathcal S}}\omega_{\mathcal S}$ for all $\xi \in \mathfrak{so}(3)$. 
 
{\em $\operatorname{SO}(3)$-action on $\mathcal S$.} The group $SO(3)$ acts on $T^*M$ by the cotangent lifts
$(\sigma,y,p_\sigma,p_y)\mapsto(\sigma,Ry,p_\sigma,Rp_y)$ of the isometries $y\mapsto Ry$. 
For $\xi\in\RR^3\cong\mathfrak{so}(3)$, we have
\[
\xi_{T^*M}=\frac{d}{d\epsilon}\Big|_{\epsilon=0}\big(\sigma,\ e^{\epsilon\,\xi\times}y,\ p_\sigma,\ e^{\epsilon\,\xi\times}p_y\big)=(\xi\times y)\cdot\partial_y+(\xi\times p_y)\cdot\partial_{p_y}
\]
where $\xi\times$ denotes the linear map $v\mapsto\xi\times v$. 
Since the Liouville form $\Theta$ is $\operatorname{SO}(3)$-invariant,
its Lie derivative along $\xi_{T^*M}$ vanishes, that is,
\[
\iota_{\xi_{T^*M}}\omega=-d\big(\Theta(\xi_{T^*M})\big)=-d\big(p_y\cdot(\xi\times y)\big)=-d\big(\xi\cdot(y\times p_y)\big).
\]
The $\operatorname{SO}(3)$-action descends to the quotient $\mathcal S$
because it preserves $\widetilde N_{\rm scat}$ (the functions $\mathcal{H}$ and $p_\sigma$ are
$\operatorname{SO}(3)$-invariant, and rotations map scattering geodesics to scattering geodesics) and commutes with the $\RR^2$-action. Note that the reduced symplectic form
$\omega_{\mathcal  S}$ is $\operatorname{SO}(3)$-invariant. Moreover,  
the function $\mu(\sigma,y,p_\sigma,p_y):=y\times p_y$ Poisson
commutes with $\mathcal{H}$ and $p_\sigma$, so it descends to a
function $\mu_{\mathcal S}$ on $\mathcal S$. Therefore,
$\iota_{\xi_{\mathcal S}}\omega_{\mathcal S}=-d(\xi\cdot\mu_{\mathcal
  S})$.

{\em $\operatorname{SO}(3)$-action on $\mathcal U$.}
The group $SO(3)$ acts on $TS^2$ by $(q,f)\mapsto(Rq,Rf)$, preserving
the Liouville form $\Theta_{TS^2}$. Since the infinitesimal generator
is  $\xi_{\mathcal U}=(\xi\times q,\xi\times f)$, we have
\begin{align}
\label{mu-T}
\iota_{\xi_{\mathcal U}}\omega_{TS^2}=-d\big(f\cdot(\xi\times q)\big)=-d\big(\xi\cdot(q\times f)\big).
\end{align}
By \eqref{legendre}, $y\times p_y=-y\times\dot y=-L$, and by Lemma \ref{le:asymptote}(a), $L=\xi_+\times q_+=f\times q$ for the ray $\Psi(q,f)$. Hence
\begin{align}
  \label{mu-S}
  \Psi^*\mu_{\mathcal S}(q,f)=
\mu_{\mathcal S}\circ \Psi(q,f)= y\times p_y = q\times f.
\end{align}

{\em Conclusion.} Let $\omega'=\Psi^*\omega_{\mathcal S}$. By equivariance, \eqref{mu-S}, and \eqref{mu-T},
\[
\iota_{\xi_{\mathcal U}}\omega'=\Psi^*\big(\iota_{\xi_{\mathcal S}}\omega_{\mathcal S}\big)=-d\big(\xi\cdot\mu_{\mathcal S}\circ\Psi\big)=-d\big(\xi\cdot(q\times f)\big)=\iota_{\xi_{\mathcal U}}\omega_{TS^2}
\]
for all $\xi\in\RR^3$. The action of $SO(3)$ on $\mathcal U$ is free, because a rotation that fixes $q$ and $f\neq0$ with $q\perp f$ is the identity. Hence at every point $x\in\mathcal U$ the infinitesimal generators span a subspace $W_x$ of codimension $1$ in $T_x\mathcal U$. Writing $T_x\mathcal U=W_x\oplus\RR v$, we have $\Lambda^2T_x\mathcal U=\Lambda^2W_x\oplus(W_x\wedge v)$, so a $2$-form at $x$ is determined by its contractions with the vectors of $W_x$. Therefore $\omega'=\omega_{TS^2}$. Since $\omega_{TS^2}$ is non-degenerate, $d\Psi$ is injective, so $\Psi$ is a local diffeomorphism between $4$-manifolds. It is bijective by Theorem \ref{th:scattering}, hence a diffeomorphism, and $\Phi^*\omega_{TS^2}=\omega_{\mathcal S}$.

{\em The incoming asymptote.} By Lemma \ref{le:symmetry}, the analogue of Lemma \ref{le:asymptote}(a) holds as $s\to-\infty$, so $L=\xi_-\times q_-=f_-\times q_-$, where $(q_-,f_-)=\Phi_-(\gamma)$. Hence $\mu_{\mathcal S}\circ\Phi_-^{-1}(q,f)=q\times f$, and the argument above applies verbatim.
\qed

\paragraph{Light rays crossing the planes parallel to the lens plane.} Let us place a lens configuration as in Section \ref{sec:lens-map}: the lens is at the origin, $e_1$ is the unit vector along the optical axis pointing from the observer to the lens, $O=-D_Le_1$, and for $c\in\RR$ let $\Pi_c=\{y\ |\ y\cdot e_1=c\}$, so that the source plane is $\Pi=\Pi_{D_{LS}}$. We identify $\Pi_c$ with $\RR^2$ via the coordinates $(y_2,y_3)$, and $T^*\Pi_c$ with $\RR^2\times\RR^2$. Let
\[
\mathcal{S}_\Pi=\{\gamma\in\mathcal{S}\ |\ b>b_1,\ q_+\cdot e_1<0,\ q_-\cdot e_1<0\},
\]
where $b$ is the impact parameter and $b_1$ is defined in Lemma \ref{le:deflection}. These are the light rays that travel from the side of the source to the side of the observer without winding around the lens.

\begin{proposition}
\label{pr:source-plane}
The set $\mathcal{S}_\Pi$ is open in $\mathcal{S}$. Along every $\gamma\in\mathcal S_\Pi$ the function $y_1(s)=y(s)\cdot e_1$ is strictly decreasing and $y_1(s)\to\mp\infty$ as $s\to\pm\infty$; in particular, $\gamma$ crosses every plane $\Pi_c$ exactly once and transversally. For every $c\in\RR$, the map
\[
j_c:\mathcal S_\Pi\to T^*\Pi_c,\qquad \gamma\mapsto\big((y_2,y_3),(p_{y_2},p_{y_3})\big)\ \text{at the point where $\gamma$ crosses $\Pi_c$},
\]
is a symplectic embedding onto an open subset, i.e., $j_c^*\big(dp_{y_2}\wedge dy_2+dp_{y_3}\wedge dy_3\big)=\omega_{\mathcal S}$. Under $j_c$, the map that assigns to a light ray its crossing point with $\Pi_c$ becomes the cotangent projection $T^*\Pi_c\to\Pi_c$, so it is a Lagrangian fibration.
\end{proposition}
\proof
Let $\gamma\in\mathcal S$ and $\Phi(\gamma)=(q,f)$, so that
$q_+=|q_+|\,q$, $b=|f|$, and $L=\xi_+\times q_+=|q_+|\,f\times q$. The
motion takes place in the plane spanned by $q$ and $\hat f=f/|f|$. As
in the proof of Proposition \ref{pr:asymptotic-error}, $\dot
y\times\ddot y=3B\,L/|y|^5$, so the direction of $\dot y$ rotates
strictly monotonically in the positive sense around $\hat L=\hat
f\times q$, from the direction of $q_-$ to that of $q_+$, through the
angle $\Delta(b)$. Since $\hat L\times q=-\hat f$, the rotation by the angle $t$ around $\hat L$ maps $q$ to $\cos t\,q-\sin t\,\hat f$, and $q_+/|q_+|=q$ is obtained from $q_-/|q_-|$ by the rotation by $\Delta(b)$. Therefore,
\[
q_-=|q_-|\,\cos\Delta(|f|)\,q+|q_-|\, \sin\Delta(|f|)\,\hat f.
\]
Hence $\mathcal S_\Pi=\Phi^{-1}(\mathcal U_\Pi)$, where
\[
\mathcal U_\Pi=\Big\{(q,f)\in\mathcal U\ \Big|\ |f|>b_1,\ q\cdot
e_1<0,\ \Big(\cos\Delta(|f|)\,q+\sin\Delta(|f|)\,\hat f \Big)\cdot e_1<0\Big\}.
\]
Since $\Delta$ is continuous on $(b_c,\infty)$, the set $\mathcal U_\Pi$ is open, and since $\Phi$ is a homeomorphism by Proposition \ref{pr:symplecto}, so is $\mathcal S_\Pi$.

Let $\gamma\in\mathcal S_\Pi$. Put $(q,f)=\Phi(\gamma)$ and
$u(\alpha)=\cos\alpha\,q-\sin\alpha\,\hat f$ for $\alpha\in\RR$ where
$\hat f=f/|f|$. Note that $u(\alpha)$ is the rotation of $q$ by the angle $\alpha$ around $\hat L$, $u(0)=q_+/|q_+|$, and $u(-\Delta)=q_-/|q_-|$, where $\Delta=\Delta(b)$. By the first paragraph, $\dot y(s)=|\dot y(s)|\,u(\alpha(s))$, where $\alpha$ is continuous and strictly increasing from $-\Delta$ to $0$. Since $0<\Delta<\pi$ by Lemma \ref{le:deflection}, for $\alpha\in[-\Delta,0]$ we have
\[
u(\alpha)=\frac{\sin(-\alpha)}{\sin\Delta}\,u(-\Delta)+\frac{\sin(\alpha+\Delta)}{\sin\Delta}\,u(0),
\]
with non-negative coefficients that do not vanish simultaneously. Since $q_\pm\cdot e_1<0$, we get $\dot y(s)\cdot e_1<0$ for all $s$. Finally, since $y(s)-sq_\pm$ is bounded as $s\to\pm\infty$, we get $y_1(s)\to\mp\infty$.

Let $\widetilde N_\Pi=\varpi^{-1}(\mathcal{S}_\Pi)$ and $\Sigma_c=\widetilde N_\Pi\cap\{\sigma=0,\ y_1=c\}$. Every orbit in $\widetilde N_\Pi$ meets $\Sigma_c$ exactly once, and $\Sigma_c$ is transversal to the orbits, because $d\sigma(\partial_\sigma)=1$, $dy_1(\partial_\sigma)=0$, and $dy_1(X_{\mathcal{H}})=\dot y_1\neq0$. Hence $\varpi|_{\Sigma_c}:\Sigma_c\to\mathcal{S}_\Pi$ is a diffeomorphism and $(\varpi|_{\Sigma_c})^*\omega_{\mathcal S}=\omega|_{\Sigma_c}$. Since $d\sigma$, $dp_\sigma$, and $dy_1$ vanish on $\Sigma_c$, we get $\omega|_{\Sigma_c}=dp_{y_2}\wedge dy_2+dp_{y_3}\wedge dy_3$. This shows that $j_c$ is symplectic, hence a local diffeomorphism. It is injective: a point of $\Sigma_c$ is determined by $(y_2,y_3,p_{y_2},p_{y_3})$, because $p_{y_1}$ is a root of the quadratic equation $\mathcal{H}=0$, whose leading coefficient $-\tfrac12\big(1-\tfrac{r_s}{r}\hat y_1^2\big)$ is negative since $r>r_s$, and the condition $\dot y_1=\partial\mathcal{H}/\partial p_{y_1}<0$ selects the larger root. The last statement is clear.
\qed

\begin{corollary}
\label{co:lagrangian}
Let $\Lambda_O\subset\mathcal S_\Pi$ be the set of light rays in $\mathcal{S}_\Pi$ passing through the observer $O$, and let $\pi:\mathcal{S}_\Pi\to\Pi$ assign to a light ray its crossing point with the source plane $\Pi$. Then:
\begin{enumerate}
\item[(a)] $\Lambda_O$ is a Lagrangian submanifold of $\mathcal S_\Pi$.
\item[(b)] The map which assigns to $\gamma\in\Lambda_O$ the telescope image $\theta$ of the direction from which $\gamma$ arrives at $O$ is a diffeomorphism of $\Lambda_O$ onto an open subset of the telescope plane.
\item[(c)] Under the identification of $\Lambda_O$ with an open subset of the telescope plane given by (b), and the identification of $\Pi$ with the telescope plane given by $y'\mapsto y'/D_S$, the true lens map is the Lagrangian map $\pi|_{\Lambda_O}:\Lambda_O\to\Pi$.
\end{enumerate}
\end{corollary}
\proof
(a)
Let us consider the symplectic embedding $j_{-D_L}: \mathcal S_\Pi\to
T^*\Pi_{-D_L}$. Since $O\in\Pi_{-D_L}$, the image of $\Lambda_O$ is the intersection of the fiber $T^*_O\Pi_{-D_L}$ with the open set $j_{-D_L}(\mathcal{S}_\Pi)$. This is an open subset of a cotangent fiber, hence a Lagrangian submanifold.

(b) For $\gamma\in\Lambda_O$ we have $j_{-D_L}(\gamma)=(0,p')\in T^*_O\Pi_{-D_L}$, where $p'=(p_{y_2},p_{y_3})$ is evaluated at the point of $\Sigma_{-D_L}$ representing $\gamma$. 
At $O$ we have $\hat y=-e_1$, so by \eqref{legendre} the fiber coordinates of a ray in $\Lambda_O$ are $(p_{y_2},p_{y_3})=-(\dot y_2,\dot y_3)=:-\dot y'$. By Lemma \ref{le:central}, the null condition reads $|\dot y|^2=r_s^2P_0^2+r_s|L|^2/r^3$. At $O=-D_Le_1$ we have $r=D_L$ and $L=-D_L\,e_1\times\dot y$, so $|L|=D_L|\dot y'|$, hence $|\dot y|^2=r_s^2P_0^2+r_s|\dot y'|^2/D_L$ and, since $\dot y_1<0$,
\[
\dot y_1=-\big(r_s^2P_0^2-(1-r_s/D_L)|\dot y'|^2\big)^{1/2}.
\]
The ray arrives from the direction $-\dot y$, so $\theta=\dot y'/\dot y_1$. The map $\dot y'\mapsto\theta$ is a diffeomorphism of the disk $(1-r_s/D_L)|\dot y'|^2<r_s^2P_0^2$ onto $\RR^2$, with inverse $\theta\mapsto\dot y'=-r_sP_0\,\theta\big(1+(1-r_s/D_L)|\theta|^2\big)^{-1/2}$. By (a), $\Lambda_O$ corresponds to an open subset of this disk, which is invariant under the rotations around the optical axis and does not contain the center, because rays with impact parameter $b=D_L|\dot y'|/(r_sP_0)\leq b_1$ are not in $\mathcal S_\Pi$. This proves (b).

(c) By definition (see Section \ref{sec:errors}), the true lens map assigns to $\theta$ the telescope image $\beta=y'/D_S$ of the point $(D_{LS},y')$ where the ray with image $\theta$ crosses the source plane. By Proposition \ref{pr:source-plane}, $\pi$ is the cotangent projection $T^*\Pi\to\Pi$ under $j_{D_{LS}}$, so $\pi$ is a Lagrangian fibration, and its restriction to the Lagrangian submanifold $\Lambda_O$ is a Lagrangian map.
\qed

\medskip
Let us identify $\Lambda_O$ with an open subset of the telescope plane $\RR^2$ as in Corollary \ref{co:lagrangian}(b). Then $j_{-D_L}$ induces the map
\[
j_{-D_L}|_{\Lambda_O}:\Lambda_O\to T^*_O\Pi_{-D_L},\qquad
\theta\mapsto\big(p_{y_2}(\theta),p_{y_3}(\theta)\big)=\frac{r_sP_0\,\theta}{\sqrt{1+(1-r_s/D_L)|\theta|^2}}.
\]
The map $\kappa=j_{D_{LS}}\circ j_{-D_L}^{-1}$ is a symplectomorphism between open subsets of $T^*\Pi_{-D_L}$ and $T^*\Pi$, and the composition $\kappa\circ j_{-D_L}|_{\Lambda_O}$ is a Lagrangian embedding $\Lambda_O\to T^*\Pi$. The true lens map is the composition of this embedding, the cotangent projection ${\rm pr}_\Pi:T^*\Pi\to\Pi$, and the identification $\Pi\to\RR^2$, $y'\mapsto y'/D_S$, of the source plane with the telescope plane:
\[
\beta(\theta)=\frac1{D_S}\,{\rm pr}_\Pi\circ\kappa\circ j_{-D_L}|_{\Lambda_O}(\theta).
\]

\printbibliography

\bigskip
\noindent{\small Kavli IPMU (WPI), UTIAS, The University of Tokyo, Kashiwa, Chiba, 277-8583, Japan\\
Email: \href{mailto:todor.milanov@ipmu.jp}{\texttt{todor.milanov@ipmu.jp}}}

\end{document}